\documentclass[aps,pra,11pt]{revtex4-1}
\usepackage{geometry}
\usepackage[latin1]{inputenc} 
\usepackage[T1]{fontenc}
\usepackage{lmodern}
\usepackage{graphicx}
\graphicspath{{figures/}}
\usepackage{amsmath,amssymb,color,xcolor,bm}
\usepackage[ugly]{units}
\usepackage[hidelinks]{hyperref}
\usepackage{tikz}
\usetikzlibrary{arrows.meta}
\newif\ifflags
\flagsfalse   %

\renewcommand{\d}{\mathrm{d}}          %
\newcommand{\calS}{\mathcal{S}}         %
\newcommand{\U}{\mathcal{U}}

\renewcommand{\r}{\mathbf{r}}          %

\renewcommand{\k}{\mathbf{k}}          %
\newcommand{\q}{\mathbf{q}}            %

\newcommand{\brho}{\bm{\rho}}
\newcommand{\bR}{\mathbf{R}}
\newcommand{\G}{\mathbf{G}}

\newcommand{\e}{\mathrm{e}}            %
\newcommand{\R}{\mathrm{R}}            %

\newcommand{\kB}{k_{\rm B}}            %

\newcommand\re[1]{\textnormal{Re}\left[#1\right]}
\newcommand\im[1]{\textnormal{Im}\left[#1\right]}
\newcommand{\angstrom}{\mathring{\mathrm{A}}}

\newcommand{\mhead}[1]{\vskip0.25cm\noindent\textbf{#1}\ }

\begin{document}
\title{Interfacial water solvates electrons in narrow-band 2D materials}

\author{Hao Lu$^1$, Jacques Mandriota$^1$, Miko\l{}aj J. Gawkowski$^2$, Benjamin X. Shi$^3$, Venkat Kapil$^2$, Erik G. C. P. van Loon$^{4,5}$, Malte R\"osner$^6$ and Nikita Kavokine$^1$}
\email{nikita.kavokine@epfl.ch }
\affiliation{$^1$The Quantum Plumbing Lab (LNQ), \'Ecole Polytechnique F\'ed\'erale de Lausanne (EPFL), 1015 Lausanne, Switzerland }
\affiliation{$^2$Department of Physics and Astronomy, University College London, 7-19 Gordon St, London WC1H 0AH, UK}
\affiliation{$^3$Initiative for Computational Catalysis, Flatiron Institute, 162 5$^{\rm th}$ Avenue, New York, NY 10010, USA}
\affiliation{$^4$NanoLund and Division of Mathematical Physics, Department of Physics, Lund University, 221 00 Lund, Sweden}
\affiliation{$^5$Institute for Molecules and Materials, Radboud University, 6500 GL Nijmegen, The Netherlands}
\affiliation{$^6$Faculty of Physics / Condensed Matter Theory, Universit\"at Bielefeld, Universit\"atsstrasse 25, 33615 Bielefeld, Germany}

\begin{abstract}
\textbf{
    Interfaces between liquids and 2D materials are central to energy storage, nanofluidic and electrochemical systems. A liquid is usually assumed to act on a material's electrons only through static screening. Yet polar liquids such as water are far from static, hosting charge fluctuations at terahertz frequencies. Here, we show that water can solvate the frontier-orbital electrons of 2D materials, turning coherent band transport into correlated dynamics of ``hydropolarons''. 
    Combining a field theory of the liquid--electron system with quantum embedding, we establish two solvation regimes. At strong coupling, electrons self-trap and hop between sites following Marcus electron-transfer theory; at much weaker coupling, a transient form of solvation persists, characterized by slow and correlated charge dynamics. Integrating molecular dynamics and first-principles downfolding into this framework, we predict transient solvation at the water--$\rm Nb_3Br_8$ interface, and strong solvation in moir\'e transition-metal dichalcogenides: in a $\rm WSe_2/WS_2$ heterobilayer at room temperature, water turns bad-metallic transport into hopping of solvated electrons. Our results establish liquids as a dynamic handle on the correlated electronic properties of 2D materials, and bridge correlated electron physics with electrochemistry and nanofluidics.
}
\end{abstract}

\maketitle

At the interface between a liquid and a solid, molecules and ions come into intimate contact with the solid's electron cloud. The structure, dynamics and reactivity of the liquid are then shaped by the solid's electronic properties~\cite{sutterFluctuationinducedQuantum2026}. The capacitance of nanoporous carbon electrodes, for instance, is controlled by the electronic screening of ionic repulsion~\cite{merletMolecularOrigin2012}, and the reorganization energy of electron transfer at a graphene electrode depends on the electrode's Thomas--Fermi length~\cite{marooElectronicOrigin2026}. Beyond static screening, the interaction between charge fluctuations of interfacial water and graphene electrons results in a quantum friction effect~\cite{kavokineFluctuationinducedQuantum2022} that couples water flows to electronic currents~\cite{coquinotHydroelectricEnergy2024}. Motivated by these observations, several studies have now established direct links between nanoscale fluid transport and wall electronic properties~\cite{liMolecularTransport2024,cuiCouplingIon2025a,kistwalLightinducedQuantum2026} -- opening the way to a quantum engineering of nanoscale liquid flows.

Here, we take the opposite point of view and ask whether a solid's electronic properties can be engineered using an interfacial liquid. Engineering 2D materials through their environment is well established: static dielectric screening by substrates and gates tunes bandgaps and exciton binding energies~\cite{rajaCoulombEngineering2017,rosnerTwodimensionalHeterojunctions2016}. The phenomenology is richer still when the excitations of the environment come into play: in organic single-crystal transistors, the polar phonons of the gate insulator turn band-like transport into thermally activated polaron hopping~\cite{huleaTunableFrohlich2006}; interfacial phonons of a $\rm SrTiO_3$ substrate couple strongly to the electrons of monolayer FeSe~\cite{leeInterfacialMode2014}; and the low-energy excitations of metallic substrates have been proposed to enhance plasmonic superconductivity~\cite{intveldEnhancingPlasmonic2026}. Liquids, by contrast, have been treated as static dielectrics~\cite{ponomarenkoEffectHigh2009}, although their dielectric response is intrinsically dynamical, spanning frequencies from GHz to THz~\cite{carlsonExploringAbsorption2020}.
There are hints that a liquid can do more than screen: in narrow-band organic semiconductors gated through electrolytes, the carrier mobility falls with increasing electronic density, which has been ascribed to carrier localization by the charges of the liquid~\cite{xiaCarrierLocalization2010}. Nevertheless, it remains an open question whether the dynamics of a liquid can produce qualitatively new electronic behavior in a 2D material. 

Addressing this question requires treating the liquid and the electrons on an equal footing. \emph{Ab initio} molecular dynamics relaxes the electronic structure at every step of the nuclear motion, and thereby misses the non-adiabatic mutual screening of the liquid and the electrons~\cite{sutterFluctuationinducedQuantum2026}; electronic-friction corrections remain limited to single molecules or clusters~\cite{maurerInitioTensorial2016}. The field theory of liquid--solid quantum friction~\cite{kavokineFluctuationinducedQuantum2022,sutterFluctuationinducedQuantum2026} relaxes the adiabatic approximation, but has so far treated Coulomb interactions at the mean-field level. Here we introduce a quantum embedding approach that goes beyond both approximations within a low-energy model of the interface, and find that a polar liquid can solvate electrons directly inside a 2D material, reshaping the dynamics of the solid-liquid interface.

\begin{figure}
    \centering
    \includegraphics[scale=1.2]{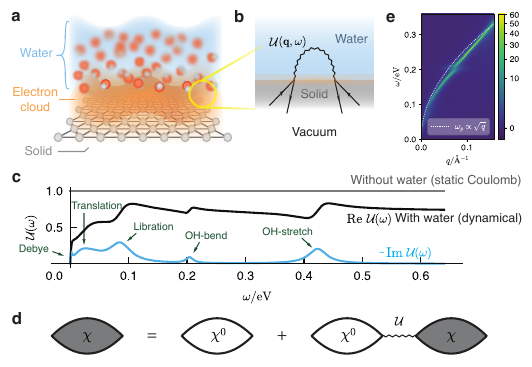}
    \caption{\textbf{Interfacial water mediates an effective electron--electron interaction}. 
    \textbf{a}. Schematic of the system under study: a 2D material (here, with a triangular lattice structure) in contact with a polar liquid (water). Charge fluctuations in the polar liquid couple to the 2D material's electrons via Coulomb interactions. 
    \textbf{b}. From the electrons' point of view, Coulomb coupling with the liquid amounts to an effective retarded interaction $\U(\q, \omega)$ between the electrons themselves.
    \textbf{c}. Effective water-mediated interaction $\U(\q = 0, \omega)$ as a function of frequency. The peaks in its imaginary part can be assigned to water molecular modes. 
    \textbf{d}. Diagrammatic representation of the RPA Dyson equation, which determines the charge susceptibility $\chi$ in terms of its non-interacting counterpart $\chi_0$ in the presence of the interaction $\U$. 
    \textbf{e}. Charge susceptibility $-\im{\chi(q,\omega)}$ of a 2D electron gas in the presence of interfacial water, evaluated within RPA. The white dashed line shows the water-free plasmon dispersion.} 
    \label{fig:1}
\end{figure}

\vskip0.5cm
\noindent{\bf \large The liquid mediates a retarded attraction} \\
\noindent 
We consider a 2D material in the plane $z = 0$, in contact with a liquid that fills the half-space $z > 0$ (Fig.~\ref{fig:1}a). Our starting point is the Keldysh field theory of coupled liquid--electron charge fluctuations~\cite{sutterFluctuationinducedQuantum2026,kavokineFluctuationinducedQuantum2022}. This description rests on the assumption that the liquid's charge fluctuations are Gaussian, characterized by a linear response function $\chi_{\ell}(\r, \r', \omega)$. Provided that no charge is transferred across the interface, the liquid can be integrated out exactly (Methods). At equilibrium, the electrons are then governed by the imaginary-time action
\begin{equation}
\calS = \calS_0 + \frac{1}{2}\int_0^{\beta} \d \tau \d \tau' \int \d \r \d \r' \, n(\r, \tau)\, \mathcal{U}(\r, \r', \tau - \tau')\, n(\r', \tau'),
\label{eq:S1}
\end{equation}
where $\calS_0$ is the action of non-interacting electrons, $n(\r, \tau)$ is the electron density, $\beta = 1/T$ is the inverse temperature, and we set $\hbar = \kB = 1$. The effect of the liquid is thus to replace the instantaneous Coulomb repulsion $V$ by a retarded electron--electron interaction $\U = V + V \chi_{\ell} V$ (Fig.~\ref{fig:1}b): an electron polarizes the liquid, and this polarization acts back on another electron -- or on the same one -- at a later time. For electrons at a distance $d$ from the liquid, the interaction reads, as a function of in-plane wavevector $\q$ and frequency $\omega$,
\begin{equation}
\mathcal{U}_d(\q, \omega) = v_{\q}\left[1 - e^{-2qd}\, g_{\ell}(\q, \omega)\right],
\label{eq:Uq}
\end{equation}
where $v_\q = e^2/(2 \epsilon_0 q)$ and $g_{\ell}$ is the liquid's surface response function (Methods). It contains all the microscopic details of the interfacial liquid's dielectric response; at long wavelengths, it reduces to $(\epsilon_{\ell}(\omega) - 1)/(\epsilon_{\ell}(\omega) + 1)$, with $\epsilon_{\ell}(\omega)$ the bulk dielectric function. The interaction therefore inherits the dielectric spectrum of the liquid. For water (Fig.~\ref{fig:1}c), its imaginary part displays a series of broad peaks that can be assigned to specific vibrational modes -- either intermolecular (at frequencies below 100 meV) or intramolecular (at higher frequencies). The real part essentially decreases with decreasing frequencies: from about three quarters of the bare Coulomb repulsion above $\sim 0.5~\rm eV$ (due to screening by the water optical modes) to less than 3\% at zero frequency (due to water's high static dielectric constant $\epsilon_{\ell}(0) \approx 80$). Thus, water in contact with a 2D material mediates a substantial attractive interaction between the electrons, or equivalently, produces significant dynamical screening of the bare Coulomb repulsion at frequencies below $\sim 100~\rm meV$.

At the mean-field level, this retardation is of little consequence. For a 2D electron gas treated within the random phase approximation (RPA; Fig.~\ref{fig:1}d), the density of states is unchanged, and the charge susceptibility $\chi(\q, \omega)$ 
-- which describes the response of the electronic density to an external potential, $\delta n = \chi \phi_{\rm ext}$ -- is modified only at wavevectors $q \lesssim 1/(2d)$, where water softens the plasmon mode (Methods). The frequency structure of the water spectrum does show up in the electronic susceptibility as coupled water--electron modes; however, these have weak oscillator strength due to the broadness of the water resonances (Fig.~\ref{fig:1}e). Qualitatively, within RPA, the liquid acts much like a static dielectric would.

\begin{figure}
    \centering
    \includegraphics{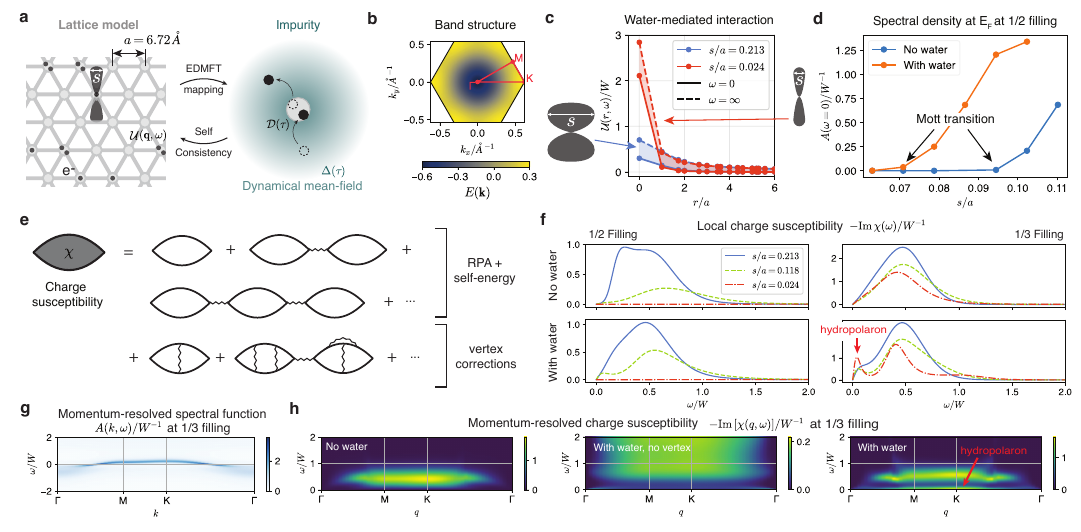}
    \caption{\textbf{Emergence of the hydropolaron peak.}
        \textbf{a}. Schematic of the triangular lattice model and quantum embedding procedure. We consider one Wannier orbital per site, whose size is controlled by the parameter $s$; the electrons have a nearest-neighbor hopping $t$ and local interaction $\U(\q,\omega)$ in the Wannier basis. The model is solved through the EDMFT mapping to a single site embedded in a self-consistent environment, characterized by the hybridization function $\Delta(\tau)$ and on-site dynamical interaction $\mathcal{D}(\tau)$. 
        \textbf{b}. One-electron dispersion $E(\k)$ in the first Brillouin zone, and definition of the $\Gamma$, K and M points. 
        \textbf{c}. Electron-electron interaction in real space, at $\omega = 0$ and $\omega \to \infty$. A smaller parameter $s$ gives a stronger on-site interaction. 
        \textbf{d}. Density of states at the Fermi level at half filling as a function of $s$, with and without water. Water ``delays'' the Mott transition that occurs upon decreasing $s$.
        \textbf{e}. Diagrammatic expansion of the charge susceptibility and definition of the vertex corrections. The straight lines are fully dressed Green's functions and the wavy lines are the interaction $\U$. 
        \textbf{f}. Local charge susceptibility with and without water, for two fillings and a range of $s$ values.
        \textbf{g}. Momentum-resolved spectral function at 1/3 filling, with water, at the smallest $s$ value ($s/a = 0.024$). 
        \textbf{h}. Momentum-resolved charge susceptibility at 1/3 filling at the smallest $s$ value ($s/a = 0.024$). Left: without water. Right: with water. Middle: with water, no vertex corrections. In panels \textbf{f} and \textbf{h}, the red arrows show the hydropolaron peak.  
        }
    \label{fig:2}
\end{figure}

\vskip0.5cm
\noindent{\bf \large Correlated liquid--electron dynamics} \\
\noindent Mean-field theory fails when interactions are strong: once the interaction between two electrons on the same lattice site exceeds the bandwidth, a metal with purely repulsive interactions turns into a Mott insulator~\cite{Imada1998}. To find out how an interfacial liquid affects such a correlated metal, we consider a minimal microscopic model (Fig.~\ref{fig:2}a). Electrons hop with amplitude $t = 100~\rm meV$ between the sites of a triangular lattice of constant $a = 6.72~\angstrom$, forming a band of width $W = 9t$ (Fig.~\ref{fig:2}b). Each site carries a $p_z$-like Wannier orbital of lateral extent $s$. We assume that the electronic orbitals in the liquid cannot overlap with the Wannier orbitals of the 2D material, by imposing that liquid molecules remain at $z > d = 1.5~\angstrom$.
The liquid then mediates the interaction of equation~\eqref{eq:Uq}, which we project onto the Wannier basis (Methods). The parameter $s$ tunes the interaction strength: the more localized the orbital, the stronger both the on-site repulsion and the water-mediated attraction (Fig.~\ref{fig:2}c).

We solve this model within extended dynamical mean-field theory (EDMFT)~\cite{Georges1996}, a quantum embedding method that maps the lattice onto a single site coupled to self-consistently determined fermionic and bosonic baths (Fig.~\ref{fig:2}a). The method treats local correlations exactly, while neglecting non-local ones. The embedded site is solved by continuous-time quantum Monte Carlo, using our recent implementation of the CTSEG algorithm that handles retarded interactions without a sign problem~\cite{wernerDynamicalScreeningCorrelated2016,Kavokine2025}. The single-particle spectrum follows from the local self-energy, whereas the charge susceptibility also requires the local two-particle vertex, through a Bethe--Salpeter equation that generalizes the RPA (Fig.~\ref{fig:2}e and Methods)~\cite{vanloonDBSE2024}.

Figure~\ref{fig:2} compiles our results for the density of states and charge susceptibility at half filling and at one-third filling, for decreasing values of $s$. For extended orbitals, the embedding solution reduces to the RPA result (Extended Data Fig.~1); as $s$ decreases, the two depart. At half filling, the system undergoes a Mott transition -- characterized by a sharp decrease in the density of states at the Fermi level $A(\omega = 0)$ -- which water merely shifts to smaller $s$ by screening the on-site repulsion (Fig.~\ref{fig:2}d); the charge response of either phase is qualitatively unchanged (Fig.~\ref{fig:2}f). At one-third filling, where no Mott transition can occur, the density of states remains metallic and is hardly affected by water (Extended Data Fig.~2). The charge susceptibility, however, changes qualitatively: a sharp low-energy peak emerges as $s$ decreases (Fig.~\ref{fig:2}f). This peak corresponds to a mode that barely disperses across the Brillouin zone (Fig.~\ref{fig:2}h) -- a localized charge excitation, which we attribute to \emph{hydropolarons}: electrons dressed by the charge fluctuations of water, by analogy with the polarons formed by phonons in solids~\cite{franchiniPolaronsMaterials2021,huleaTunableFrohlich2006}.

Unlike a conventional quasiparticle, however, the hydropolaron has no counterpart in the single-particle spectrum: the momentum-resolved spectral function shows no additional band, only a broadening of the electronic states (Fig.~\ref{fig:2}g). Furthermore, upon neglecting vertex corrections, the hydropolaron peak disappears (Fig.~\ref{fig:2}h): it thus originates in the two-particle vertex rather than in the self-energy. Altogether, the charge response of our model system cannot be assigned to weakly interacting, renormalized quasiparticles, and reflects dynamical correlations between the water and electron charge densities. 

\vskip0.5cm
\noindent{\bf \large Hydropolarons are solvated electrons} \\
\noindent To identify the nature of these correlations, we first specialize to the case of local interactions -- that is, we neglect interactions between electrons that are not on the same lattice site, as appropriate for a large lattice constant. The on-site interaction can then be parametrized as 
\begin{equation}
\mathcal{D}(\omega) = \mathcal{U}(\infty) - \Delta \mathcal{U} \cdot \hat g_\ell(\omega), 
\label{eq:D_onsite}
\end{equation}
where $\hat g_\ell$ is a normalized water surface response function: $\hat g_\ell(\omega) = (g_\ell(\omega) - g_\ell(\infty))/(g_\ell(0) - g_\ell(\infty))$. The system defined in this way strongly resembles the Hubbard--Holstein model, where electrons on a lattice are subject to an on-site repulsion $U$ and local electron--phonon coupling $ H_{\rm e-ph} = g \sum_i (b^{\dagger}_i + b_i) n_i$, with $n_i$ the electronic density on site $i$ and $g$ a coupling constant. Indeed, integrating out the phonon degrees of freedom yields a system of electrons with dynamical on-site interactions of the form \eqref{eq:D_onsite}, with $\mathcal{U}(\infty) = U$, $\Delta \mathcal{U} = 2 g^2/\omega_0$ ($\omega_0$ is the phonon frequency) and $\hat g_\ell (\omega) = \omega_0^2/(\omega_0^2 - \omega^2)$. 

The water spectrum $\im{\hat g_{\ell}}(\omega)$, with its broad peaks between 1 and 100 meV, is very different from the single delta peak of a Holstein phonon. However, at temperature $T$, the electrons do not resolve the structure of the liquid's spectrum at frequencies $\omega \lesssim T$. This is quantified by the Matsubara frequency representation: over the first few bosonic frequencies, the water surface response function is well fitted by a single-mode form $\hat g_\ell (i\omega_l) = \omega_0^2/(\omega_0^2 + \omega_l^2)$ with $\omega_0 = 48~\rm meV$, and replacing the water spectrum by this form yields a very similar charge susceptibility in our DMFT calculations (Extended Data Fig.~3). The frequency $\omega_0$ is determined by this fit and is used without further adjustment below; its value does not correspond to any one molecular mode and is a result of this work. Altogether, the water--electron interface realizes a Hubbard--Holstein model with a nearly classical boson ($\omega_0 \approx 2T$) and potentially strong coupling. 

\begin{figure}
    \centering
    \includegraphics[width=\linewidth]{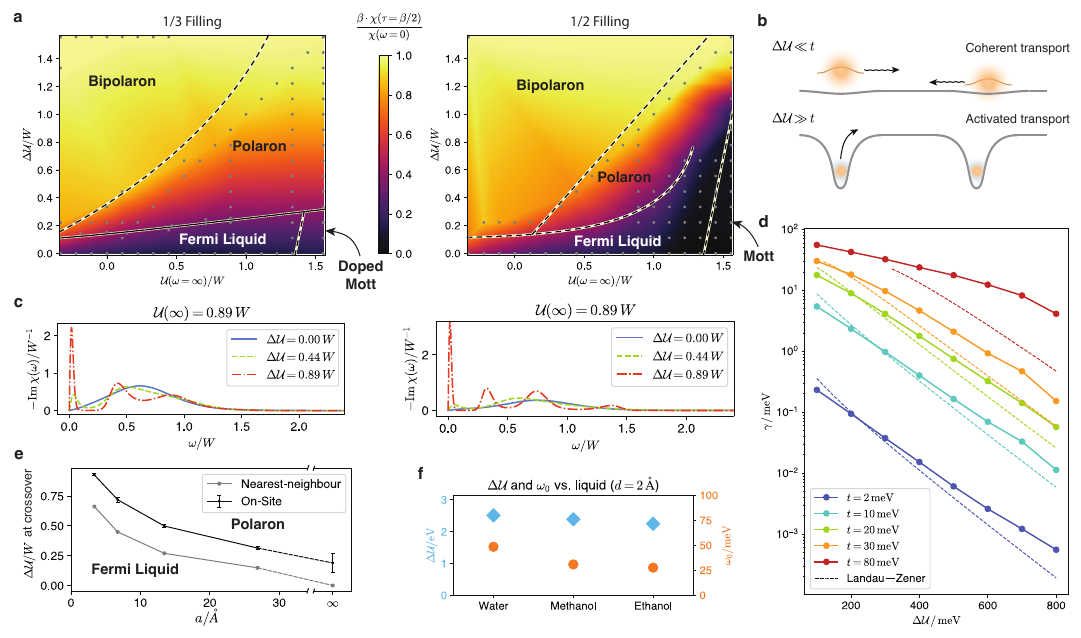}
    \caption{\textbf{Nature of the hydropolarons and condition for their formation}.
     \textbf{a}. Phase diagram of the local-interaction model in the space ($\U(\infty), \Delta \U$) with $t = 100~\rm meV$ (bandwidth $W = 900~\rm meV$), at 1/3 filling and 1/2 filling. The color encodes the fraction of spectral density in the impurity charge susceptibility at frequencies $\omega \lesssim T$ (Methods). 
     \textbf{b}. Schematic of the weak- and strong-coupling limits. Between coherent band-like transport and thermally activated hopping of localized solvated electrons lies a regime of transient solvation without electron self-trapping.
     \textbf{c}. Local charge susceptibility at 1/3 filling (left) and 1/2 filling (right) at fixed $\U(\infty)$ and increasing $\Delta \U$, showing the emergence of the hydropolaron peak. 
     \textbf{d}. Width $\gamma$ of the hydropolaron peak at fixed $\U(\infty) = 0.8~\rm eV$ as a function of $\Delta \U$, for a range of $t$ values. The dashed lines are predictions of the Marcus/Landau--Zener model (equation~\eqref{eq:gamma_Marcus} and Methods) for sharply localized electrons, with no fitting parameter. 
     \textbf{e}. $\Delta \U$ at the hydropolaron crossover as a function of lattice constant in the microscopic model of Fig.~\ref{fig:2}. The on-site value increases with decreasing $a$, but the difference between on-site and nearest neighbor stays roughly constant. 
     \textbf{f}. On-site coupling $\Delta \U$ (assuming an effective liquid--electron distance $d = 2~\angstrom$) and characteristic frequency $\omega_0$ for water, methanol and ethanol. 
    }
    \label{fig:3}
\end{figure}

The phase diagram of this model at $t = 100~\rm meV$ (Fig.~\ref{fig:3}a), as obtained from our embedding calculations, has the expected structure~\cite{kollerDynamicResponse2004,wernerEfficientDynamicalMean2007}: a (doped) Mott phase at large $\U(\infty)$; a bipolaron phase where the static interaction $\U(0) = \U(\infty) - \Delta \U$ turns attractive and the electrons pair up (Extended Data Fig.~4); and a broad metallic region in between. We find that this metal exhibits a pronounced polaronic character at surprisingly weak coupling: as soon as $\Delta \U \gtrsim 2t$, a low-energy peak appears in the charge susceptibility, and it grows and sharpens with increasing $\Delta \U$ (Fig.~\ref{fig:3}c and Extended Data Fig.~5), as quantified -- without analytic continuation -- by the fraction of charge spectral weight at thermal frequencies (color scale in Fig.~\ref{fig:3}a). We set aside the bipolaron phase, which is unlikely to be realized at a physical solid--liquid interface, and focus on the polaronic metal.

The nature of the quasielastic peak is clearest in the strong coupling limit. At $t = 0$, each site is a Hubbard atom coupled to an oscillator: this coupling stabilizes a singly occupied site by the polaron energy $\Delta \U / 2$. For small $t$, the electrons remain trapped in the polarization that they induce, and move by incoherent hops~\cite{holsteinStudiesPolaron1959,ciuchiDynamicalMeanfield1997,fratiniDynamicalMeanField2003} (Fig.~\ref{fig:3}b). A classical master equation treatment of the hopping dynamics (Methods) predicts that the local density fluctuations then relax at the escape rate $\gamma = zk$, where $k$ is the rate of hopping to one of the $z = 6$ neighboring sites, and that the low-frequency charge susceptibility is a quasielastic (Debye) peak:
\begin{equation}
\im{\chi(\omega)} \approx -\chi_0 \frac{\omega \gamma}{\omega^2 + \gamma^2};
\label{eq:chi_gamma}
\end{equation}
the amplitude $\chi_0 = \beta\, \mathrm{Var}(\hat n)$ is set by the static variance of the site occupation, which can be determined exactly (Methods). 

The most direct route to the rate $\gamma$ is through a chemical picture. A hop between neighboring sites is a thermoneutral electron transfer reaction, in which the interfacial liquid plays the role of the solvent and $\Delta \U$ that of the reorganization energy~\cite{kestnerThermalElectron1974}. To leading order in $t$, Marcus theory with the quantum correction for nuclear tunneling~\cite{marcusElectronTransfers1985,holsteinStudiesPolaron1959} gives
\begin{equation}
\gamma = z t^2 \sqrt{\frac{\pi}{\Delta \U \, T_{\rm p}}}\, \exp \left[ -\frac{\Delta \U}{4T^*} \right],
\label{eq:gamma_Marcus}
\end{equation}
where $T^* = (\omega_0/4) \coth(\omega_0/4T)$ and $T_{\rm p} = \omega_0 / [2 \sinh (\omega_0/2T)]$ both reduce to $T$ when $\omega_0 \ll T$. The trapped carriers can thus be pictured as \emph{solvated electrons}, and the hydropolaron peak is the signature of their thermally activated hopping.
Our numerics bear out this picture quantitatively. Extracting $\chi_0$ and $\gamma$ directly from imaginary-time data (Methods and Extended Data Fig.~6), we find agreement with equations~\eqref{eq:chi_gamma} and \eqref{eq:gamma_Marcus}, with no adjustable parameter, for $t \lesssim 20~\rm meV$ (Fig.~\ref{fig:3}d and Extended Data Figs.~7 and~8). We note that the kinetics of electron transfer emerge here from a many-body calculation that presupposes neither localized states nor a reaction coordinate.

At larger $t$ the quasielastic peak persists, but it no longer reflects the hopping of localized electrons. Marcus theory assumes non-adiabatic transfer (no quantum superposition between the sites), which requires the Landau--Zener parameter $2\pi\eta = \pi^{3/2} t^2/(\omega_0 \sqrt{\Delta \U\, T_{\rm p}})$ to be small~\cite{fratiniDynamicalMeanField2003}; for the couplings of Fig.~\ref{fig:3}d, it reaches unity at $t \approx 20$--$35~\rm meV$. The Landau--Zener interpolation toward the adiabatic regime (\cite{oberhoferRevisitingElectronic2012}, Methods) improves the agreement, but still underestimates $\gamma$ by up to an order of magnitude at $t = 80~\rm meV$ (Fig.~\ref{fig:3}d). We assign this regime to \emph{transient solvation}: the electrons are slowed down by the liquid without being trapped. Indeed, for self-trapped electrons, the kinetic energy scales as $1/\Delta \U$ regardless of the Landau--Zener parameter~\cite{jeckelmannDensitymatrixRenormalizationgroup1998}: we observe this scaling in our data but only up to $t = 30~\rm meV$ (Extended Data Fig.~9). Moreover, the polaronic feature that the atomic limit predicts in the single-particle spectrum -- occupied states split from the unoccupied ones by $\Delta \U$ and broadened by $\sqrt{\Delta \U\, T}$ (Methods) -- is present at small $t$ but fades at larger $t$, while the quasielastic charge response survives (Extended Data Fig.~10). 
The onset of polaronic charge dynamics and the onset of electron self-trapping are thus two distinct crossovers: the former, encoded in the vertex, occurs at substantially weaker coupling than the latter, which manifests itself in the self-energy. This separation of crossovers is not apparent in a conventional single-particle description of polaron formation. To our knowledge, a quasielastic charge response without a single-particle counterpart has not been identified before in the Hubbard--Holstein model; it is reminiscent of spin freezing in correlated metals~\cite{wernerSpinFreezing2008}, 
and of transient localization in organic semiconductors~\cite{fratiniTransientLocalization2016}. This transient solvation regime is precisely the one probed by the model of Fig.~\ref{fig:2}.

Altogether, the picture is as follows: at strong coupling ($\Delta \U \gtrsim W$), the quasielastic peak arises from the thermally activated hopping of localized, solvated electrons, and its width follows Marcus kinetics; at weaker coupling ($W \gtrsim \Delta \U \gtrsim 2t$), electrons do not localize but the hydropolaron peak persists due to transient solvation events, without a signature in the single-particle spectrum.

\vskip0.5cm
\noindent{\bf \large Conditions for hydropolaron formation} \\
We may now outline the conditions for hydropolaron formation in the model systems studied so far. We will exclude from this discussion the systems that are Mott-insulating in the absence of a liquid, which tend to transition directly from the Mott phase to the bipolaron phase. For purely on-site interactions, a hydropolaron peak appears once $\Delta \U \gtrsim 2t$, and the electrons localize once $\Delta \U \gtrsim W = 9t$. Physically, $\Delta \U$ is determined by the spectral density of the liquid's molecular modes, the shape of the electronic Wannier orbital and the distance $d$ from the Wannier center to the interfacial water layer. For simple estimates, one can pack the two latter characteristics into a single parameter $\delta \sim \max (d, s)$, where $s$ is the Wannier orbital size. Then, projecting equation~\eqref{eq:Uq} onto the Wannier basis (Methods) yields
\begin{equation}
\Delta \U = \frac{e^2}{8 \pi \epsilon_0 \delta} [g_\ell (0) - g_\ell(\omega_c)],
\label{eq:estimate_DU}
\end{equation}
where we used the local approximation $g_{\ell}(\q, \omega) = g_\ell(\omega) = (\epsilon_{\ell}(\omega) - 1)/(\epsilon_{\ell}(\omega) + 1)$ for the surface response function; $\omega_c \sim 1 ~\rm eV$ is a cutoff frequency that separates vibrational from electronic modes. Only modes that are slower than $\Delta \U$ can contribute to trapping, as the hopping rate of equation~\eqref{eq:gamma_Marcus} scales as $e^{-\Delta \U/\omega_0}$ when $\omega_0 \gg T$; any faster modes of the liquid contribute to static screening. The solvating power of a liquid is therefore governed by the difference between its static and optical permittivities. For water, methanol and ethanol, whose static permittivities are all large, $\Delta \U$ is nearly the same: $\Delta \U = 2.2$--$2.5 ~\rm eV$ for $\delta = 2~\angstrom$ (Fig.~\ref{fig:3}f). These liquids differ mainly in their effective frequency $\omega_0$, which is about twice as high for water as for ethanol, and which enters the hopping rate through nuclear tunneling and through the Landau--Zener prefactor.

Non-local interactions hinder solvation. In the model of Fig.~\ref{fig:2}, an on-site $\Delta \U \sim 5t$ is required for the hydropolaron peak to emerge, against $2t$ in the local limit. Varying the lattice spacing $a$ at constant hopping amplitude $t$ (Fig.~\ref{fig:3}e), we find that the relevant coupling is the difference between the on-site and nearest-neighbor values of $\Delta \U$ -- that is, the reorganization energy for a hop between neighboring sites -- whose value at the onset of the hydropolaron peak is almost independent of $a$:
\begin{equation}
\Delta \U_{\rm eff} = \Delta \U(0) - \Delta \U(a) \approx \Delta \U \left( 1 - \frac{1}{\sqrt{1 + (a/2\delta)^2}} \right),
\label{eq:DUeff}
\end{equation}
with $\Delta \U \equiv \Delta \U (0)$ given by equation~\eqref{eq:estimate_DU}. Electron solvation is thus favored by a liquid of high static permittivity, a narrow electronic band, and orbitals that are compact and close to the liquid on the scale of the lattice constant. 
Crucially, however, the effective liquid-electron coupling need not exceed the electronic bandwidth: the onset of transient solvation is governed by the considerably smaller hopping energy scale. We therefore expect solvation effects to extend well beyond the class of materials that would qualify as small-polaron hosts on energetic grounds alone.

\begin{figure}[!tbp]
    \centering
    \includegraphics{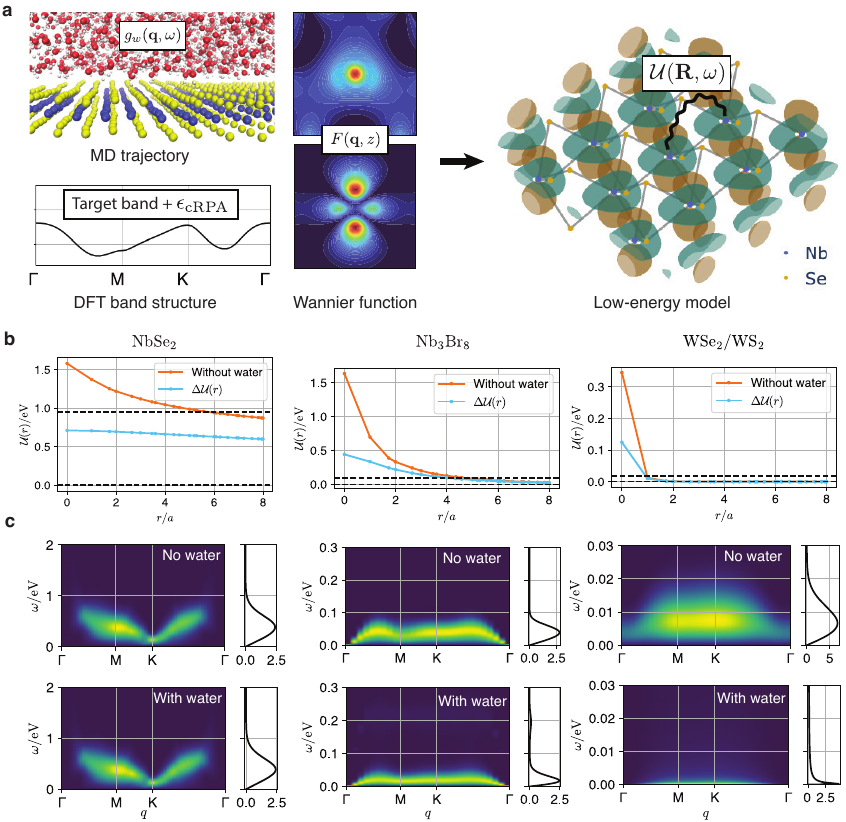}
    \caption{\textbf{Hydropolarons in real materials}.
        \textbf{a}, Construction of the low-energy model of a real 2D material in contact with water. MD simulations provide the spatial charge correlations of the liquid, hence its surface response function $g_{\ell}(\q,\omega)$. DFT gives the dispersion $E(\k)$ of the target band, and cRPA the dielectric function $\epsilon_{\rm cRPA}(\q,\omega)$ that accounts for interband screening. These are combined with the Wannier form factors $F(\q, z)$ to yield the effective interaction $\U(\bR,\omega)$ that enters the embedding calculation.
        \textbf{b}, Real-space effective interaction as a function of the distance between Wannier centers, for $\rm NbSe_2$, $\rm Nb_3 Br_8$ and the $\rm WSe_2/WS_2$ bilayer: interaction without water (frequency-independent) and water contribution $\Delta \U$ at zero frequency. For $\rm Nb_3Br_8$ and $\rm WSe_2/WS_2$, a metallic gate is separated from the material by a dielectric of permittivity $\epsilon_g = 4$ (hBN) and thickness $d_g = 3.4~\rm nm$. Dashed lines indicate the bandwidth.
        \textbf{c}, Momentum- and frequency-resolved charge susceptibilities of the three materials, without and with water. $\rm NbSe_2$ is at half filling; $\rm Nb_3Br_8$ and $\rm WSe_2/WS_2$ are at 1.1 and 0.67 carriers per site, respectively. Analytic continuation is described in Methods.
    }
    \label{fig:4}
\end{figure}

\vskip0.5cm
\noindent{\bf \large Electron solvation in real materials} \\
We now ask whether these conditions can be met at real liquid--2D-material interfaces. Here, we consider only water as a liquid, and 2D materials with a single metallic band at the DFT level: the monolayer niobium compounds $\rm NbSe_2$ \cite{Wickramaratne2022} and $\rm Nb_3 Br_8$ \cite{Grytsiuk2024} are examples of such materials. Compared to the model systems, two ingredients must be added: screening by the other bands of the material, which we describe within the constrained random phase approximation (cRPA)~\cite{Aryasetiawan2004}, and the molecular structure of interfacial water, which sets the momentum dependence of its surface response function and which we obtain from molecular dynamics based on a machine learning interatomic potential (Methods). If the material is doped away from half filling, we further include screening by a metallic gate separated from the material by a dielectric spacer (Fig.~\ref{fig:4}a and Methods). The outcome is a one-band model with a material-specific, retarded and non-local interaction (Fig.~\ref{fig:4}b), which can be solved using our quantum embedding procedure.

The metallic band of $\rm NbSe_2$ is about $0.9~\rm eV$ wide, and its on-site coupling to water, $\Delta \U \approx 0.7~\rm eV$, would by itself suggest incipient solvation. However, owing to the small lattice constant ($a = 3.34~\angstrom$) and to the extended Wannier orbitals, the interaction is highly non-local: $\Delta \U_{\rm eff} \approx 20~\rm meV$, and water has essentially no effect on the charge response (Fig.~\ref{fig:4}c). $\rm Nb_3 Br_8$, by contrast, has a narrow band ($W \approx 100~\rm meV$) and a larger lattice constant ($a = 7.09~\angstrom$). With an on-site repulsion $\U(\infty) \approx 1.6~\rm eV$ even in the presence of the metallic gate, the dry material is a Mott insulator at half filling, and water does not screen strongly enough to take it out of the Mott phase. We therefore dope it lightly, to 1.1 electrons per site -- a density at which the carriers are not expected to crystallize despite their strong nearest-neighbor repulsion (Methods) -- so that the dry material has a metal-like charge response. With water, $\Delta \U_{\rm eff} \approx 80~\rm meV$ is on the order of the bandwidth: the charge susceptibility narrows into a hydropolaron peak, while no sharp feature appears in the single-particle spectrum (Fig.~\ref{fig:4}c and Extended Data Fig.~11). The charge carriers of doped $\rm Nb_3Br_8$ in contact with water are thus in the transient solvation regime. This material illustrates the importance of distinguishing solvation from self-trapping: although the liquid-induced interaction is insufficient to localize the carriers, it already qualitatively reorganizes their charge dynamics.

Narrow bands and local interactions point to moir\'e materials as ideal hosts for solvated electrons. Heterobilayers of transition-metal dichalcogenides form superlattices of period $a \approx 5$--$10~\rm nm$, with Wannier orbitals of size $1$--$2~\rm nm$ and bandwidths $W \approx 20$--$100~\rm meV$~\cite{makSemiconductorMoire2022}. Their unit cell is too large for \emph{ab initio} cRPA; we therefore model interband screening in these materials by embedding the Wannier orbitals into a dielectric slab of permittivity $\epsilon_s$.  In the presence of a metallic gate (we place it at $d_g = 3.4~\rm nm$ below the material) we find that the precise value of $\epsilon_s$ does not change the water--electron coupling regime (Methods). Depending on orbital size and lattice period, we then estimate $\Delta \U_{\rm eff} \approx 100$--$250~\rm meV$, which is indeed comparable to, or larger than, $W$. As a concrete example, we consider the aligned $\rm WSe_2/WS_2$ bilayer~\cite{reganMottGeneralized2020}, which has been described as a triangular lattice with $a = 7.9~\rm nm$, $t = 1.9~\rm meV$ and Gaussian Wannier orbitals of size $1~\rm nm$ localized in the $\rm WSe_2$ layer~\cite{tanDopingWignerMott2023}. We find $\Delta \U_{\rm eff} \approx 250~\rm meV$ if the $\rm WSe_2$ layer faces water, and $130~\rm meV$ if the $\rm WS_2$ layer does (Fig.~\ref{fig:4}b). We focus on the latter configuration, since $\rm WS_2$ is stable under ambient conditions~\cite{kotsakidisOxidationMonolayer2019} whereas $\rm WSe_2$ would require deoxygenated water~\cite{zhangPhotostabilityMonolayer2019}. Even then, $\Delta \U_{\rm eff}$ is several times the bandwidth. At room temperature, the dry material doped to one-third filling is an incoherent ``bad'' metal (the temperature exceeding its bandwidth $W = 9t \approx 17~\rm meV$) with a predicted carrier mobility $\mu \approx 150 ~\rm cm^2/ V \cdot s$~\cite{tanDopingWignerMott2023}.  
In contact with water, we predict that its electrons are strongly solvated: the charge susceptibility collapses into a narrow quasielastic peak, and a polaronic feature appears in the single-particle spectrum (Fig.~\ref{fig:4}c and Extended Data Fig.~11). 
Quantitatively, we measure a quasielastic peak width $\gamma \approx 0.2~\rm meV$, consistent with equation~\eqref{eq:gamma_Marcus} taking $\Delta \U_{\rm eff}$ as the reorganization energy. A solvated electron thus resides on a moir\'e site for a few picoseconds, and diffuses with $D \approx \gamma a^2/4 \approx 0.05~\rm cm^2\,s^{-1}$ (Methods), which corresponds to a mobility of order $\mu = e D/ T \sim 1~\rm cm^2/ V \cdot s$ -- two orders of magnitude lower than in the dry material. 

\vskip0.5cm
\noindent{\bf \large Discussion and perspectives} \\
We have shown that a polar liquid can solvate the frontier-orbital electrons of a 2D material, and that solvation does not require electron self-trapping. Already at couplings well below the electronic bandwidth, transient solvation gives rise to slow charge dynamics that cannot be understood in terms of renormalized single-particle quasiparticles. At stronger coupling, electrons self-trap in the polarization cloud they induce in the liquid and move by thermally activated hops, at a rate set by Marcus electron-transfer theory. The separation between these two crossovers considerably broadens the range of materials whose electronic dynamics can be controlled by an interfacial liquid. An interfacial liquid is therefore not merely a dielectric: its slow, terahertz charge fluctuations trap carriers instead of screening them, which makes it a handle on electron dynamics distinct from conventional Coulomb engineering.

Moir\'e transition-metal dichalcogenides are the natural platform to test these predictions. The most direct signature is a drop in carrier mobility upon wetting -- by more than two orders of magnitude in the case of $\rm WSe_2/WS_2$; furthermore, the temperature dependence of the mobility should differ between the dry and wet states. What makes the system unique, however, is that the bath can flow. A flowing liquid scatters electrons with a directional bias and thus drives an electric current~\cite{coquinotQuantumFeedback2023}. This hydroelectronic drag, so far evaluated at the Hartree--Fock level, should be strongly enhanced when the liquid solvates the electrons: an anomalously large drag would be a direct signature of electron solvation. Coupling a moir\'e material to a liquid thus creates a correlated electron system whose bosonic bath can be exchanged, isotopically substituted or set in motion -- unlike any solid environment.

Our approach is complementary to first-principles simulations of solid--liquid interfaces. \emph{Ab initio} MD resolves interfacial chemistry -- orbital overlap, charge transfer, non-linear molecular response -- but its electrons follow the nuclei adiabatically and are correlated only at the mean-field level. We make the opposite trade: downfolding onto one band coupled to a Gaussian liquid through the Coulomb interaction, as is done for correlated solids~\cite{Aryasetiawan2004}. By giving up the molecular picture, we bring in non-adiabatic dynamics and strong correlations -- physics that have been inaccessible thus far at solid--liquid interfaces. The main approximation to these physics is in the locality of EDMFT, which excludes large polarons and long-range charge order. Our predictions are thus most robust for locally correlated systems, of which moir\'e materials are a prominent example. 

However, the physics uncovered here are unlikely to be confined to moir\'e materials. Narrow-band carriers meet liquids at many technologically important interfaces: at the surface of organic semiconductors gated through electrolytes, where carriers are known to localize~\cite{xiaCarrierLocalization2010}; in the conjugated polymers of organic electrochemical transistors, whose electronic mobility drops upon water uptake~\cite{flaggPolymerCrystallinity2019}; in the hydrated layered oxides used for charge storage~\cite{boydEffectsInterlayer2021}. At each of these interfaces, the solvent may reorganize not only around redox species in solution, but also around the electrode's own carriers, which makes the reorganization energy a property shared by the liquid and the solid. Electron solvation thus emerges as a unifying concept that bridges strongly correlated electrons, nanofluidics and electrochemistry.

\vskip1cm
\noindent{\bf \Large Methods} 
\mhead{Effective action of the electrons.}
We consider a 2D material centered on the plane $z=0$ and a liquid occupying the half-space $z > d$, described solely by its fluctuating charge density $n_\ell(\r,t)$. The derivation rests on four assumptions. (i) The fluctuations of $n_\ell$ are Gaussian, hence fully specified by the retarded response function $\chi_\ell(\r,\r',\omega)$ and the fluctuation--dissipation theorem \cite{kavokineFluctuationinducedQuantum2022}. (ii) The electronic orbitals do not overlap with the liquid, so that the two subsystems are coupled only by the Coulomb interaction and no charge is transferred. (iii) The Coulomb interaction is instantaneous, $V(\r - \r') = e^2/(4\pi\epsilon_0|\r-\r'|)$. (iv) The interface is at rest and at thermal equilibrium. Under assumptions (i)--(iii), the Keldysh action of the coupled system~\cite{kavokineFluctuationinducedQuantum2022,sutterFluctuationinducedQuantum2026} is quadratic in $n_\ell$, and the Gaussian integral over the liquid yields an electronic action in which the bare interaction $V$ is replaced by the retarded interaction $\U^{\R} = V + V \cdot \chi^{\R}_\ell \cdot V$, the dot denoting convolution in space. Under assumption (iv), all Keldysh components are determined by $\U^{\R}$, and the theory can be formulated in imaginary time, with the interaction kernel 
\begin{equation}
\U(\r,\r',\tau) = V(\r-\r') \, \delta(\tau) + \frac{1}{\pi}\int_0^{+\infty}\d\omega \; \im{V \cdot \chi_{\ell}^\R \cdot V}(\r,\r',\omega)\;\frac{\cosh\!\left[\omega\left(\tau - \beta/2\right)\right]}{\sinh\left(\beta\omega/2\right)}.
\label{eq:M_Utau}
\end{equation}
Fourier transforming in the in-plane coordinates, and using the fact that the electrons lie at $z, z' < d$ and the liquid at $z > d$, we obtain
\begin{equation}
\mathcal{U}(\q, z, z', \tau) = v_{\q}\left[e^{-q|z-z'|} - e^{-q(2d - z - z')}\, g_{\ell}(\q, \tau)\right],
\label{eq:M_Uq}
\end{equation}
with the surface response function 
\begin{equation}
g_{\ell}(\q, \tau) = - v_\q \int_0^{+\infty} \d \bar z\, \d \bar z' \, e^{-q(\bar z + \bar z')} \chi_{\ell}(\q, \bar z, \bar z', \tau)
\label{eq:M_gdef}
\end{equation}
$\bar z$ being measured from the plane $z = d$. Equation~\eqref{eq:Uq} is equation~\eqref{eq:M_Uq} at $z = z' = 0$, written as a function of real frequency $\omega$. In practice the factor $e^{-2qd}$ is absorbed into the surface response function referred to the plane $z = 0$, $\tilde g_\ell(\q,\tau) = e^{-2qd} g_\ell(\q,\tau)$, which can be evaluated without introducing a dividing surface. Details of the derivation are in Supplementary Section~2.

\mhead{Dielectric response of the liquids.}
Molecular simulations of water on graphene~\cite{kavokineFluctuationinducedQuantum2022} show that the frequency dependence of $\tilde g_\ell$ depends only weakly on $q$ in the relevant $q$ range. We therefore write $\tilde g_{\ell}(\q, \omega) = \tilde g_{\ell}(\q,0)\, \varphi(\omega)/\varphi(0)$, with $\varphi(\omega) = (\epsilon_{\ell}(\omega) - 1)/(\epsilon_{\ell}(\omega) + 1)$. For the model systems, $\tilde g_{\ell}(\q, 0) = \varphi(0)\, e^{-2 qd}$ with $d = 1.5~\angstrom$; for real materials, $\tilde g_{\ell}(\q, 0)$ is computed from molecular dynamics (see below). For water, methanol and ethanol, $\varphi(\omega)$ is represented by a sum of damped harmonic oscillators, fitted to the low-frequency (up to 10~meV) parametrization of ref.~\cite{kindtFarInfraredDielectric1996} and to the experimental spectra (10~meV to 1~eV) of ref.~\cite{yuElectronCooling2023}, and constrained to the known static and optical permittivities (Supplementary Section~2.7).

\mhead{Electron gas within RPA.} We consider a 2D electron gas of density $n_\e = 10^{13}~\rm cm^{-2}$ and effective mass $m_\e$ equal to the free-electron mass, at $d = 1.5~\angstrom$ from water.
The charge susceptibility of Fig.~\ref{fig:1}e is 
\begin{equation}
\chi_\e(\q, \omega) = \chi_\e^0(\q, \omega)/[1 - \U_d(\q, \omega) \chi_\e^0(\q, \omega)],
\label{eq:chiRPA}
\end{equation}
where $\chi_\e^0$ is the susceptibility of non-interacting electrons and $\U_d$ is given by equation~\eqref{eq:Uq}. In the absence of liquid, the most salient feature in the RPA density response function of a 2DEG is a collective plasmon mode, whose dispersion $\omega_p(q) \approx \sqrt{n_\e e^2 q / (2 m_\e \epsilon_0)}$ traces the pole in equation~\eqref{eq:chiRPA}, with $n_\e$ the electron density and $m_\e$ the effective mass. Due to the factor $e^{-2qd}$ appearing in equation~\eqref{eq:Uq}, the charge response of the 2DEG is affected by the presence of the liquid only at wavevectors $q \lesssim 1/(2d)$. At these small wavevectors, the effect of water is to soften the plasmon mode, roughly according to $\omega_p(q) \mapsto \omega_p(q)\sqrt{1- \re{g_{\ell}(\omega_p(q))}}$, as shown in Fig.~\ref{fig:1}e. 

\mhead{Lattice model.}
The model of Fig.~\ref{fig:2} is a triangular lattice of constant $a = 6.72~\angstrom$ with nearest-neighbor hopping $t = 100~\rm meV$ and dispersion $E(\k) = -2t\left[\cos(\k\cdot\mathbf{a}_1) + \cos(\k\cdot\mathbf{a}_2) + \cos\left(\k\cdot(\mathbf{a}_1 + \mathbf{a}_2)\right)\right]$, of width $W = 9t$. Each site $\bR$ carries a $p_z$-like Wannier orbital, $w_\bR(\brho, z) \propto (z/a_0) \exp\{-\frac{1}{2}[(z/a_0)^2 + |\brho - \bR|^2/s^2]^{1/2}\}$, with $a_0$ the Bohr radius, truncated at $z > d$ and normalized. Retaining the density--density matrix elements of the interaction, the electronic effective action can be written in terms of the site densities $n(\bR,\tau)$:
\begin{equation}
\calS = \calS_0 + \frac{1}{2}\int_0^{\beta}\d\tau \d\tau' \sum_{\mathbf{R}, \mathbf{R}'} n(\mathbf{R}, \tau)\, \U(\mathbf{R}, \mathbf{R}', \tau - \tau')\, n(\mathbf{R}', \tau'),
\label{eq:S_lattice}
\end{equation}
$\U(\mathbf{R}, \mathbf{R}', \omega)$ is the interaction of equation~\eqref{eq:M_Uq} projected onto the Wannier basis. Its lattice Fourier transform is 
\begin{equation}
\U(\q, \omega) = \frac{1}{\mathcal{A}_c}\sum_{\G} v_{\q + \G}\left[\mathcal{V}(\q + \G) - |\mathcal{F}(\q + \G)|^2\, \tilde g_{\ell}(\q + \G, \omega)\right],
\label{eq:M_Ulattice}
\end{equation}
where the sum runs over reciprocal lattice vectors, $\mathcal{A}_c$ is the unit-cell area, and
\begin{equation}
\mathcal{V}(\q) = \int \d z \, \d z' \, F(\q, z)^*\, e^{-q|z - z'|}\, F(\q, z'), \qquad \mathcal{F}(\q) = \int \d z \, e^{q z}\, F(\q, z)
\end{equation}
are integrals of the orbital form factor $F(\q, z) = \int \d\brho \, e^{-i\q\cdot(\brho - \bR)}\, |w_{\bR}(\brho, z)|^2$. For point-like orbitals and a local response $g_\ell(\q,\omega) = g_\ell(\omega)$, the on-site liquid-mediated interaction reduces to the image-charge result $-e^2 g_\ell(\omega)/(8\pi\epsilon_0 d)$, which gives the estimate in equation~\eqref{eq:estimate_DU}. The Wannier projection is detailed in Supplementary Section~2.6.

\mhead{Extended dynamical mean-field theory.}
DMFT is a quantum embedding method, as it involves self-consistently mapping the lattice problem onto a single atom or impurity problem, embedded in an effective environment or bath \cite{Georges1996}. DMFT is restricted to lattice systems with purely on-site interactions, and captures exactly the local correlations arising from those interactions, while neglecting any non-local correlations. Its extended version (EDMFT) generalizes the embedding procedure to systems with non-local interactions \cite{sunExtendedDynamicalMeanfield2002}, as considered here. The EDMFT mapping takes the lattice action in equation~\eqref{eq:S_lattice} to the local ``impurity'' action 
\begin{equation}
\calS_{\rm loc} = \int_0^{\beta} \d \tau \d \tau' \sum_{\sigma} \bar c_{\sigma}(\tau)\left[ ( \partial_\tau - \mu)\delta_{\tau - \tau'} + \Delta(\tau - \tau') \right] c_{\sigma}(\tau') + \frac{1}{2}\int_0^{\beta} \d \tau \d \tau' n(\tau) \mathcal{D}(\tau - \tau') n(\tau'), 
\label{eq:M_Sloc}
\end{equation}
where $\bar c_{\sigma}, c_{\sigma}$ are the electron creation and annihilation fields on the impurity, $\sigma$ is the spin index, $\mu$ is the chemical potential, and $n = \sum_{\sigma} \bar c_{\sigma} c_{\sigma}$ is the electron density. The hybridization function $\Delta(\tau)$ and the density--density interaction $\mathcal{D}(\tau)$ are determined by self-consistency conditions of the form 
\begin{align}
    \Delta (\tau) &= \mathcal{F}[\langle c_{\sigma}(\tau) \bar c_{\sigma}(0) \rangle_{\Delta, \mathcal{D}}, \, E(\k)],
    \label{eq:sc1} \\
    \mathcal{D}(\tau) &= \mathcal{G}[\langle n(\tau) n(0) \rangle_{\Delta, \mathcal{D}}, \, \U(\q, \tau)],
    \label{eq:sc2}
\end{align}
where $\langle \cdot \rangle_{\Delta, \mathcal{D}}$ denotes an average value taken with respect to the action $\calS_{\rm loc}$ with parameters $\Delta$, $\mathcal{D}$.
The functionals $\cal F$ and $\cal G$ are written out explicitly in Supplementary Sections~3.1 and~3.2. 

Once the conditions in equations~\eqref{eq:sc1}--\eqref{eq:sc2} have been satisfied, the electron Green's function in the lattice problem is obtained as
\begin{equation}
G(\k, \omega) = \frac{1}{(\omega + i0^+) + \mu - E(\k) - \Sigma_{\rm imp}(\omega)}
\label{eq:G_DMFT}
\end{equation}
where $\Sigma_{\rm imp}(\omega)$ is the self-energy of the impurity problem, which captures the effect of local correlations at the single-particle level. In practice, the loop is iterated until the relative changes of $\Delta$ (and of $\mathcal{D}$ in EDMFT) between consecutive iterations fall below 1\% (2\%). At fixed filling, the chemical potential is adjusted at every iteration by bisection, at fixed self-energy. Fourier transforms between imaginary time and Matsubara frequencies use the discrete Lehmann representation~\cite{Kaye2022DLR}. Further details are given in Supplementary Sections~3.3 and~3.6.

\mhead{Impurity solver.}
The impurity problem is solved by continuous-time quantum Monte Carlo in the hybridization expansion~\cite{gullContinuoustimeMonte2011}, using our TRIQS-based implementation~\cite{Kavokine2025} of the segment algorithm (CTSEG) for retarded density--density interactions~\cite{otsukiSpinbosonCoupling2013,wernerDynamicalScreeningCorrelated2016}. For a single orbital, all configuration weights are positive, so that the algorithm is free of the fermionic sign problem. To ensure ergodicity when the retarded interaction is strongly attractive (bipolaron phase), we added two Monte Carlo updates to the set of ref.~\cite{otsukiSpinbosonCoupling2013}, which insert or remove simultaneously one segment for each spin; they were benchmarked against exact diagonalization. We measure the impurity Green's function, the improved estimator of the self-energy~\cite{hafermannImprovedEstimators2012}, the charge susceptibility $\chi_{\rm imp}(\tau)$, and the two- and three-frequency two-particle correlation functions from which the vertex is obtained; the latter measurements were implemented for this work. Details are in Supplementary Section~3.4.

\mhead{Charge susceptibility.}
The lattice charge susceptibility is obtained from the Bethe--Salpeter equation with the irreducible vertex of the impurity in the charge channel~\cite{hafermannCollectiveChargeExcitations2014}, solved in its dual formulation~\cite{vanloonDBSE2024}, whose error decreases as the inverse cube of the number of fermionic frequencies. The BSE generalizes the RPA-Dyson equation~\eqref{eq:chiRPA} to correlated systems. In EDMFT, the impurity vertex already contains the local interaction $\mathcal{D}$, which is replaced by the lattice interaction: denoting by $\chi_\Gamma(\q, i\omega_l)$ the solution of the Bethe--Salpeter equation with the impurity vertex,
\begin{equation}
\chi(\q, i\omega_l) = \left[\chi_\Gamma(\q, i\omega_l)^{-1} + \mathcal{D}(i\omega_l) - \U(\q, i\omega_l)\right]^{-1}.
\end{equation}
This approximation reduces to RPA at weak coupling, is thermodynamically consistent~\cite{vanloonThermodynamicConsistency2015} and conserves charge in the long-wavelength limit~\cite{vanloonPlasmonsStronglyCorrelated2014}. The local susceptibility and density of states are the Brillouin zone averages $\chi(\omega) = \langle \chi(\q,\omega)\rangle_{\rm BZ}$ and $A(\omega) = -\langle \im{G(\k,\omega)}\rangle_{\rm BZ}/\pi$. Further details are provided in Supplementary Section~3.5. 

\mhead{Analytic continuation.}
Real-frequency spectra are obtained from imaginary-axis data with the maximum entropy method~\cite{JARRELL1996}, as implemented in \texttt{ana\_cont}~\cite{KAUFMANN2023}, with the $\chi^2$-kink criterion for the regularization parameter; each spectrum is transformed back to the imaginary axis to check its consistency with the input data. The only exception is $\rm WSe_2/WS_2$ in contact with water (Fig.~\ref{fig:4}c), for which the quasielastic peak is reconstructed from the imaginary-time analysis described below, as analytic continuation becomes unreliable when $\gamma \ll T$. All quantitative values of the quasielastic peak width (Fig.~\ref{fig:3}d) are extracted directly from imaginary-time data and do not rely on analytic continuation. Further details are given in Supplementary Section~3.6.1. 

In Fig.~\ref{fig:3}a, the fraction of spectral weight of the impurity charge susceptibility at thermal frequencies is determined directly from imaginary-time data. We define it as the ratio 
\begin{equation}
\frac{\beta \cdot \chi_{\rm imp}(\tau = \beta/2)}{\chi_{\rm imp}(i\omega_l = 0)} = \frac{\frac{\beta}{\pi}\int_{0}^{\infty}\d\omega\, \frac{\im{\chi(\omega)}}{\sinh(\beta \omega /2)}}{\frac{2}{\pi} \int_{0}^{\infty}\d\omega\, \frac{\im{\chi(\omega)}}{\omega}},
\end{equation}
as per the spectral representation and the Kramers--Kronig relation. 

\mhead{Hopping model of the quasielastic peak.}
At $t=0$ each site is a Hubbard--Holstein atom, whose partition function is known exactly (Supplementary Section~4.1); the variance of its occupation is that of a Hubbard atom with the static interaction $\U(0)$,
\begin{equation}
\mathrm{Var}(\hat n) = \frac{\zeta \left[\zeta + \cosh(\beta \delta \mu)\right]}{\left[1 + \zeta \cosh (\beta \delta \mu)\right]^2}, \qquad \zeta = e^{-\beta\,\U(0)/2},
\end{equation}
where $\delta\mu$ is the chemical potential measured from half filling. The single-particle spectral function in the atomic limit consists of Gaussian peaks of width $\sqrt{\Delta \U\, T}$ (inhomogeneous broadening by the thermal fluctuations of the oscillator); at low filling, the removal peak of a singly occupied site is shifted by $\Delta \U$ below the addition peak of an empty site (Supplementary Section~4.2).

For small $t$ and negligible double occupation, the site occupations follow a classical master equation in which an electron hops at rate $k$ to an empty neighboring site (Supplementary Section~4.3). The density structure factor then decays as a function of time $\theta$ according to $S_{\q}(\theta) \propto e^{-\Gamma_{\q}\theta}$ with $\Gamma_{\q}=k\sum_{\bm\delta}(1-e^{i\q\cdot\bm\delta})$, the sum running over the $z = 6$ bond vectors. At small $q$, $\Gamma_q \approx q^2 zk a /4$, with $a = | \bm{\delta} |$, which defines the electron diffusion coefficient $D = zka/4$. At short times, the local structure factor decays as $S(\theta) \approx \mathrm{Var}(\hat n)\, e^{-zk\theta}$. The classical fluctuation--dissipation theorem, $\im{\chi(\omega)} = -\omega S(\omega)/(2T)$ for $\omega \ll T$ with our sign convention, then gives equation~\eqref{eq:chi_gamma}. For the single-bond hopping rate, we use the Landau--Zener expression~\cite{oberhoferRevisitingElectronic2012,newtonElectronTransfer1984}
\begin{equation}
k = \frac{\kappa\, \omega_0}{2 \pi}\, \Gamma_N\, e^{- (\Delta \U - 2t)^2/(4\lambda T)}, \qquad \kappa = \frac{2 p}{1 + p}, \quad p = 1 - e^{-2 \pi \eta},
\end{equation}
where $\eta$ is the adiabaticity parameter given in the main text, and 
\begin{equation}
\Gamma_N =  [(2 T/\omega_0) \sinh (\omega_0/2T)]^{1/2} \exp \{ - \lambda\, [ \omega_0^{-1} \tanh (\omega_0/4T) - 1/(4T) ] \}
\end{equation}
is the nuclear tunneling factor. To lowest order in $t$ ($\eta \ll 1$), this reduces to equation~\eqref{eq:gamma_Marcus}.

\mhead{Quasielastic peak from imaginary-time data.}
Consider the Debye peak charge susceptibility of equation~\eqref{eq:chi_gamma}. 
Its imaginary-time form follows from the spectral representation
\begin{equation}
  \chi(\tau)=\frac{1}{\pi}\int_{0}^{\infty}\d\omega\, \im{\chi(\omega)} \,
  \frac{\cosh\!\big[\omega(\beta/2-\tau)\big]}{\sinh(\beta\omega/2)}.
  \label{eq:spectral}
\end{equation}
For $\gamma\ll T$ this gives, to first order in $\gamma\beta$,
\begin{equation}
  \chi(\tau)\simeq - \frac{\chi_0}{\beta}
  \left[1-\frac{\gamma\beta}{\pi}\,\ln\!\Big(2\sin\frac{\pi\tau}{\beta}\Big)\right].
  \label{eq:chitau}
\end{equation}
Defining $u(\tau) = - \ln \sin (\pi \tau / \beta)$, 
\begin{equation}
\chi(\tau)  \approx \chi(\beta/2) + \frac{\gamma \beta}{\pi} u(\tau) \qquad \text{with} \qquad \chi(\beta/2) \approx - \frac{\chi_0}{\beta} \left[1-\frac{\gamma\beta}{\pi} \ln 2 \right]. 
\end{equation}
The values of $\gamma$ and $\chi_0$ reported in Fig.~\ref{fig:3}d and Extended Data Fig.~7 are determined from the value of $\chi(\beta/2)$ and the slope of $\chi(u)$ versus $u$ around $u = 0$ ($\tau = \beta /2$). This procedure is strictly valid as long as $\gamma \ll T$ (generally the case with our data) and in the absence of contamination by high-energy modes in the thermal window $\omega \lesssim T$. The latter is most likely to occur when $\gamma \sim T$, where our procedure can be compared with the peak width measured by directly fitting the analytically continued $\im{\chi(\omega)}$, showing good agreement (Extended Data Fig.~6). The agreement deteriorates when $\gamma \ll T$: there, the analytic continuation struggles, but the direct imaginary-time extraction is comfortably in its validity range. 

\mhead{Interaction in real materials.}
For $\rm NbSe_2$ and $\rm Nb_3Br_8$, we start from the DFT band structure of the monolayer, construct the Wannier orbital of the band that crosses the Fermi level, and evaluate within cRPA~\cite{Aryasetiawan2004,miyakeScreenedCoulomb2008} the Coulomb interaction partially screened by all transitions except those within the target band. Its projection onto the Wannier basis, $U(\q,\omega)$, defines $\epsilon_{\rm cRPA}(\q, \omega) = V(\q)/U(\q,\omega)$, with $V(\q)$ the projected bare interaction (Supplementary Section~5.2). Water modifies the Coulomb kernel by a term that factorizes in $z$ and $z'$, which allows the Dyson equation for the mutual screening of the water and of the interband transitions to be solved in closed form. Assuming that the $z$-dependence of the cRPA polarization follows that of the Wannier form factors, and retaining the first term of the sum over reciprocal lattice vectors, we obtain the Wannier-projected interaction as (Supplementary Section~5.1)
\begin{equation}
    \U(\q,\omega) = \frac{V(\q)\left[1-\bar g(\q,\omega)\right]}{1 - \left[1-\bar g(\q,\omega)\right] \left[1-\epsilon_{\rm cRPA}(\q,\omega)\right]},
    \label{eq:Uq_cRPA}
\end{equation}
which reduces to the cRPA interaction for $\bar g \to 0$ and to equation~\eqref{eq:M_Ulattice} for $\epsilon_{\rm cRPA} \to 1$. Here $\bar g$ is the surface response function of the environment as seen by the Wannier orbitals. With water only, $\bar g = \bar g_\ell \equiv [|\mathcal{F}(\q)|^2/\mathcal{V}(\q)]\, \tilde g_{\ell}(\q,\omega)$. With, in addition, a metallic gate at a distance $d_g$ below the material, separated from it by a dielectric of permittivity $\epsilon_g$ that starts at a distance $d_s$,
\begin{equation}
    \bar g = \frac{|\mathcal{F}(\q)|^2}{\mathcal{V}(\q)}\,
    \frac{\tilde g_{\ell} + g_s - 2\,\tilde g_{\ell}\,g_s}
         {1 - \tilde g_{\ell}\,g_s}, \qquad g_s(\q) = e^{-2qd_s}\,\frac{\epsilon_g\coth[q(d_g - d_s)] - 1}{\epsilon_g\coth[q(d_g - d_s)] + 1}.
\end{equation}
We use $\epsilon_g = 4$ (approximate value for hBN~\cite{reganMottGeneralized2020}) and $d_g = 3.4~\rm nm$ for both $\rm Nb_3Br_8$ and $\rm WSe_2/WS_2$; $d_s$ is set by the half-thickness of the material. 

\mhead{Model of the $\rm WSe_2/WS_2$ heterobilayer.}
We use the parametrization of ref.~\cite{tanDopingWignerMott2023} for the low-energy model of a $\rm WSe_2/WS_2$ heterobilayer: triangular lattice with spacing $a = 7.9~\rm nm$, nearest-neighbor hopping $t = 1.9~\rm meV$ and Gaussian Wannier orbitals of width $w = 1~\rm nm$:
\begin{equation}
\psi(\mathbf{r}) = \frac{1}{\pi^{3/4}w h^{1/2}}
\exp\!\left[-\frac{x^2 + y^2}{2\, w^2} - \frac{z^2}{2\, h^2}\right],
\end{equation}
where we take $h = 4~\angstrom$. 
We model the interband screening by embedding the Wannier orbitals into a dielectric slab of permittivity $\epsilon_s$ and width $2 d_s = 14.5~\angstrom$ (spacing of $6.5~\angstrom$ between the layers plus $4~\angstrom$ on either side). We place the origin at the midplane of the slab, which occupies $-d_s<z<d_s$, so that the two layers sit at $z=\pm 3.25~\angstrom$.
Above the material, we place water, described by its dielectric function $\epsilon_{\ell}(\omega)$; the $4~\angstrom$ ``padding'' is an effective water--electron distance that sets the momentum dependence of the surface response function. Below the material, we place a dielectric of permittivity $\epsilon_g$, terminated at $z = -d_g$ by a metallic gate (see Extended Data Fig.~12).
We denote as
\begin{equation}
r_{\ell}(\omega) = \frac{\epsilon_s-\epsilon_{\ell}(\omega)}{\epsilon_s+\epsilon_{\ell}(\omega)}
\qquad \text{and} \qquad
r_s(q) = \frac{\epsilon_s-\epsilon_g\coth(q (d_g-d_s))}{\epsilon_s+\epsilon_g\coth(q (d_g-d_s))}
\end{equation}
the evanescent wave reflection coefficients on the top and bottom boundaries, respectively. Then, the Coulomb kernel inside the slab is given by
\begin{equation}
\U(q,z,z',\omega) = \frac{e^2}{2\epsilon_0\epsilon_s q}\,
\frac{e^{-q|z-z'|}
+ r_{\ell}\, e^{-q(2d_s-z-z')}
+ r_s\, e^{-q(2d_s+z+z')}
+ r_{\ell} r_s\, e^{-q(4d_s-|z-z'|)}}
{1-r_{\ell} r_s\, e^{-4qd_s}} .
\end{equation}
The Wannier-projected interaction, which is the input for the EDMFT calculation, is then obtained according to 
\begin{equation}
\U(\q, \omega) = \frac{1}{\mathcal{A}_c}\sum_{\mathbf{G} \in \rm RL} \int \d z \, \d z' \; F(\q + \mathbf{G}, z)^*\; \U(\q + \mathbf{G}, z, z', \omega)\; F(\q + \mathbf{G}, z'),
\label{eq:M_WS}
\end{equation}
where the $F(q,z)$ are the orbital form factors defined above. We use equation~\eqref{eq:M_WS} to test the influence of $\epsilon_s$ on the water--electron coupling. When $\epsilon_s$ is varied between 2 and 10, $\Delta \U_{\rm eff}$ changes between $140~\rm meV$ and $90~\rm meV$: the material is in the strong coupling regime regardless of the $\epsilon_s$ value. For simplicity, we choose $\epsilon_s = \epsilon_g = 4$, which gives $\Delta \U_{\rm eff} \approx 130~\rm meV$. 

\mhead{Surface response of water from molecular dynamics.}
Given a material-specific MD trajectory, the static surface response function is obtained from the equal-time fluctuations of the surface-weighted charge density of water, $\bar n_{\ell}(\q) = \sum_i Z_i\, e^{i\q \cdot \brho_i} e^{-q z_i}$, where $Z_i$ is the partial charge of atom $i$ in the SPC/E model ($-0.84e$ for oxygen, $0.42e$ for hydrogen):
\begin{equation}
\tilde g_{\ell}(\q,0) = \frac{e^2}{2\epsilon_0 q\, \kB T\, \mathcal{A}}\, \langle\delta \bar n_{\ell}(\q)\, \delta \bar n_{\ell}(-\q)\rangle ,
\label{eq:M_gl}
\end{equation}
with $\mathcal{A}$ the area of the simulation box and $z$ measured from the midplane of the material. Multiplied by the Wannier form factors, it gives $\bar g_{\ell}(q,0)$ (Extended Data Fig.~13). Equation~\eqref{eq:M_gl} is derived in Supplementary Section~5.1.4; details of the MD simulations and the surface response function fitting procedure are described in Supplementary Section~5.3. 

\mhead{Embedding calculations for $\rm Nb_3Br_8$.}
For Nb$_3$Br$_8$ electron-doped slightly away from half filling, with $\langle n \rangle = 1 + x$ electrons per site, our EDMFT calculations
predict a charge-ordering instability: the charge susceptibility obtained from
the BSE diverges at the K point already for doping $x$ of a few percent, and the
EDMFT self-consistency fails to converge beyond $x \sim 0.1$. We attribute this to the local approximation of the polarization, which amounts to a mean-field treatment of the ordering transition that tends to overestimate the transition temperature~\cite{pankovSemiclassicalAnalysis2002}. Indeed, the incipient order seems spurious: given the structure of the EDMFT/BSE equations, the instability always appears at the minimum of the lattice interaction
$\U(\q)$, i.e.\ at the K point, independently of the carrier density, whereas a
crystal of dilute carriers would have a period set by their mean spacing.

To determine whether the doped carriers actually order at $T = 300~\rm K$, we
treat them as a classical two-dimensional one-component plasma with areal density
$n_{\rm 2D} = x/\mathcal{A}_c = 2x/(\sqrt{3}a^2)$, where $\mathcal{A}_c$ is the unit-cell area -- which is reasonable given the small bandwidth $W \sim 4T$, and that quantum fluctuations should only reduce the ordering tendency. 
Such a system crystallizes when the coupling parameter
$\Gamma = e^2\sqrt{\pi n_{\rm 2D}}/(4\pi\epsilon_0\epsilon_{\rm eff}\kB T)$ exceeds
$\Gamma_m \approx 125$~\cite{gannMonteCarlo1979}. An
upper bound on the melting temperature is obtained by assuming that the doped carriers interact through a potential $V(\r) = e^2/(4 \pi \epsilon_0 \epsilon_{\rm eff} r)$, which for $\epsilon_{\rm eff} = 2.92$ exceeds the true interaction $\U(\r)$ for any $\r$, with or without liquid. With $a = 7.09~\angstrom$, this
gives $T_m \lesssim \unit[123]{K}\times\sqrt{x}$, i.e.\ $T_m \lesssim \unit[39]{K}$ at
the doping $x = 0.1$ considered in the main text. This is well below $300~\rm K$ and we thus conclude that the EDMFT
instability is an artifact: at this temperature, the dilute charge carriers are only weakly correlated with each other. 

We therefore solve the low-energy model within pure DMFT, with an on-site
interaction that retains the physically relevant part of the non-local interaction. In the dry case, we simply use the on-site static $U$: its exact value is not crucial, since it is more than 10 times the bandwidth. In the presence of water, we use $\U(\omega) = \U(\omega)_{\rm on-site} - \U(\omega)_{\rm nearest-neighbor}$, which sets the reorganization energy for hydropolaron hopping (Fig.~\ref{fig:3}e).  

\mhead{Use of artificial intelligence.} Generative AI (Anthropic Claude) was used to help condense the main text and to draft the Methods section as a condensed version of the Supplementary Information. The resulting draft was thoroughly checked and edited by the authors. 

\vskip0.5cm
\noindent{\bf \large Acknowledgments} \\
We thank Olivier Parcollet, Antoine Georges, Miguel Morales and Mischa Bonn for helpful discussions. H.L. and N.K. acknowledge support from the Max Planck Society, and from SNSF grant 10.007.049. The Flatiron Institute is a division of the Simons Foundation. M.R. acknowledges support from the Vidi ENW research programme of the Dutch Research Council (NWO) [Grant DOI: 10.61686/YDRHT18202] with File No. VI.Vidi.233.077 and computing time made available on the high-performance computer Otus at the NHR Center Paderborn Center for Parallel Computing (PC2).

\vskip0.5cm
\noindent{\bf \large Author contributions} \\
N.K. conceived and supervised the project. H.L. developed the quantum embedding code with contributions from N.K., carried out the calculations and analyzed the data. J.M. developed and implemented the triangular lattice model. M.R. carried out the cRPA calculations. M.J.G. carried out the molecular dynamics simulations, supported by DFT calculations carried out by B.X.S., with supervision from V.K. E.v.L. and N.K. developed the theoretical model. H.L. and N.K. wrote the paper. All authors discussed the results and commented on the manuscript. 

\vskip0.5cm
\noindent{\bf \large Data availability} \\
All data and code associated with the paper are available on Zenodo, DOI:10.5281/zenodo.24686023. The CTSEG impurity solver is available on GitHub (version 4.0.1, \texttt{https://github.com/TRIQS/ctseg}). 

\vskip0.5cm
\noindent{\bf \large Competing interests} \\
The authors declare no competing interests. 

\bibliography{references}

\clearpage

\end{document}


\begin{titlepage}

\begin{center}
\large Supplementary information for: \par\nobreak
\vspace{20pt}\hrule\vspace{10pt}
\huge\textbf{
Interfacial water solvates electrons in narrow-band 2D materials} \par\nobreak
\vspace{10pt}\hrule\vspace{.6cm}
 \vspace{.5cm} 
\large H. Lu, J. Mandriota, M. Gawkowski, B. Shi, V. Kapil, \\ E. van Loon, M. R\"osner and N. Kavokine  \\
\vspace{1cm}
\end{center}
\tableofcontents
\end{titlepage}

\section{Notations and conventions}
\label{SI:notations}

We will use the following conventions for the Fourier transform:
\begin{align}
    f(\q) = \int \d^2\rr \, f(\rr)e^{-i\q\cdot\rr}  \ \ &, \ \ f(\rr) = \frac{1}{(2\pi)^2}\int \d^2\q \, f(\q) e^{i\q\cdot\rr} \ \ ;
\\
    f(\omega) = \int_{-\infty}^\infty \d t f(t) e^{i\omega t} \ \ &, \ \ f(t) = \frac{1}{2\pi} \int_{-\infty}^\infty \d\omega f(\omega) e^{-i\omega t} \ \ ;
\\
    f(i\nu_n) = \int_0^\beta \d\tau f(\tau) e^{i\nu_n \tau} \ \ &, \ \ f(\tau) = \frac{1}{\beta}\sum_{n=-\infty}^\infty f(i\nu_n) e^{-i\nu_n \tau} \ \ .
    \label{eq:MatsubaraFourier}
\end{align}
For Grassman fields, 
\begin{equation}
c(i\nu_m) = \int_0^\beta \d\tau\, e^{i\nu_m\tau} c(\tau) \quad \mathrm{and} \quad \bar c(i\nu_m) = \int_0^\beta \d\tau\, e^{-i\nu_m\tau} \bar c(\tau).
\end{equation}

Unless otherwise specified, we work in SI units with $\hbar = k_{\rm B} = 1$. We denote the temperature as $T$, and $\beta = 1/T$. $\omega_l = 2l \pi / \beta$ denote bosonic Matsubara frequencies, and $\nu_n = (2 n + 1) \pi / \beta$ denote fermionic Matsubara frequencies. For a function $f(\bR)$ defined on lattice sites $\bR$, the Fourier transform $f(\q)$ is defined for $\q$ in the first Brillouin zone (FBZ): 
\begin{align}
    f(\q) = \sum_{\bR} e^{-i \q \cdot \bR} f(\bR)  \ \ &, \ \ f(\bR) = \frac{\mathcal{A}_c}{(2\pi)^2}\int_{\rm FBZ} \d^2\q \, f(\q) e^{i\q\cdot\bR},  
\end{align}
where $\mathcal{A}_c$ is the unit cell area.

\section{Liquid-mediated electron-electron interaction}
\label{SI:effective_action}

In this Section, we derive Eq.~\textup{(1)} of the main text and Eqs.~\textup{(8)}--\textup{(10)} of the Methods: starting from the Keldysh field theory of coupled liquid-electron charge fluctuations~\cite{kavokineFluctuationinducedQuantum2022,sutterFluctuationinducedQuantum2026}, we integrate out the liquid degrees of freedom and obtain an effective electronic action containing a retarded, liquid-mediated electron-electron interaction. We then show that, at thermal equilibrium, this action may be Wick-rotated to imaginary time, and we express the resulting interaction kernel in terms of the liquid's surface response function.

\subsection{Geometry, degrees of freedom and assumptions}
\label{SI:assumptions}

We consider a 2D material occupying the plane $z=0$, whose electronic degrees of freedom are described by the Grassmann fields $\psi_{\sigma}(\r,t)$, $\psibar_{\sigma}(\r,t)$ with $\sigma = \uparrow,\downarrow$, and electron density $n_{\e}(\r,t) = \sum_{\sigma}[\psibar_{\sigma}\psi_{\sigma}](\r,t)$. The half-space above the material is filled with a liquid, described \emph{solely} by its fluctuating charge density $n_{\ell}(\r,t)$. We write $\r = (\brho, z)$ and denote by $d$ the distance of closest approach of the liquid charge to the material, so that $n_{\ell}(\r,t) \equiv 0$ for $z < d$. Physically, $d$ absorbs both the standoff of the first liquid layer and the spatial extension of the electronic orbitals normal to the plane (see Sec.~\ref{sec:SI_toy_model} for the systematic treatment through Wannier form factors).

The derivation below rests on four assumptions.

\begin{enumerate}
\item[(i)] \emph{Gaussian liquid fluctuations.} The charge density $n_{\ell}$ is a Gaussian random field, so that its statistics are entirely specified by its retarded linear response function $\chi^{\R}_{\ell}(\r,\r',t-t')$ -- defined by $\langle n_{\ell}(\r,t)\rangle = \int \d t' \d \r' \, \chi^{\R}_{\ell}(\r,\r',t-t')\phi_{\ext}(\r',t')$ -- together with its structure factor $S_{\ell}(\r,\r',t-t') = \langle n_{\ell}(\r,t) n_{\ell}(\r',t')\rangle$, the two being related by the fluctuation-dissipation theorem (FDT). This is the only input required from the liquid. Non-Gaussian corrections would generate three- and four-point vertices upon integrating out $n_\ell$, which we neglect.
\item[(ii)] \emph{No charge transfer.} The supports of $n_{\e}$ and $n_{\ell}$ do not overlap ($d$ exceeds the extent of the electronic wavefunctions), so that the two subsystems are coupled exclusively through the Coulomb interaction and the electron number in the 2D material is separately conserved. This is what allows the liquid to be eliminated exactly in favor of an electron-electron interaction; electrochemical charge transfer would instead require a hybridization term.
\item[(iii)] \emph{Instantaneous Coulomb coupling.} We neglect retardation and work with the longitudinal Coulomb kernel $V(\r-\r') = e^2/(4\pi\epsilon_0|\r-\r'|)$ only. This is legitimate as long as the relevant in-plane momenta satisfy $q \gg \omega/c$, which holds by many orders of magnitude for the molecular frequencies $\omega \lesssim 1~\rm eV$ and momenta $q \gtrsim 0.1~\rm nm^{-1}$ of interest here.
\item[(iv)] \emph{Equilibrium.} The liquid is at rest and in thermal equilibrium at temperature $T = 1/(\kB\beta)$. This assumption is used only in Sec.~\ref{SI:wick}, to perform the Wick rotation; it is \emph{not} used in Secs.~\ref{SI:keldysh}--\ref{SI:integrate}, where we derive the electronic effective action in the presence of a liquid in general non-equilibrium conditions. For instance, in the presence of a liquid flow at interfacial velocity $\v$, the liquid correlators acquire a Doppler shift $\chi_{\ell}(\q,z,z',\omega) \mapsto \chi_{\ell}(\q,z,z',\omega - \q\cdot\v)$, the FDT is violated, and one must remain on the Keldysh contour -- this is the regime relevant to quantum friction~\cite{kavokineFluctuationinducedQuantum2022}, but not to the present Article.
\end{enumerate}

\subsection{Keldysh action of the coupled liquid-electron system}
\label{SI:keldysh}

We briefly recall the construction of Refs.~\cite{kavokineFluctuationinducedQuantum2022,sutterFluctuationinducedQuantum2026}. On the closed time contour, the fields are doubled into forward and backward components, and it is convenient to rotate to the causal basis: for the fermions, $\psi^{1,2} = (\psi^+\pm\psi^-)/\sqrt2$ and $\psibar^{1,2} = (\psibar^+\mp\psibar^-)/\sqrt2$; for a real bosonic field such as a density, one defines the ``classical'' and ``response'' (or ``quantum'') components
\begin{equation}
n = \frac{n^+ + n^-}{2}, \qquad \tilde n = \frac{n^+ - n^-}{\hbar}.
\label{eq:SI_keldysh_rotation}
\end{equation}
The $1/\hbar$ in the response field ensures a smooth classical limit, in which $\tilde n$ becomes the MSRJD auxiliary field.

Under assumption (i), the generalized Langevin dynamics of $n_{\ell}$ admit an exact path-integral (MSRJD) representation, which upon formal quantization -- i.e.\ upon replacing the classical FDT by its quantum counterpart -- yields the Gaussian liquid action
\begin{equation}
\calS_{\ell}[\bn_{\ell}] = \frac{1}{2}\int \d x \d x' \left[\bn_{\ell}\cdot \bm{\chi}_{\ell}^{-1}\cdot \bn_{\ell}\right](x,x'),
\qquad
\bn_{\ell} = (n_{\ell}, \, \tilde n_{\ell}),
\qquad
\bm{\chi}_{\ell} =
\begin{pmatrix}
-i S_{\ell} & \chi^{\R}_{\ell} \\[2pt]
\chi^{\A}_{\ell} & 0
\end{pmatrix},
\label{eq:SI_Sl}
\end{equation}
where $x = (\r,t)$, $\chi^{\A}_{\ell}(x,x') = \chi^{\R}_{\ell}(x',x)$, and the quantum FDT reads
\begin{equation}
S_{\ell}(\r,\r',\omega) = -\hbar\coth\!\left(\frac{\hbar\omega}{2\kB T}\right)\im{\chi^{\R}_{\ell}(\r,\r',\omega)}.
\label{eq:SI_FDT_chi}
\end{equation}
Concretely, Eq.~\eqref{eq:SI_Sl} amounts to representing each charge fluctuation mode of the liquid as a harmonic oscillator coupled to a Caldeira-Leggett bath -- whose elementary excitations are the \emph{hydrons} -- and quantizing these oscillators. 

The electrons, in turn, are described by the standard Keldysh action of an interacting electron gas, and the two subsystems are coupled by the Coulomb term: from the liquid's viewpoint the electrons generate the external potential $\phi_{\ext}(x) = -\int \d x' V(x-x')n_{\e}(x')$, and vice versa. Altogether,
\begin{equation}
\begin{aligned}
\calS[\bpsi,\bpsibar,\bn_{\ell}] =\; & \frac{1}{\hbar}\int \d x \d x' \sum_{\sigma}\left[\bpsibar_{\sigma}\cdot\G^{-1}_{0,\sigma}\cdot\bpsi_{\sigma}\right](x,x')
+ \frac{1}{2}\int \d x \d x' \left[\bn_{\ell}\cdot\bm{\chi}_{\ell}^{-1}\cdot\bn_{\ell}\right](x,x') \\
& - \int \d x \d x' \, V(x-x')\,\tilde n_{\e}(x) n_{\e}(x')
+ \int \d x \d x' \, V(x-x')\left[\tilde n_{\e}(x) n_{\ell}(x') + \tilde n_{\ell}(x) n_{\e}(x')\right],
\end{aligned}
\label{eq:SI_Sew}
\end{equation}
with $V(x-x') \equiv V(\r-\r')\delta(t-t')$ and $\G_0$ the bare electronic Green's function matrix in Keldysh space. Eq.~\eqref{eq:SI_Sew} is the starting point of our derivation.

\subsection{Gaussian integration over the liquid charge fluctuations}
\label{SI:integrate}

The liquid fields appear at most quadratically in Eq.~\eqref{eq:SI_Sew}, and may therefore be integrated out exactly. It is convenient to introduce the electronic Coulomb potentials
\begin{equation}
\varphi_{\e}(x) = \int \d x' \, V(x-x') n_{\e}(x'),
\qquad
\tilde\varphi_{\e}(x) = \int \d x' \, V(x-x') \tilde n_{\e}(x'),
\end{equation}
so that the last term of Eq.~\eqref{eq:SI_Sew} takes the form of a source term $\int \d x \, \bm{J}\cdot\bn_{\ell}$, with the source doublet
\begin{equation}
\bm{J} = (\tilde\varphi_{\e}, \, \varphi_{\e}).
\end{equation}
Using the Gaussian identity $\int D[\bn_\ell]\, e^{i\left(\frac12 \bn_{\ell}\cdot\bm{\chi}_{\ell}^{-1}\cdot\bn_{\ell} + \bm{J}\cdot\bn_{\ell}\right)} = e^{-\frac{i}{2}\bm{J}\cdot\bm{\chi}_{\ell}\cdot\bm{J}}$ -- where the normalization constant is unity by the causality structure of the Keldysh path integral, $Z = 1$ -- we obtain the induced contribution to the action,
\begin{equation}
\calS_{\rm ind} = -\frac{1}{2}\int \d x \d x'\left[\bm{J}\cdot\bm{\chi}_{\ell}\cdot\bm{J}\right](x,x').
\end{equation}
Expanding the matrix product and using $\int \varphi_{\e}\chi^{\A}_{\ell}\tilde\varphi_{\e} = \int \tilde\varphi_{\e}\chi^{\R}_{\ell}\varphi_{\e}$, the two off-diagonal terms add up and
\begin{equation}
\calS_{\rm ind} = -\int \d x \d x' \, \tilde\varphi_{\e}(x)\,\chi^{\R}_{\ell}(x,x')\,\varphi_{\e}(x')
\;+\; \frac{i}{2}\int \d x \d x' \, \tilde\varphi_{\e}(x)\, S_{\ell}(x,x')\,\tilde\varphi_{\e}(x').
\label{eq:SI_Sind}
\end{equation}
Defining the liquid-mediated interaction kernels
\begin{equation}
\U^{\R,\A,\S}_{\ell}(x,x') = \int \d y \, \d y' \, V(x - y)\, \left\{\chi^{\R}_{\ell}, \chi^{\A}_{\ell}, S_{\ell}\right\}(y,y')\, V(y'-x'),
\label{eq:SI_Ul}
\end{equation}
and adding the direct Coulomb term of Eq.~\eqref{eq:SI_Sew}, the electronic action becomes
\begin{equation}
\begin{aligned}
\calS_{\e}^{\rm eff} =\; & \frac{1}{\hbar}\int \d x \d x' \sum_{\sigma}\left[\bpsibar_{\sigma}\cdot\G^{-1}_{0,\sigma}\cdot\bpsi_{\sigma}\right](x,x') \\
& - \int \d x \d x' \, \tilde n_{\e}(x)\,\U^{\R}(x,x')\, n_{\e}(x')
+ \frac{i}{2}\int \d x \d x' \, \tilde n_{\e}(x)\, \U^{\S}(x,x')\, \tilde n_{\e}(x'),
\end{aligned}
\label{eq:SI_Seff_keldysh}
\end{equation}
with the total interaction
\begin{equation}
\U^{\R}(x,x') = V(\r-\r')\delta(t-t') + \U^{\R}_{\ell}(x,x'),
\qquad
\U^{\S} = \U^{\S}_{\ell},
\qquad
\U^{\A}(x,x') = \U^{\R}(x',x).
\label{eq:SI_Utot}
\end{equation}
Equations~\eqref{eq:SI_Ul}--\eqref{eq:SI_Utot} give the interaction $\U = V + V\chi_{\ell}V$ of the main text. The liquid has disappeared from the problem: within the Gaussian and no-charge-transfer assumptions, its entire effect on the 2D material is the replacement of the instantaneous Coulomb repulsion $V$ by the retarded, frequency-dependent interaction $\U$. %

\subsection{Equilibrium limit: Wick rotation to imaginary time}
\label{SI:wick}

Equation~\eqref{eq:SI_Seff_keldysh} is a non-equilibrium formulation, which is necessary whenever the liquid is driven out of equilibrium (see assumption (iv)). In the present Article, however, the interface is at rest and at equilibrium, so that all Keldysh components of the effective interaction are determined by the single retarded function $\U^{\R}(\omega)$. The theory defined by Eq.~\eqref{eq:SI_Seff_keldysh} is then an equilibrium theory, and it may be equivalently formulated on the imaginary-time (Matsubara) contour. Setting $\hbar = 1$ from now on, its interaction kernel is given by the analytic continuation of $\U^{\R}$ to the upper half plane, evaluated at the bosonic Matsubara frequencies $\omega_l = 2\pi l/\beta$: 
\begin{equation}
\U(\r,\r',i\omega_l) = V(\r - \r') + \U_{\ell}(\r, \r', i \omega_l),
\end{equation}
with
\begin{equation}
\U(\r,\r',i\omega_l) = V(\r - \r') + \frac{1}{\pi}\int_{-\infty}^{+\infty}\d\omega\;\frac{\im{\U^{\R}_{\ell}(\r,\r',\omega)}}{\omega - i\omega_l}.
\label{eq:SI_spectral}
\end{equation}
Equivalently, in terms of the imaginary time $\tau$, 
\begin{equation}
\U_{\ell}(\r,\r',\tau) = \frac{1}{\pi}\int_0^{+\infty}\d\omega \; \im{\U^{\R}_{\ell}(\r,\r',\omega)}\;\frac{\cosh\!\left[\omega\left(\tau - \beta/2\right)\right]}{\sinh\left(\beta\omega/2\right)}. 
\label{eq:SI_U_tau}
\end{equation}
The electronic effective action is then given by Eq.~\textup{(1)} of the main text: 
\begin{equation}
\calS = \calS_0 + \frac{1}{2}\int_0^{\beta}\d\tau\d\tau' \int \d\r\d\r' \; n_{\e}(\r,\tau)\,\U(\r,\r',\tau-\tau')\, n_{\e}(\r',\tau'),
\label{eq:SI_S1}
\end{equation}
with $\calS_0$ the action of non-interacting electrons, that can be written as 
\begin{equation}
\calS_0 = \int_0^{\beta}\d\tau \int \d \r \sum_{\sigma} \bar \psi_{\sigma}(\r,\tau)\left[\partial_{\tau} + \hat H(\r) - \mu\right]\psi_{\sigma}(\r,\tau)
\end{equation}
in terms of the one-electron Hamiltonian $\hat H(\r)$ and chemical potential $\mu$. 

The most economical way to see the equivalence of Eqs.~\eqref{eq:SI_Seff_keldysh} and \eqref{eq:SI_S1} is to convert the initial electron-liquid action to imaginary time -- which is a textbook result~\cite{kamenev} -- and then repeat the elimination of the liquid. 
The imaginary-time action of the Gaussian liquid reads
\begin{equation}
\calS_{\ell} = -\frac{1}{2}\int_0^{\beta}\d\tau\d\tau' \int \d\r\d\r' \, n_{\ell}(\r,\tau)\,\chi_{\ell}^{-1}(\r,\r',\tau-\tau')\, n_{\ell}(\r',\tau').
\end{equation}
The Coulomb coupling to the electrons contributes 
\begin{equation}
\calS_{\e\ell} = \int_0^{\beta}\d\tau \int \d\r\d\r' \, V(\r-\r')n_{\e}(\r,\tau)n_{\ell}(\r',\tau) \equiv \int_0^\beta \d \tau \int \d \r \, \varphi_{\e}(\r, \tau) n_{\ell}(\r, \tau),
\end{equation}
and the electron-electron repulsion contributes $\frac12 \int n_{\e}Vn_{\e}$. The Gaussian integral over $n_{\ell}$ then yields exactly Eq.~\eqref{eq:SI_S1}. 

\subsection{Mixed representation and the surface response function}
\label{SI:surface}

The interface breaks translational invariance along $z$ only, so it is natural to Fourier transform in the in-plane coordinates, $\U(\q,z,z',\tau) = \int \d(\brho - \brho')\, e^{i\q\cdot(\brho-\brho')}\,\U(\r,\r',\tau)$. In this mixed representation the Coulomb kernel reads
\begin{equation}
V(\q, z, z') = v_{\q}\, e^{-q|z-z'|}, \qquad v_{\q} = \frac{e^2}{2\epsilon_0 q},
\end{equation}
and Eq.~\eqref{eq:SI_U_tau} becomes
\begin{equation}
\U_{\ell}(\q,z,z',\tau) = v_{\q}^2 \int_{d}^{+\infty}\d z_1 \d z_2 \; e^{-q|z - z_1|}\, \chi_{\ell}(\q, z_1, z_2, \tau)\, e^{-q|z_2 - z'|}.
\end{equation}
Assumption (ii) is now put to use: since the electronic orbitals are confined to $z, z' < d$ while the liquid charge lives at $z_1, z_2 > d$, all the absolute values can be resolved, $|z - z_1| = z_1 - z$ and $|z_2 - z'| = z_2 - z'$, and the electronic coordinates can be factored out:
\begin{equation}
\U_{\ell}(\q,z,z',\tau) = v_{\q}^2\, e^{-q(2d - z - z')} \int_{0}^{+\infty}\d \bar z_1 \d \bar z_2 \; e^{-q(\bar z_1 + \bar z_2)}\, \chi_{\ell}(\q, \bar z_1 + d, \bar z_2 + d, \tau),
\end{equation}
where $\bar z = z - d$ measures the distance from the dividing surface. The remaining integral is, up to a factor, the liquid's \emph{surface response function}
\begin{equation}
g_{\ell}(\q,\tau) = - v_{\q}\int_0^{+\infty}\d \bar z\, \d \bar z' \; e^{-q(\bar z + \bar z')}\, \chi_{\ell}(\q, \bar z, \bar z', \tau),
\label{eq:SI_g_def}
\end{equation}
where the origin of the $z$-axis is now taken at the dividing surface. We thus obtain Eq.~\textup{(9)} of the Methods,
\begin{equation}
\U(\q, z, z', \tau) = v_{\q}\left[e^{-q|z-z'|} - e^{-q(2d - z - z')} g_{\ell}(\q,\tau)\right].
\label{eq:SI_Uq}
\end{equation}
The physical content of Eq.~\eqref{eq:SI_Uq} is transparent in the ``reflection coefficient'' interpretation of the surface response function: the field created by an electron at $z'$ propagates evanescently up to the dividing surface (factor $e^{-q(d - z')}$), is reflected there with amplitude $-g_{\ell}$, and propagates back down to the electron at $z$ (factor $e^{-q(d-z)}$). 

\subsection{Triangular lattice model, projection onto the Wannier basis}
\label{sec:SI_toy_model}

\subsubsection{Definition of the model}
\label{SI:model_definition}

We now consider a lattice realization of the geometry of Sec.~\ref{SI:assumptions}: a 2D material in the plane $z = 0$, and a liquid occupying the half-space $z > d$, with $d = 1.5~\angstrom$.

The 2D material is a triangular lattice with primitive vectors $\mathbf{a}_1 = a(1, 0)$ and $\mathbf{a}_2 = a(-1/2, \sqrt{3}/2)$, lattice constant $a = 6.72~\angstrom$ and unit cell area $\mathcal{A}_c = \sqrt{3}a^2/2$. Lattice sites are labelled by $\mathbf{R} = n_1 \mathbf{a}_1 + n_2\mathbf{a}_2$, $n_1, n_2 \in \mathbb{Z}$. The reciprocal lattice (RL) is generated by $\mathbf{b}_1 = \frac{4\pi}{\sqrt3 a}(\sqrt3/2, 1/2)$ and $\mathbf{b}_2 = \frac{4\pi}{\sqrt3 a}(0,1)$, satisfying $\mathbf{a}_i \cdot \mathbf{b}_j = 2\pi \delta_{ij}$; the reciprocal lattice vectors $\mathbf{G} = m_1 \mathbf{b}_1 + m_2\mathbf{b}_2$, $m_1, m_2 \in \mathbb{Z}$, satisfying $e^{i \mathbf{G}\cdot\mathbf{R}} = 1$.

We consider a single band, with nearest-neighbor hopping $t = 100~\rm meV$. The corresponding dispersion is
\begin{equation}
E(\k) = -2t\left[\cos(\k\cdot\mathbf{a}_1) + \cos(\k\cdot\mathbf{a}_2) + \cos\left(\k\cdot(\mathbf{a}_1 + \mathbf{a}_2)\right)\right],
\label{eq:SI_dispersion}
\end{equation}
with a band minimum $-6t$ at $\Gamma$, a maximum $+3t$ at the $K$ points, and a total bandwidth $W = 9t$. The corresponding Wannier functions are based on $p_z$-like orbitals,
\begin{equation}
    w_\mathbf{R}(\brho, z) = \sqrt{\frac{1}{32\pi a_0 s^2}} \, \frac{z}{a_0} \, \exp\biggl\{-\frac{1}{2}\sqrt{\biggl(\frac{z}{a_0}\biggr)^2 + \biggl(\frac{\brho - \mathbf{R}}{s}\biggr)^2} \biggr\},
\label{eq:SI_wannier}
\end{equation}
where $a_0$ is the Bohr radius and the distance $s$ controls the in-plane spread of the orbital. The orbital is truncated so that $w_{\mathbf{R}}(\brho, z > d) = 0$, and the prefactor is adjusted to ensure normalization. Then, the electronic orbitals do not overlap with the liquid, and the results of Secs.~\ref{SI:wick}--\ref{SI:surface} apply.

\subsubsection{Retarded interaction between two lattice sites}
\label{SI:retarded_interaction}

Expanding the electron fields on the Wannier basis, $\psi_{\sigma}(\r, \tau) = \sum_{\mathbf{R}} w_{\mathbf{R}}(\r)\, c_{\mathbf{R}\sigma}(\tau)$, and retaining only the density-density matrix elements of the interaction, the effective action of Eq.~\eqref{eq:SI_S1} becomes
\begin{equation}
\calS = \calS_0 + \frac{1}{2}\int_0^{\beta}\d\tau \d\tau' \sum_{\mathbf{R}, \mathbf{R}'} n(\mathbf{R}, \tau)\, \U(\mathbf{R}, \mathbf{R}', \tau - \tau')\, n(\mathbf{R}', \tau'),
\label{eq:SI_S_lattice}
\end{equation}
where $n(\mathbf{R}) = \sum_{\sigma}\bar c_{\mathbf{R}\sigma}c_{\mathbf{R}\sigma}$, $\calS_0$ is the tight-binding action with dispersion~\eqref{eq:SI_dispersion}, and the retarded interaction between the sites $\mathbf{R}$ and $\mathbf{R}'$ is the continuum kernel of Eq.~\eqref{eq:SI_U_tau} averaged over the two orbital densities:
\begin{equation}
\begin{aligned}
\U(\mathbf{R}, \mathbf{R}', \tau) &= \int \d \r \, \d\r' \; |w_{\mathbf{R}}(\r)|^2 \; \U(\r, \r', \tau) \; |w_{\mathbf{R}'}(\r')|^2 \\
&\equiv V(\mathbf{R} - \mathbf{R}')\,\delta(\tau) + \U_{\ell}(\mathbf{R} - \mathbf{R}', \tau).
\end{aligned}
\label{eq:SI_URR}
\end{equation}
The instantaneous part $V(\mathbf{R} - \mathbf{R}')$ is the direct Coulomb repulsion between two electrons in the orbitals at $\mathbf{R}$ and $\mathbf{R}'$; the retarded part $\U_{\ell}$ is the liquid-mediated attraction, and describes an electron at $\mathbf{R}'$ polarizing the liquid, which then acts back on an electron at $\mathbf{R}$ at a later time. Both depend only on $\mathbf{R} - \mathbf{R}'$ by lattice translational invariance.

\subsubsection{Fourier transform on the first Brillouin zone}
\label{SI:BZ_fourier}

For any lattice function $f(\mathbf{R})$ we use the Fourier pair
\begin{equation}
f(\q) = \sum_{\mathbf{R}} e^{-i\q\cdot\mathbf{R}} f(\mathbf{R}),
\qquad
f(\mathbf{R}) = \mathcal{A}_c \int_{\rm FBZ} \frac{\d^2 \q}{(2\pi)^2} \; e^{i \q \cdot \mathbf{R}} f(\q),
\label{eq:SI_lattice_FT}
\end{equation}
see Sec. 1. Since $e^{i\mathbf{G}\cdot\mathbf{R}} = 1$, $f(\q)$ is periodic under $\q \to \q + \mathbf{G}$ and is therefore fully specified on the FBZ.
To evaluate $\U(\q, \tau)$, we introduce the orbital form factor
\begin{equation}
F(\q, z) = \int \d\brho \; e^{-i\q\cdot(\brho - \mathbf{R})}\, |w_{\mathbf{R}}(\brho, z)|^2,
\qquad \int \d z \, F(\q = 0, z) = 1,
\label{eq:SI_formfactor}
\end{equation}
which is independent of $\mathbf{R}$ and, since $|w_{\mathbf{R}}|^2$ is real, satisfies $F(-\q, z) = F(\q, z)^*$. We do not assume $F$ to be real in what follows; for the isotropic orbitals of Eq.~\eqref{eq:SI_wannier}, it is real and a function of $q = |\q|$ alone, decaying on the scale $q \sim 1/s$. Note that $F$ is defined for \emph{all} $\q$, whereas $\U(\q,\tau)$ is defined modulo $\mathbf{G}$. Inserting into Eq.~\eqref{eq:SI_URR} the inverse transforms of the two orbital densities and of the interaction kernel, the integrals over $\brho$ and $\brho'$ each produce a momentum-conserving delta function, so that a single momentum integral over the whole plane is left:
\begin{equation}
\U(\mathbf{R} - \mathbf{R}', \tau) = \int \frac{\d^2\q}{(2\pi)^2}\; e^{i\q\cdot(\mathbf{R} - \mathbf{R}')} \int \d z \, \d z' \; F(\q, z)^*\; \U(\q, z, z', \tau)\; F(\q, z'),
\label{eq:SI_URR_fourier}
\end{equation}
where we used $F(-\q, z) = F(\q, z)^*$ for the orbital density at $\mathbf{R}$. We now fold this integral back onto the FBZ, writing $\int \d^2\q = \sum_{\mathbf{G}}\int_{\rm FBZ}\d^2\q$ and using $e^{i\mathbf{G}\cdot(\mathbf{R} - \mathbf{R}')} = 1$ to pull the phase factor out of the sum over $\mathbf{G}$:
\begin{equation}
\begin{aligned}
\U(\mathbf{R} - \mathbf{R}', \tau) = \int_{\rm FBZ} \frac{\d^2\q}{(2\pi)^2}\; & e^{i\q\cdot(\mathbf{R} - \mathbf{R}')} \\
\times \sum_{\mathbf{G} \in \rm RL} \int \d z \, \d z' \; & F(\q + \mathbf{G}, z)^*\; \U(\q + \mathbf{G}, z, z', \tau)\; F(\q + \mathbf{G}, z').
\end{aligned}
\label{eq:SI_URR_folded}
\end{equation}
Comparing with the inverse transform in Eq.~\eqref{eq:SI_lattice_FT} then identifies the lattice interaction as 
\begin{equation}
\U(\q, \tau) = \frac{1}{\mathcal{A}_c}\sum_{\mathbf{G} \in \rm RL} \int \d z \, \d z' \; F(\q + \mathbf{G}, z)^*\; \U(\q + \mathbf{G}, z, z', \tau)\; F(\q + \mathbf{G}, z'),
\label{eq:SI_Uq_lattice}
\end{equation}
where $\U(\q, z, z', \tau)$ is the mixed-representation kernel of Eq.~\eqref{eq:SI_Uq}. Substituting the latter and carrying out the $z$-integrals separately for the two terms,
\begin{equation}
\U(\q, \tau) = \frac{1}{\mathcal{A}_c}\sum_{\mathbf{G} \in \rm RL} v_{\q + \mathbf{G}}\left[\mathcal{V}(\q + \mathbf{G}) - e^{-2|\q + \mathbf{G}|d}\, |\mathcal{F}(\q + \mathbf{G})|^2\, g_{\ell}(\q + \mathbf{G}, \tau)\right],
\label{eq:SI_Uq_final}
\end{equation}
with $v_{\q} = e^2/(2\epsilon_0 q)$ and the two orbital integrals
\begin{equation}
\mathcal{V}(\q) = \int \d z \, \d z' \; F(\q, z)^*\, e^{-q|z - z'|}\, F(\q, z'),
\qquad
\mathcal{F}(\q) = \int_{-\infty}^{d} \d z \; e^{q z}\, F(\q, z).
\label{eq:SI_orbital_integrals}
\end{equation}
Equation~\eqref{eq:SI_Uq_final} is the input of the EDMFT calculation: the first term is the static direct repulsion $V(\q)$, the second the retarded liquid-mediated attraction $\U_{\ell}(\q, \tau)$, whose imaginary-time dependence is entirely carried by the surface response function $g_{\ell}$. The standoff distance $d$ and the shape of the Wannier orbital enter the liquid-mediated interaction in the same way, and may be packed into a single effective distance: $|\mathcal{F}(\q)|^2 e^{-2qd} \approx e^{-2qd_{\rm eff}}$. Note as well that the position of the solid-liquid dividing surface does not need to be determined precisely for the evaluation of the liquid-mediated interaction. In practice, one absorbs the factor $e^{-2qd}$ into the definition of the surface response function: $\tilde g_{\ell}(\q, \tau) = e^{-2qd} g_{\ell}(\q, \tau)$, so that 
\begin{equation}
\tilde g_{\ell}(\q,\tau) = - v_{\q}\int_0^{+\infty}\d  z\, \d z' \; e^{-q( z +  z')}\, \chi_{\ell}(\q,  z, z', \tau),
\end{equation}
the origin of the $z$ axis being the same as the one chosen for the Wannier form factors. $\tilde g_{\ell}(\q,\tau)$ can be computed, e.g., from a molecular dynamics trajectory (see Sec.~\ref{SI:g_MD}) without introducing any arbitrary dividing surface. 

In the point-orbital limit $F(\q, z) \to \delta(z)$ one has $\mathcal{F} \to 1$, $\mathcal{V} \to 1$, and the on-site liquid-mediated interaction reduces to the image-charge result
\begin{equation}
\U_{\ell}(\mathbf{R} = 0, \omega) = -\int \frac{\d^2\q}{(2\pi)^2}\; v_{\q}\, e^{-2qd} g_{\ell}(\q, \omega)
\;\xrightarrow[\;g_{\ell}(\q, \omega)\, =\, g_{\ell}(\omega)\;]{}\;
-\frac{e^2}{8\pi\epsilon_0 d}\, g_{\ell}(\omega),
\label{eq:SI_onsite_local}
\end{equation}
which is the estimate quoted in the main text.

\subsubsection{Lattice correlation functions}
\label{SI:lattice_correlations}

All the $\q$-dependent quantities reported in the main text are lattice Fourier transforms in the sense of Eq.~\eqref{eq:SI_lattice_FT}, i.e.\ functions on the FBZ. In particular, the charge susceptibility is defined on the lattice as
\begin{equation}
\begin{aligned}
\chi(\mathbf{R}, \mathbf{R}', \tau) &= -\left\langle T_{\tau}\, \delta n(\mathbf{R}, \tau)\, \delta n(\mathbf{R}', 0) \right\rangle = \chi(\mathbf{R} - \mathbf{R}', \tau), \\
\chi(\q, i\omega_l) &= \sum_{\mathbf{R}} e^{-i\q\cdot\mathbf{R}} \int_0^{\beta}\d\tau \; e^{i\omega_l \tau}\, \chi(\mathbf{R}, \tau),
\end{aligned}
\label{eq:SI_chi_lattice}
\end{equation}
and similarly for the single-particle Green's function $G(\k, i\nu_n)$. Real-frequency quantities such as $\chi(\q,\omega)$ are obtained from these by analytic continuation (Sec.~\ref{sec:analytic_continuation}). These lattice quantities should not be confused with the continuum functions of Sec.~\ref{SI:surface} -- such as $\U(\q, z, z', \omega)$, $\chi_{\ell}(\q, z, z', \omega)$ or $g_{\ell}(\q, \omega)$ -- which are defined for arbitrary $\q$ and appear in Eq.~\eqref{eq:SI_Uq_final} evaluated at $\q + \mathbf{G}$.

\subsection{Models for the surface response of polar liquids}
\label{SI:liquid_models}

\begin{figure}[h]
\centering
\includegraphics[scale=0.8]{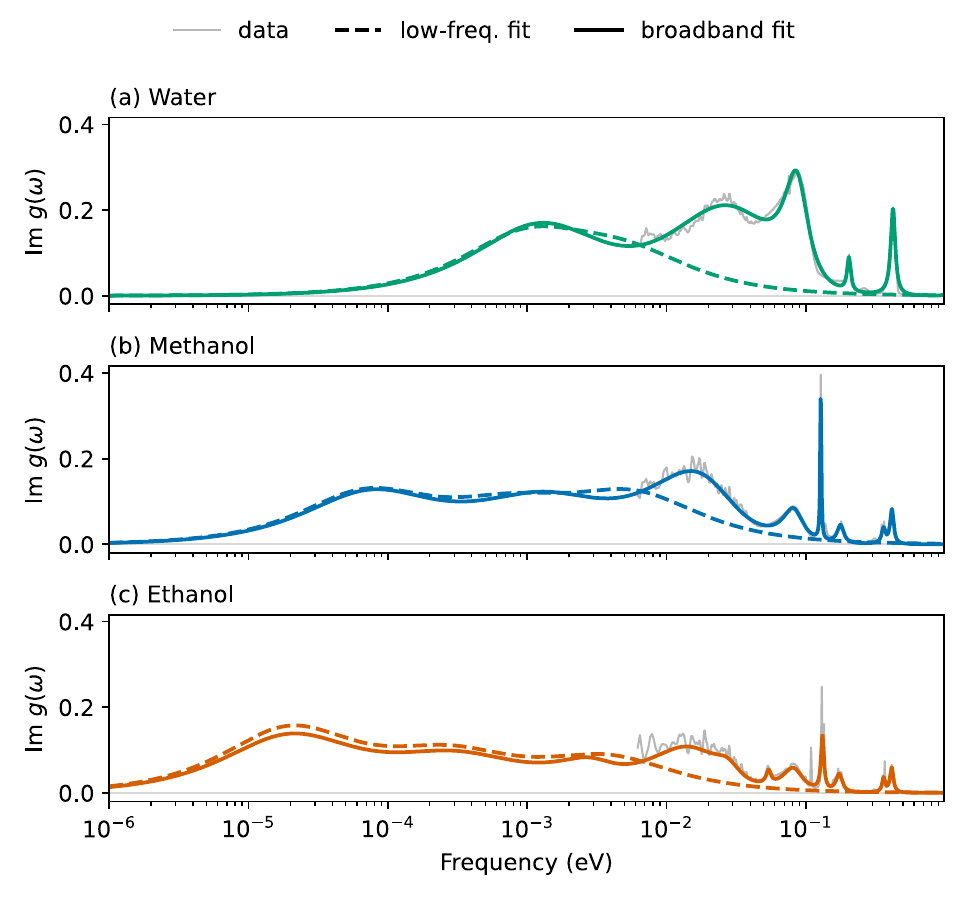}
\caption{Broadband fits to the surface response functions of polar liquids. The low-frequency fit is from Ref.~\cite{kindtFarInfraredDielectric1996} and the high-frequency experimental data is from Ref.~\cite{yuElectronCooling2023}.}
\label{fig:spectra}
\end{figure}

The surface response function of water on graphene was studied in Ref.~\cite{kavokineFluctuationinducedQuantum2022} in the framework of classical MD simulations. When defined relative to the plane of the carbon atoms, $\tilde g_{\ell}(q, \omega = 0)$ had a nearly exponential dependence in $q$: $\tilde g_{\ell}(q) \propto e^{-2 q d}$ with $d = 1.3 - 1.8~\angstrom$ depending on the force field. The frequency structure was found to have only a weak dependence on $q$, so that a reasonable model for the overall surface response function is 
\begin{equation}
\tilde g_{\ell}(q, \omega) = \tilde g_{\ell}(q,0) \cdot \frac{\varphi(\omega)}{\varphi(0)}, 
\label{eq:gw_model}
\end{equation}
with 
\begin{equation}
\varphi(\omega) = \frac{\epsilon_{\ell}(\omega) - 1}{\epsilon_{\ell}(\omega) + 1}, 
\end{equation}
$\epsilon_{\ell}(\omega)$ being the bulk water dielectric function. This expression of the surface response function is used in all our model system calculations, with $\tilde g_{\ell}(q, 0) = \varphi(0) e^{-2 qd}$ and $d = 1.5~\angstrom$. For real materials, $\tilde g_{\ell}(q,0)$ is evaluated directly from MD trajectories (see Sec.~\ref{SI:g_MD}). 

To evaluate the surface response function in Eq.~\eqref{eq:gw_model}, we require the bulk dielectric function of the liquid in a broad frequency range, from DC to infrared. For the three liquids under consideration -- water, methanol and ethanol -- we fitted a sum of damped harmonic oscillators to a combination of: 
\begin{itemize}
\item The low-frequency fit (from DC to 10 meV) provided in Ref.~\cite{kindtFarInfraredDielectric1996} based on their experimental data;
\item The high-frequency raw experimental data (from 10 meV to 1 eV) from Ref.~\cite{yuElectronCooling2023}. 
\end{itemize}
Precisely, we fitted the long-wavelength surface response function, 
\begin{equation}
g_{\ell}(\omega) = \frac{\epsilon_{\ell}(\omega) - 1}{\epsilon_{\ell}(\omega) + 1}, 
\end{equation}
with a sum of damped harmonic oscillators: 
\begin{equation}
g_{\ell}(\omega) = g_{\ell}(\infty) + \sum_{i=1}^{N} \frac{S_i\,\omega_{0,i}^2}{\omega_{0,i}^2 - \omega^2 - i\gamma_i\omega}, 
\end{equation}
with constraints 
\begin{equation}
g_{\ell}(\infty) + \sum_{i=1}^{N} S_i = \frac{\epsilon_{\ell}(0) - 1}{\epsilon_{\ell}(0) + 1},
\qquad
g_{\ell}(\infty) = \frac{\epsilon_{\ell}(\infty) - 1}{\epsilon_{\ell}(\infty) + 1}, 
\end{equation}
where $\epsilon_{\ell}(0)$ and $\epsilon_{\ell}(\infty)$ are the known values of the static and optical dielectric constants, respectively. The fit parameters are given in Table 1, and the fitted functions are plotted in Fig. \ref{fig:spectra}. 

\begin{table}
\centering
\caption{Surface response function fit parameters}
\begin{tabular}{llcccc}
\toprule
Liquid & $\epsilon(0),\ \epsilon(\infty)$ & $i$ & $S_i$ & $\omega_{0,i}$ (meV) & $\gamma_i$ (meV) \\
\midrule
\multirow{6}{*}{Water} & \multirow{5}{*}{78.36,\ 1.77} & 1 & 0.2653 & 2.857 & 7.781 \\
 &  & 2 & 0.2866 & 40.366 & 77.141 \\
 &  & 3 & 0.1211 & 88.082 & 43.162 \\
 &  & 4 & 0.0056 & 204.401 & 14.679 \\
 &  & 5 & 0.0181 & 423.871 & 37.731 \\
\multicolumn{2}{l}{} & \multicolumn{4}{l}{$g(\infty) = 0.2780$} \\
\midrule
\multirow{8}{*}{Methanol} & \multirow{8}{*}{32.63,\ 1.77} & 1 & 0.2185 & 0.310 & 1.362 \\
 &  & 2 & 0.1616 & 2.734 & 7.097 \\
 &  & 3 & 0.2298 & 22.017 & 36.404 \\
 &  & 4 & 0.0313 & 82.837 & 34.217 \\
 &  & 5 & 0.0077 & 128.282 & 2.816 \\
 &  & 6 & 0.0055 & 178.107 & 23.068 \\
 &  & 7 & 0.0025 & 362.318 & 26.630 \\
 &  & 8 & 0.0055 & 415.827 & 28.767 \\
\multicolumn{2}{l}{} & \multicolumn{4}{l}{$g(\infty) = 0.2780$} \\
\midrule
\multirow{11}{*}{Ethanol} & \multirow{11}{*}{24.35,\ 1.85} & 1 & 0.2402 & 0.078 & 0.327 \\
 &  & 2 & 0.1486 & 0.945 & 3.217 \\
 &  & 3 & 0.0506 & 3.064 & 3.597 \\
 &  & 4 & 0.1140 & 16.756 & 22.594 \\
 &  & 5 & 0.0258 & 28.103 & 16.223 \\
 &  & 6 & 0.0029 & 54.208 & 5.101 \\
 &  & 7 & 0.0225 & 82.556 & 33.958 \\
 &  & 8 & 0.0073 & 131.949 & 7.605 \\
 &  & 9 & 0.0052 & 174.015 & 21.592 \\
 &  & 10 & 0.0019 & 362.690 & 21.255 \\
 &  & 11 & 0.0039 & 414.439 & 27.701 \\
\multicolumn{2}{l}{} & \multicolumn{4}{l}{$g(\infty) = 0.2982$} \\
\bottomrule
\end{tabular}
\end{table}

\section{Computational procedures}
\label{SI:computational}

The lattice action of Eq.~\eqref{eq:SI_S_lattice}, with the dispersion~\eqref{eq:SI_dispersion} and the retarded interaction~\eqref{eq:SI_Uq_final}, admits no exact solution in the thermodynamic limit. We solve it within extended dynamical mean-field theory (EDMFT), a quantum embedding method: the lattice action is mapped onto the action of a single site -- the ``impurity'' -- coupled to effective fermionic and bosonic baths, whose properties are determined self-consistently by requiring that the impurity reproduce the local correlation functions of the lattice. In this Section we write out this mapping and the associated self-consistency conditions, which are quoted in generic form as Eqs.~\textup{(16)}--\textup{(17)} of the Methods. We treat first the case of a purely local interaction, for which the procedure reduces to standard DMFT~\cite{Georges1996}, then the general case of a momentum-dependent interaction, which requires EDMFT~\cite{sunExtendedDynamicalMeanfield2002}. We then briefly describe our implementation of the CTSEG Monte Carlo algorithm used to solve the impurity problem, and finally explain the procedure for evaluating two-particle response functions from the EDMFT solution. 

Throughout, we use the shorthand
\begin{equation}
\langle f \rangle_{\rm BZ} \equiv \mathcal{A}_c \int_{\rm FBZ} \frac{\d^2 \k}{(2\pi)^2} \; f(\k)
\label{eq:SI_BZ_average}
\end{equation}
for the Brillouin zone average of a lattice function, which by Eq.~\eqref{eq:SI_lattice_FT} is nothing but its on-site ($\mathbf{R} = 0$) component; ``local'' and ``on-site'' are used interchangeably below.

\subsection{Local interactions: the DMFT mapping}
\label{SI:dmft}

We first consider the case where only the on-site component of the interaction is retained, $\U(\q, i\omega_l) \to \U_{\rm loc}(i\omega_l) \equiv \langle \U \rangle_{\rm BZ}$. This is the limit $a \to \infty$ discussed in the main text, in which the lattice action~\eqref{eq:SI_S_lattice} reduces to a Hubbard model with a retarded on-site interaction.

\paragraph{The impurity action.} A single site is singled out and treated exactly; the remaining sites are integrated over and replaced by a fermionic bath, which enters the retained site's action through the hybridization function $\Delta(\tau)$ -- the amplitude for an electron to leave the impurity and return after an imaginary time $\tau$. This yields the impurity action of Eq.~\textup{(15)} of the Methods,
\begin{equation}
\begin{aligned}
\calS_{\rm loc} = \; & \int_0^{\beta}\d\tau\d\tau' \sum_{\sigma} \bar c_{\sigma}(\tau)\left[(\partial_{\tau} - \mu)\delta(\tau - \tau') + \Delta(\tau - \tau')\right]c_{\sigma}(\tau') \\
& + \frac{1}{2}\int_0^{\beta}\d\tau\d\tau' \; n(\tau)\, \mathcal{D}(\tau - \tau')\, n(\tau'),
\end{aligned}
\label{eq:SI_Sloc}
\end{equation}
with $n = \sum_{\sigma}\bar c_{\sigma}c_{\sigma}$. In the purely local case the impurity interaction is not a free parameter: it is inherited directly from the lattice,
\begin{equation}
\mathcal{D}(i\omega_l) = \U_{\rm loc}(i\omega_l),
\label{eq:SI_D_dmft}
\end{equation}
and $\Delta$ is the only quantity to be determined self-consistently.

\paragraph{The DMFT approximation.} DMFT consists in approximating the lattice self-energy by that of the impurity,
\begin{equation}
\Sigma(\k, i\nu_n) \simeq \Sigma_{\rm imp}(i\nu_n),
\label{eq:SI_Sigma_local}
\end{equation}
i.e.\ in neglecting all non-local correlations. This approximation becomes exact in the limit of infinite lattice coordination. The lattice Green's function is then Eq.~\textup{(18)} of the Methods, and its local component reads
\begin{equation}
G_{\rm loc}(i\nu_n) = \left\langle \frac{1}{i\nu_n + \mu - E(\k) - \Sigma_{\rm imp}(i\nu_n)} \right\rangle_{\rm BZ}.
\label{eq:SI_Gloc}
\end{equation}

\paragraph{Self-consistency condition.} The bath is fixed by requiring that the impurity Green's function coincide with the local Green's function of the lattice,
\begin{equation}
G_{\rm imp}(i\nu_n) \equiv -\int_0^{\beta}\d\tau \, e^{i\nu_n \tau} \left\langle c_{\sigma}(\tau)\bar c_{\sigma}(0)\right\rangle_{\Delta} \;\overset{!}{=}\; G_{\rm loc}(i\nu_n).
\label{eq:SI_sc_G}
\end{equation}
Since the impurity Dyson equation reads $G_{\rm imp}^{-1} = i\nu_n + \mu - \Delta - \Sigma_{\rm imp}$, Eq.~\eqref{eq:SI_sc_G} determines the hybridization function explicitly,
\begin{equation}
\boxed{\;\Delta(i\nu_n) = i\nu_n + \mu - \Sigma_{\rm imp}(i\nu_n) - G_{\rm loc}(i\nu_n)^{-1}.\;}
\label{eq:SI_sc1_explicit}
\end{equation}
This is the functional $\mathcal{F}$ of Eq.~\textup{(16)} of the Methods: $G_{\rm loc}$ is built from the lattice dispersion $E(\k)$ and $\Sigma_{\rm imp}$, which is itself obtained from the impurity average $\left\langle c_{\sigma}(\tau)\bar c_{\sigma}(0)\right\rangle_{\Delta}$ taken with the action~\eqref{eq:SI_Sloc}.

\subsection{Non-local interactions: the EDMFT mapping}
\label{SI:edmft}

When the interaction retains its momentum dependence, $\U(\q, i\omega_l)$, the impurity interaction can no longer be inherited from the lattice through Eq.~\eqref{eq:SI_D_dmft}: the non-local part of $\U$ contributes to the screening felt on a given site. EDMFT promotes $\mathcal{D}$ to a second parameter of the impurity action~\eqref{eq:SI_Sloc}, fixed by a second self-consistency condition, at the two-particle level. Formally, this follows from a Hubbard-Stratonovich decoupling of the density-density interaction, which couples the impurity to a bosonic bath in addition to the fermionic one~\cite{sunExtendedDynamicalMeanfield2002,ayralScreeningNonlocal2013}. EDMFT effectively takes into account the local correlations induced by the non-local interactions, while still neglecting any non-local correlations. 

The self-consistency condition reads 
\begin{equation}
\boxed{\;\mathcal{D}(i\omega_l) = \left[W_{\rm loc}(i\omega_l)^{-1} + \Pi_{\rm imp}(i\omega_l)\right]^{-1}.\;}
\label{eq:SI_sc2_explicit}
\end{equation}
Here, 
\begin{equation}
W_{\rm loc}(i\omega_l) = \left\langle \frac{\U(\q, i\omega_l)}{1 - \U(\q, i\omega_l)\,\Pi_{\rm imp}(i\omega_l)} \right\rangle_{\rm BZ}
\label{eq:SI_Wloc}
\end{equation}
and
\begin{equation}
\Pi_{\rm imp} = \frac{\chi_{\rm imp}(i\omega_l)}{1 + \mathcal{D}(i\omega_l)\,\chi_{\rm imp}(i\omega_l)}. 
\label{eq:SI_Pi_imp}
\end{equation}
The impurity susceptibility $\chi_{\rm imp}$ is obtained as an impurity average with respect to the action \eqref{eq:SI_Sloc}: 
\begin{equation}
\chi_{\rm imp}(i\omega_l) = -\int_0^{\beta}\!\d\tau \; e^{i\omega_l \tau} \left\langle T_{\tau}\, \delta n(\tau)\, \delta n(0)\right\rangle_{\Delta, \mathcal{D}}. 
\label{eq:SI_chi_imp}
\end{equation}
Eqs.~\eqref{eq:SI_sc2_explicit}-\eqref{eq:SI_chi_imp} define the functional $\mathcal{G}$ of Eq.~\textup{(17)} of the Methods. Note that we define the impurity susceptibility as \emph{response} function, such that $\chi_{\rm imp}(\omega \to 0) < 0$. EDMFT literature often uses the opposite sign, $\chi^{\rm lit}_{\rm imp} = -\chi_{\rm imp}$ \cite{sunExtendedDynamicalMeanfield2002,ayralScreeningNonlocal2013}. 
If $\U$ happens to be momentum-independent, Eq.~\eqref{eq:SI_Wloc} gives $W_{\rm loc} = [\U_{\rm loc}^{-1} - \Pi_{\rm imp}]^{-1}$ and Eq.~\eqref{eq:SI_sc2_explicit} returns $\mathcal{D} = \U_{\rm loc}$, recovering the DMFT scheme of Sec.~\ref{SI:dmft}.

\subsection{The self-consistency loop}
\label{SI:loop}

\begin{figure}[htbp]
    \centering
    \definecolor{fermicol}{RGB}{31,72,132}
\definecolor{bosecol}{RGB}{198,94,15}

\begin{tikzpicture}[
    font=\small,
    arrw/.style={-{Latex[length=2.6mm,width=1.9mm]}, line width=1pt, black!45},
    state/.style={align=center, inner sep=2pt, fill=white},
    opbox/.style={align=center, fill=white, inner sep=3pt, font=\footnotesize}
  ]

  \def\Rad{2.2}

  \draw[arrw] (  75:\Rad) arc (  75:  15:\Rad);
  \draw[arrw] ( -15:\Rad) arc ( -15: -75:\Rad);
  \draw[arrw] (-105:\Rad) arc (-105:-165:\Rad);
  \draw[arrw] (-195:\Rad) arc (-195:-255:\Rad);

  \node[state] at ( 90:\Rad) {\textcolor{fermicol}{$\Delta(\tau)$}\\[-2pt]
                              \textcolor{bosecol}{$\mathcal{D}(\tau)$}};
  \node[state] at (  0:\Rad) {\textcolor{fermicol}{$\Sigma_{\rm imp}$}\\[-2pt]
                              \textcolor{bosecol}{$\Pi_{\rm imp}$}};
  \node[state] at (-90:\Rad) {\textcolor{fermicol}{$G(\k)$}\\[-2pt]
                              \textcolor{bosecol}{$W(\q)$}};
  \node[state] at (180:\Rad) {\textcolor{fermicol}{$G_{\rm loc}$}\\[-2pt]
                              \textcolor{bosecol}{$W_{\rm loc}$}};

  \draw[arrw, dashed, black!55] (0,3.55) -- (0,2.68);
  \node[font=\footnotesize, anchor=south, inner sep=1pt] at (0,3.6) {initial guess};

  \node[opbox, anchor=west, draw=black!30, rounded corners=2pt, inner sep=5pt] at (2.4,1.7) {
    CTSEG impurity solver \\[3pt]
    sample \textcolor{fermicol}{$G_{\rm imp}(\tau)$}, \textcolor{bosecol}{$\chi_{\rm imp}(\tau)$} \\[1pt]
    \textcolor{black!30}{\rule{4.8cm}{0.4pt}} \\[1pt]
    \textcolor{fermicol}{$\Sigma_{\rm imp} = i\nu_n + \mu - \Delta - G_{\rm imp}^{-1}$} \\[3pt]
    \textcolor{bosecol}{$\Pi_{\rm imp} = \dfrac{\chi_{\rm imp}}{1 + \mathcal{D}\,\chi_{\rm imp}}$}
  };

  \node[opbox, anchor=west] at (2.4,-1.7) {
    lattice Dyson equations \\[2pt]
    \textcolor{fermicol}{$G(\k) = \dfrac{1}{i\nu_n + \mu - E(\k) - \Sigma_{\rm imp}}$} \\[3pt]
    \textcolor{bosecol}{$W(\q) = \dfrac{\U(\q)}{1 - \U(\q)\,\Pi_{\rm imp}}$}
  };

  \node[opbox, anchor=east] at (-2.4,-1.7) {
    Brillouin zone average \\[2pt]
    \textcolor{fermicol}{$G_{\rm loc} = \left\langle G(\k) \right\rangle_{\rm BZ}$} \\[3pt]
    \textcolor{bosecol}{$W_{\rm loc} = \left\langle W(\q) \right\rangle_{\rm BZ}$}
  };

  \node[opbox, anchor=east] at (-2.4,1.7) {
    self-consistency conditions \\[2pt]
    \textcolor{fermicol}{$\Delta = i\nu_n + \mu - \Sigma_{\rm imp} - G_{\rm loc}^{-1}$} \\[3pt]
    \textcolor{bosecol}{$\mathcal{D} = \left[W_{\rm loc}^{-1} + \Pi_{\rm imp}\right]^{-1}$}
  };

  \node[font=\footnotesize, anchor=north] at (0,-3.1) {
    \textcolor{fermicol}{\rule[2pt]{6mm}{1pt}}~fermionic: DMFT and EDMFT
    \qquad
    \textcolor{bosecol}{\rule[2pt]{6mm}{1pt}}~bosonic: EDMFT only
  };

\end{tikzpicture}
    \caption{The EDMFT self-consistency loop. Blue: fermionic quantities, common to
    the DMFT and EDMFT schemes; orange: bosonic quantities, present in EDMFT only ---
    reading the blue lines alone gives the DMFT loop of Sec.~\ref{SI:dmft}.
    Frequency arguments are omitted: fermionic quantities are functions of $i\nu_n$
    and bosonic ones of $i\omega_l$. $\langle \cdot \rangle_{\rm BZ}$ denotes the
    Brillouin zone average of Eq.~\eqref{eq:SI_BZ_average}.}
    \label{fig:loop}
\end{figure}
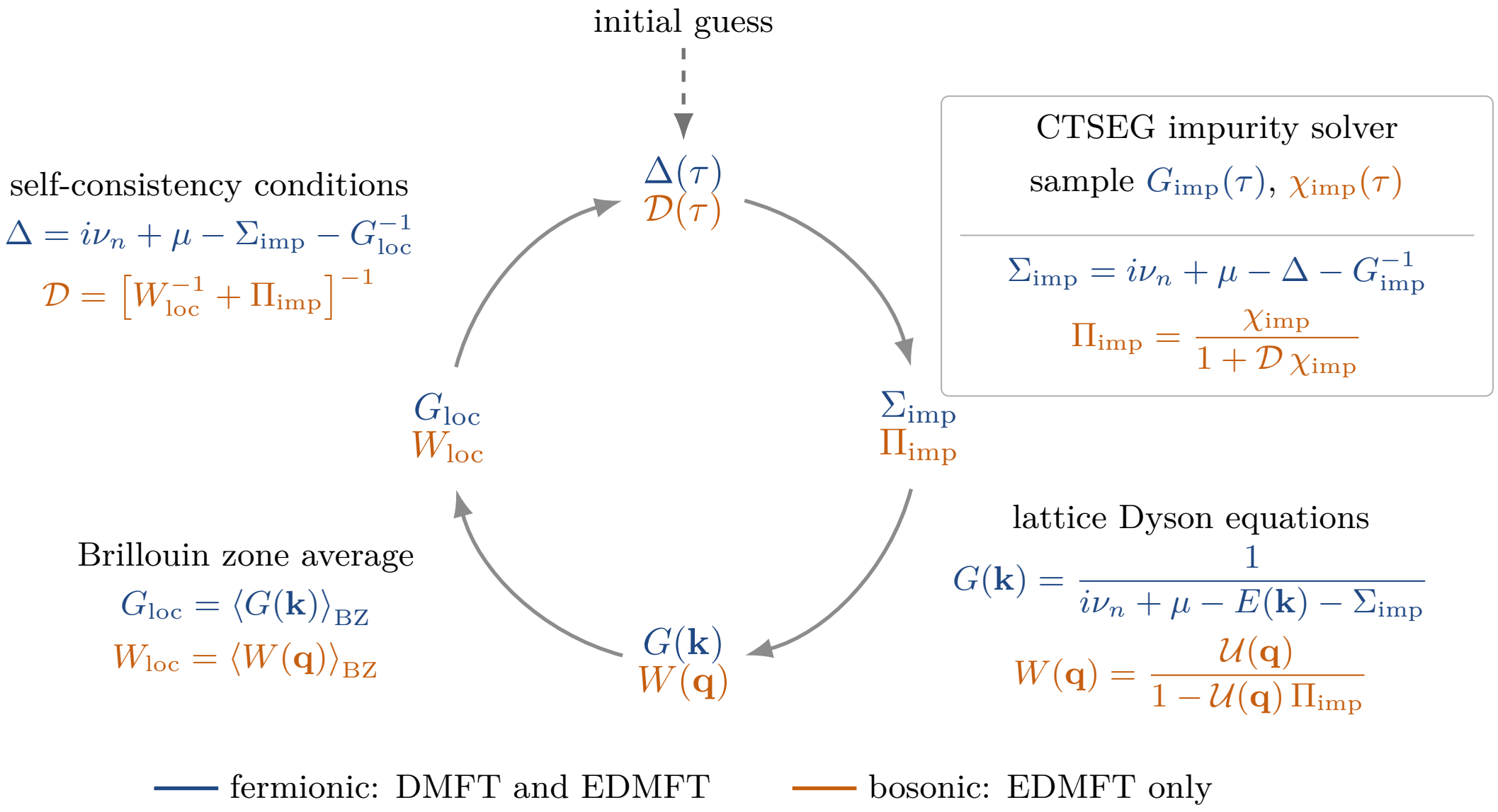

The inputs of the calculation are the dispersion $E(\k)$ of Eq.~\eqref{eq:SI_dispersion}, the lattice interaction $\U(\q, i\omega_l)$ of Eq.~\eqref{eq:SI_Uq_final}, the inverse temperature $\beta$ and either the target electron density or the imposed chemical potential. The loop proceeds as follows (see Fig.~\ref{fig:loop}).

\begin{enumerate}
\item \textbf{Initialization.} Set initial guesses for $\Delta(\tau)$ and $\mathcal{D}(\tau)$, or start from the converged solution of a neighboring parameter point.
\item \textbf{Impurity solution.} Sample the impurity Green's function $G_{\rm imp}(\tau)$ and charge susceptibility $\chi_{\rm imp}(\tau)$ using the CTSEG impurity solver (see below). 
\item \textbf{Impurity self-energy and polarization.} Extract
$\Sigma_{\rm imp} = i\nu_n + \mu - \Delta - G_{\rm imp}^{-1}$ and $\Pi_{\rm imp}$ from Eq.~\eqref{eq:SI_Pi_imp}.
\item \textbf{Lattice quantities.} Insert $\Sigma_{\rm imp}$ and $\Pi_{\rm imp}$ into Eqs.~\eqref{eq:SI_Gloc} and~\eqref{eq:SI_Wloc} and evaluate the Brillouin zone averages $G_{\rm loc}$ and $W_{\rm loc}$.
\item \textbf{Bath update.} Compute the new $\Delta$ and $\mathcal{D}$ from Eqs.~\eqref{eq:SI_sc1_explicit} and~\eqref{eq:SI_sc2_explicit}. If the calculation is carried out at imposed density, the chemical potential $\mu$ is adjusted at this stage so that $\langle n\rangle$ matches the target filling (see implementation notes).
\item \textbf{Iteration.} The loop returns to step 2 and is iterated until convergence.
\end{enumerate}
We refer the reader to Sec.~\ref{sec:impl_notes} ``implementation notes'' for details of the self-energy extraction, chemical potential updates, and convergence monitoring. 

Once the loop has converged, the impurity self-energy determines the lattice Green's function through Eq.~\textup{(18)} of the Methods, and the impurity vertex determines the lattice charge susceptibility through the Bethe-Salpeter equation of Sec.~\ref{sec:BSE}. 

\subsection{CTSEG impurity solver}
\label{SI:ctseg}

To evaluate observables of the impurity problem, we rely on Monte Carlo sampling. Our implementation of the CTSEG algorithm (\underline{C}ontinuous-\underline{T}ime Quantum Monte Carlo in Hybridization Expansion with \underline{Seg}ment Picture) based on the TRIQS library is described in detail in Ref.~\cite{Kavokine2025}. 

We briefly describe the algorithm for the single-orbital case relevant here. The CTSEG solver samples the impurity action $\calS_{\rm loc}$ of Eq.~\eqref{eq:SI_Sloc}. Writing the density $n = \sum_\sigma n_\sigma$ in terms of the spin-resolved occupations $n_\sigma = \bar c_\sigma c_\sigma$, the interaction term reads $\frac{1}{2}\sum_{\sigma\sigma'}\int_0^\beta \d\tau\d\tau'\, n_\sigma(\tau)\,\mathcal{D}^{\sigma\sigma'}(\tau-\tau')\,n_{\sigma'}(\tau')$, with $\mathcal{D}^{\sigma\sigma'}(\tau) = \mathcal{D}(\tau)$; the retarded interaction $\mathcal{D}(\tau)$ encodes both the static and the dynamical (liquid-mediated) parts of the electron--electron interaction. The action can be decomposed into \emph{atomic} and \emph{hybridization} terms. Introducing the composite index $u\equiv\left(\sigma,\tau\right)$ and $\displaystyle\sum_u = \sum_{\sigma}\int_0^\beta\d\tau$, we can express them as:
\begin{equation}
    \calS_{\rm loc} = \calS_{\rm at} + \calS_{\rm hyb} \ \ ,
\end{equation}
\begin{equation}
    \calS_{\rm at}=\sum_u \big[\bar c_u(\partial_\tau-\mu)c_u \big] + \frac12\sum_{u,u'}n_u\mathcal{D}_{uu'}n_{u'} \ \ ,
\end{equation}
\begin{equation}
    \calS_{\rm hyb} = \sum_{u,u'}\bar c_u\Delta_{uu'}c_{u'} \ \ ,
\end{equation}
where $\mathcal{D}_{uu'} \equiv \mathcal{D}^{\sigma\sigma'}(\tau - \tau')$ and $\Delta_{uu'} \equiv \delta_{\sigma\sigma'}\Delta(\tau - \tau')$. The impurity partition function is then:
\begin{equation}
    \label{eq:Z}
    Z = \int \mathcal{D}[c,\bar c]\,e^{-\calS_{\rm at}-\calS_{\rm hyb}} \ \ .
\end{equation}
CTSEG samples terms of the expansion of $\calS_{\rm loc}$ in powers of $\calS_{\rm hyb}$, yielding
\begin{equation}
    \begin{split}
    Z &= Z_{\rm at}\sum_{N=0}^\infty \frac{(-1)^N}{N!} \sum_{\substack{u_1 \dots u_N \\ u'_1 \dots u'_N}} \Delta_{u_1 u'_1}\dots\Delta_{u_Nu'_N}\langle\bar c_{u_1}c_{u'_1}\dots\bar c_{u_N}c_{u'_N}\rangle_{\rm at} \\ 
    &= Z_{\rm at}\sum_N \sum_{\substack{u_1>\dots>u_N \\ u'_1>\dots>u'_N}} \det|\Delta| \langle c_{u'_1}\bar c_{u_1}\dots c_{u'_N}\bar c_{u_N}\rangle_{\rm at} \ \ ,
    \end{split}
\end{equation}
where the atomic partition function and expectation values are defined as
\begin{equation}
    Z_{\rm at} = \int \mathcal{D}[c,\bar c]e^{-\calS_{\rm at}} \ \ 
\end{equation}
and
\begin{equation}
    \langle\bar c_{u_1}c_{u'_1}\dots\bar c_{u_N}c_{u'_N}\rangle_{\rm at} = \frac{1}{Z_{\rm at}}\sum_\psi\langle\psi|e^{-\calS_{\rm at}}\bar c_{u_1}c_{u'_1}\dots\bar c_{u_N}c_{u'_N}|\psi\rangle, 
\end{equation}
where $| \psi \rangle = |0,0\rangle, |0,1\rangle, |1,0\rangle, |1,1\rangle$ are states of the impurity.  
The weight of a configuration $\mathcal{C} = (u_1, \dots u_N, u'_1, \dots, u'_N, \psi)$ is then defined as
\begin{equation}
    w(\mathcal{C}) = \det|\Delta| \langle\psi|e^{-\calS_{\rm at}}c_{u'_1}\bar c_{u_1}\dots c_{u'_N}\bar c_{u_N}|\psi\rangle \ \ .
    \label{eq:configuration}
\end{equation}
The space of configurations is explored according to a Metropolis-Hastings algorithm governed by $w(\mathcal{C})$, which is always positive in the single-orbital case considered here. This is a key advantage of CTSEG compared to interaction expansion algorithms in our particular case: it is free of the fermionic sign problem. 

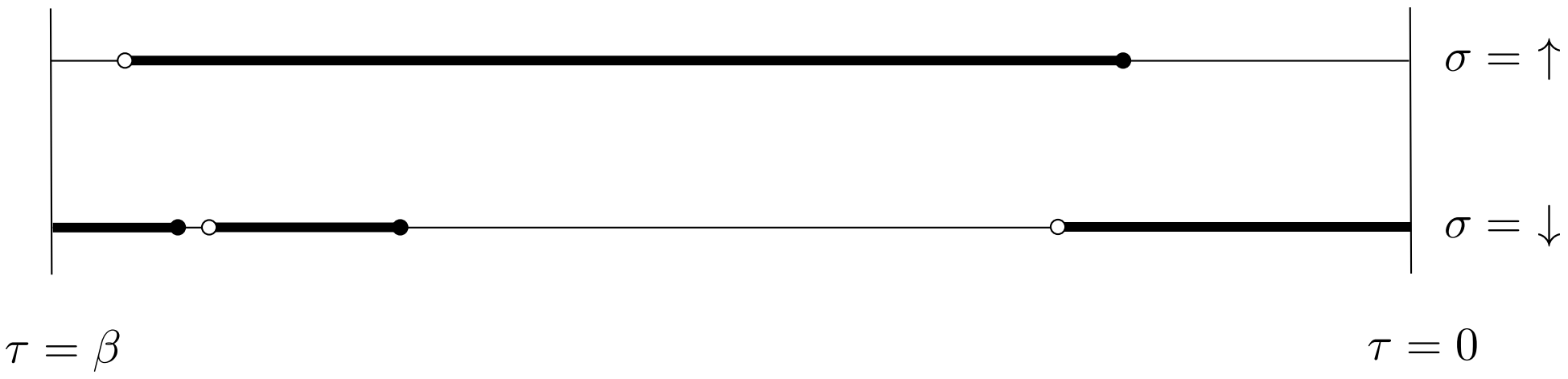
\begin{figure}[htbp]
    \centering
    \begin{tikzpicture}[x=0.75pt,y=0.75pt,yscale=-1,xscale=1]

\draw    (145.67,20.99) -- (146.01,104) ;
\draw  (145.82,37.32) -- (569.33,37.32) ;
\draw    (569.67,20.66) -- (570,103.67) ;
\draw   (146.36,89.32) -- (569.08,89.32) ;

\draw  [fill={rgb, 255:red, 0; green, 0; blue, 0 }  ,fill opacity=1 ] (477.87,37.26) .. controls (477.87,36) and (478.89,34.98) .. (480.15,34.98) .. controls (481.41,34.98) and (482.43,36) .. (482.43,37.26) .. controls (482.43,38.52) and (481.41,39.54) .. (480.15,39.54) .. controls (478.89,39.54) and (477.87,38.52) .. (477.87,37.26) -- cycle ;
\draw  [fill={rgb, 255:red, 0; green, 0; blue, 0 }  ,fill opacity=1 ] (252.43,89.24) .. controls (252.43,87.99) and (253.45,86.97) .. (254.71,86.97) .. controls (255.97,86.97) and (256.99,87.99) .. (256.99,89.24) .. controls (256.99,90.5) and (255.97,91.52) .. (254.71,91.52) .. controls (253.45,91.52) and (252.43,90.5) .. (252.43,89.24) -- cycle ;
\draw  [fill={rgb, 255:red, 0; green, 0; blue, 0 }  ,fill opacity=1 ] (183.07,89.24) .. controls (183.07,87.99) and (184.09,86.97) .. (185.35,86.97) .. controls (186.6,86.97) and (187.62,87.99) .. (187.62,89.24) .. controls (187.62,90.5) and (186.6,91.52) .. (185.35,91.52) .. controls (184.09,91.52) and (183.07,90.5) .. (183.07,89.24) -- cycle ;
\draw [line width=2.25]    (168.85,37.24) -- (480.15,37.24) ;
\draw  [fill={rgb, 255:red, 255; green, 255; blue, 255 }  ,fill opacity=1 ] (166.58,37.24) .. controls (166.58,35.99) and (167.6,34.97) .. (168.85,34.97) .. controls (170.11,34.97) and (171.13,35.99) .. (171.13,37.24) .. controls (171.13,38.5) and (170.11,39.52) .. (168.85,39.52) .. controls (167.6,39.52) and (166.58,38.5) .. (166.58,37.24) -- cycle ;
\draw [line width=2.25]    (146.36,89.32) -- (185.35,89.32) ;
\draw [line width=2.25]    (195.13,89.24) -- (254.71,89.24) ;
\draw  [fill={rgb, 255:red, 255; green, 255; blue, 255 }  ,fill opacity=1 ] (192.85,89.24) .. controls (192.85,87.99) and (193.87,86.97) .. (195.13,86.97) .. controls (196.38,86.97) and (197.4,87.99) .. (197.4,89.24) .. controls (197.4,90.5) and (196.38,91.52) .. (195.13,91.52) .. controls (193.87,91.52) and (192.85,90.5) .. (192.85,89.24) -- cycle ;
\draw [line width=2.25]    (459.84,89.11) -- (570,89.11) ;
\draw  [fill={rgb, 255:red, 255; green, 255; blue, 255 }  ,fill opacity=1 ] (457.57,89.11) .. controls (457.57,87.86) and (458.59,86.84) .. (459.84,86.84) .. controls (461.1,86.84) and (462.12,87.86) .. (462.12,89.11) .. controls (462.12,90.37) and (461.1,91.39) .. (459.84,91.39) .. controls (458.59,91.39) and (457.57,90.37) .. (457.57,89.11) -- cycle ;

\draw (579,29) node [anchor=north west][inner sep=0.75pt]   [align=left] {$\displaystyle\sigma=\ \uparrow$};
\draw (579,81) node [anchor=north west][inner sep=0.75pt]   [align=left] {$\displaystyle\sigma=\ \downarrow$};
\draw (130,120) node [anchor=north west][inner sep=0.75pt]   [align=left] {$\tau=\beta$};
\draw (555,120) node [anchor=north west][inner sep=0.75pt]   [align=left] {$\tau=0$};

\end{tikzpicture}
    \caption{Diagrammatic representation of a configuration $\cal C$ of the single-orbital system. A black (white) circle represents a creation (annihilation) operator.}
    \label{segments}
\end{figure}

\begin{figure}[htbp]
    \centering
    \includegraphics[width=\linewidth]{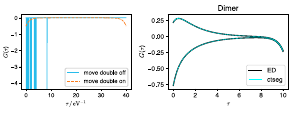}
    \caption{Left: comparison of the impurity Green's function (averaged over spin) obtained with the \textit{double insert} and \textit{double remove} updates enabled and disabled for a half-filling system with a strong attractive interaction. Right: comparison of CTSEG result with exact diagonalization reference (see \url{https://github.com/TRIQS/ctseg/tree/4.0.x/benchmark/dimer} for details).}
    \label{fig:doublemove}
\end{figure}

CTSEG represents a simplification of the general hybridization expansion algorithm CTHYB to the case where the local interaction commutes with the density operator. Then, all configurations with non-zero weight can be represented as a collection of segments (Supplementary Fig.~\ref{segments}), and Monte Carlo updates (``moves'') can be defined in terms of these segments. 
Here, we implemented two additional moves (compared to the original set proposed by Otsuki~\cite{otsukiSpinbosonCoupling2013}) to ensure ergodicity in cases with strong attractive interactions on the impurity (for us, the bipolaron phase). 
In this regime, the impurity is either double-occupied or empty. Thus, inserting a single segment is strongly suppressed, whereas the simultaneous insertion of two segments on different spins has a much higher acceptance probability. The double insertion (double removal) update performs two single-segment insertions (removals) simultaneously on two different spins, allowing for a more efficient sampling of the configuration space. As an illustration of their effect, Supplementary Fig.~\ref{fig:doublemove} compares the impurity Green's function obtained with the double updates enabled and disabled for the extreme test case of a half-filled single band with a local attractive interaction of $-8$ times the bandwidth. Supplementary Fig.~\ref{fig:doublemove} also shows a benchmark of the solver with the new updates enabled against an exact diagonalization reference. 

Every few updates, CTSEG samples several observables. For the ones used in this work, we give below the definition and the sampling formula. In the sampling formulas, $\langle X \rangle_{\rm MC} = \sum_{\mathcal{C}} w(\mathcal{C})X(\mathcal{C})/\sum_{\mathcal{C}} w(\mathcal{C})$ denotes the Monte Carlo average of a quantity $X(\mathcal{C})$ evaluated on the sampled configurations. For a configuration $\mathcal{C}$, $k$ ($l$) runs over the creation (annihilation) operators of spin $\sigma$, at times $\tau_k$ ($\tau_l$), and $\Delta^{-1}_{lk}$ is the element of the inverse of the hybridization matrix $[\Delta]$ whose determinant enters Eq.~\eqref{eq:configuration}. Each segment $s$ of spin $\sigma$ starts at a creation time $\tau_s^{\rm i}$ and ends at an annihilation time $\tau_s^{\rm f}$; $n_\sigma(\tau)$ equals $1$ if $\tau$ lies inside a segment of spin $\sigma$ and $0$ otherwise. Finally, $\delta^-[\tau,\tau'] = \mathrm{sgn}(\tau')\delta(\tau - \tau' - \theta(-\tau')\beta)$~\cite{gullContinuoustimeMonte2011,hafermannImprovedEstimators2012}.
\begin{enumerate}
\item Impurity Green's function, defined as
\begin{equation}
    G_\text{imp}^\sigma(\tau) = -\left\langle c_\sigma(\tau)\bar c_\sigma(0)\right\rangle \ \ ,
\end{equation}
and sampled as
\begin{equation}
    G_\text{imp}^\sigma(\tau) = -\frac{1}{\beta}\left\langle\sum_{k,l} \Delta^{-1}_{lk}\, \delta^-\left[\tau,(\tau_l-\tau_k)\right] \right\rangle_{\rm MC} \ \ .
    \label{eq:G_estimator}
\end{equation}
\item Self-energy improved estimator, defined as
\begin{equation}
    \Phi_\text{imp}^{\sigma}(\tau) = -\left\langle  c_\sigma(\tau) I_\sigma(\tau)\,\bar c_\sigma(0)\right\rangle \ \ , \qquad I_\sigma(\tau) = \sum_{\sigma'}\int_0^\beta \d\tau'\, \mathcal{D}^{\sigma\sigma'}(\tau-\tau')\, n_{\sigma'}(\tau') \ \ ,
\end{equation}
where $I_\sigma(\tau)$ is the interaction field felt by an electron of spin $\sigma$ at time $\tau$. The self-energy is then computed via
\begin{equation}
    \label{eq:impurityselfenergy}
    \Sigma_\text{imp}^\sigma(i\nu_n) = \frac{\Phi_\text{imp}^\sigma(i\nu_n)}{G_\text{imp}^\sigma(i\nu_n)} \ \ ,
\end{equation}
which avoids the numerically unstable inversion of the Dyson equation at high frequencies. $\Phi_\text{imp}^\sigma$ is sampled in the same way as $G_\text{imp}^\sigma$, each term being weighted by the interaction field at the annihilation time:
\begin{equation}
    \Phi_\text{imp}^{\sigma}(\tau) = -\frac{1}{\beta}\left\langle \sum_{k,l} \Delta^{-1}_{lk}\, \delta^-\left[\tau-(\tau_l-\tau_k)\right] I_\sigma(\tau_l) \right\rangle_{\rm MC} \ \ .
\end{equation}
Since $n_{\sigma'}(\tau')$ is piecewise constant in a given configuration, $I_\sigma(\tau_l)$ is evaluated in closed form. Splitting $\mathcal{D}(\tau) = \mathcal{D}(\infty)\delta(\tau) + \mathcal{D}_{\rm r}(\tau)$ into its instantaneous and retarded parts and introducing the kernel $K'(\tau) = \int_0^\tau \d\tau'\,\mathcal{D}_{\rm r}(\tau')$,
\begin{equation}
    I_\sigma(\tau_l) = \mathcal{D}(\infty)\, n_{\bar\sigma}(\tau_l) + \sum_{\sigma'}\sum_{s\in\sigma'} \left[K'(\tau_l - \tau_s^{\rm i}) - K'(\tau_l - \tau_s^{\rm f})\right] \ \ ,
\end{equation}
where $\bar\sigma$ is the spin opposite to $\sigma$ and the arguments of $K'$ are taken in $[-\beta,\beta]$ (with $K'$ extended as an odd function). The instantaneous same-spin term, $\mathcal{D}(\infty)\, n_\sigma^2 = \mathcal{D}(\infty)\, n_\sigma$, amounts to a shift of the chemical potential and is not included in $I_\sigma$.
\item Density correlation function on the impurity, defined as
\begin{equation}
    \label{eq:chiimp}
    -\chi_\text{imp}^{\sigma\sigma'}(\tau) = \left\langle  n_{\sigma}(\tau)n_{\sigma'}(0) \right\rangle - \left\langle n_{\sigma}\right\rangle \left\langle n_{\sigma'} \right\rangle \ \ .
\end{equation}
The minus sign follows our convention of defining $\chi_{\rm imp}$ as a response function. The correlator and the mean occupation are read off directly from the configuration:
\begin{equation}
    \left\langle  n_{\sigma}(\tau)n_{\sigma'}(0) \right\rangle = \left\langle n_{\sigma}(\tau)\, n_{\sigma'}(0) \right\rangle_{\rm MC} \ \ , \qquad \left\langle n_{\sigma}\right\rangle = \frac{1}{\beta}\left\langle \sum_{s\in\sigma} \left(\tau_s^{\rm f} - \tau_s^{\rm i}\right)\right\rangle_{\rm MC} \ \ ,
\end{equation}
where $n_{\sigma'}(0) = 1$ if a segment of spin $\sigma'$ wraps around $\tau = 0 \equiv \beta$, and the segment lengths are taken modulo $\beta$.
\item Two-particle, two-frequency correlation function, defined as
\begin{equation}
        g^{(2)}_{abcd}(i\omega_l, i\nu_m) = \frac{1}{\beta}\iiint_0^\beta \d\tau_1 \d\tau_2 \d\tau_3\,
        e^{i\omega_l(\tau_2-\tau_3)} e^{i\nu_m(\tau_2-\tau_1)} 
        \langle \bar{c}_{a}(\tau_1) c_{b}(\tau_2) \bar{c}_{c}(\tau_3) c_{d}(\tau_3) \rangle \ \ ,
    \label{eq:g2w}
\end{equation}
where $a$, $b$, $c$, $d$ are spin indices, and the equal-time product is understood as $\langle \bar c_c(\tau)c_c(\tau)\rangle = G_{\rm imp}^c(0^+) = \langle n_c\rangle - 1$ (convention of \cite{vanloonDBSE2024}). Introducing the Fourier-transformed matrix
\begin{equation}
    \mathcal{M}^\sigma(i\nu, i\nu') = \sum_{k,l} \Delta^{-1}_{lk}\, e^{i\nu'\tau_l - i\nu\tau_k} \ \ ,
    \label{eq:Mw}
\end{equation}
where $k$, $l$ run over the operators of spin $\sigma$, and the Fourier transform of the occupation of a configuration,
\begin{equation}
    \tilde n_\sigma(i\omega_l) = \int_0^\beta \d\tau\, e^{i\omega_l\tau}\left[n_\sigma(\tau) - 1\right] = \begin{cases} \displaystyle\sum_{s\in\sigma}\frac{e^{i\omega_l\tau_s^{\rm f}} - e^{i\omega_l\tau_s^{\rm i}}}{i\omega_l} & \omega_l \neq 0 \\ \displaystyle\sum_{s\in\sigma}\left(\tau_s^{\rm f} - \tau_s^{\rm i}\right) - \beta & \omega_l = 0 \end{cases} \ \ ,
\end{equation}
$g^{(2)}$ is sampled as
\begin{equation}
    g^{(2)}_{\sigma\sigma\sigma'\sigma'}(i\omega_l, i\nu_m) = -\frac{1}{\beta}\left\langle \mathcal{M}^\sigma(i\nu_m, i\nu_m + i\omega_l)\, \tilde n_{\sigma'}(-i\omega_l)\right\rangle_{\rm MC} \ \ .
\end{equation}
Only the components with $c = d$ are accessible in this way; in the single-orbital case, the components needed here are those with $a = b = \sigma$ and $c = d = \sigma'$.
\item Two-particle, three-frequency correlation function, defined as
{\small\begin{equation}
        g^{(3)}_{abcd}(i\omega_l, i\nu_m, i\nu'_n) = \frac{1}{\beta}\iiiint_0^\beta \d\tau_1 \d\tau_2 \d\tau_3 \d\tau_4\,
        e^{i\omega_l(\tau_2-\tau_3)} e^{i\nu_m(\tau_2-\tau_1)} e^{i\nu'_n(\tau_4-\tau_3)} 
        \langle \bar{c}_{a}(\tau_1) c_{b}(\tau_2) \bar{c}_{c}(\tau_3) c_{d}(\tau_4) \rangle \ \ ,
    \label{eq:g3w}
\end{equation}}
and sampled as
\begin{equation}
    \begin{split}
    g^{(3)}_{\sigma\sigma\sigma'\sigma'}(i\omega_l, i\nu_m, i\nu'_n) = \frac{1}{\beta}\Big\langle & \mathcal{M}^\sigma(i\nu_m, i\nu_m + i\omega_l)\,\mathcal{M}^{\sigma'}(i\nu'_n + i\omega_l, i\nu'_n) \\
    & - \delta_{\sigma\sigma'}\,\mathcal{M}^\sigma(i\nu_m, i\nu'_n)\,\mathcal{M}^{\sigma}(i\nu'_n + i\omega_l, i\nu_m + i\omega_l)\Big\rangle_{\rm MC} \ \ .
    \end{split}
\end{equation}
\end{enumerate}
The last two observables were newly implemented to compute two-particle quantities, such as response functions, within the BSE and dBSE frameworks described in the following sections.

\subsection{Evaluation of the charge susceptibility}
\label{sec:BSE}

\subsubsection{Bethe-Salpeter equation}
\begin{figure}[htbp]
    \centering
    \includegraphics[width=\textwidth]{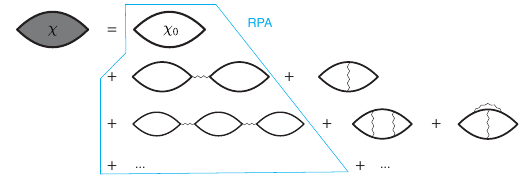}
    \caption{Diagrammatic expansion of the charge susceptibility in the interaction $\U$ (wavy lines). If the propagators are replaced by the non-interacting Green's function $G_0$ and only the infinite series of bubble diagrams is retained, the expansion reduces to the conventional RPA.}
    \label{fig:chiperturb}
\end{figure}

Diagrammatically, the charge susceptibility can be expressed as an infinite series of Feynman diagrams constructed from the fully dressed single-particle Green's functions connected by interaction lines $\U$, as illustrated in Fig.~\ref{fig:chiperturb}. The RPA corresponds to retaining only a subset of those diagrams, namely the infinite series of bubble diagrams.
While this approximation is adequate for weakly interacting systems, it breaks down in the strongly correlated regime, with vertex corrections (the remaining diagrams) playing an essential role. In the DMFT/EDMFT framework, it is possible to evaluate the local vertex corrections to the charge susceptibility. We first discuss the case of pure DMFT (local interactions), and then generalize to the EDMFT case. 

\paragraph{Generalized susceptibility.} With vertex corrections, the charge susceptibility no longer satisfies a Dyson-like equation as in RPA. Instead, one defines a generalized susceptibility
\begin{equation}
\chi^{\sigma\sigma'}_{\nu_m \nu'_n}(\q, i\omega_l) =
\frac{1}{\beta N}\sum_{\k\k'}
\Big[\big\langle \bar c_{\k\sigma}(i\nu_m) c_{\k+\q\,\sigma}(i\nu_m + i\omega_l)
\bar c_{\k'+\q\,\sigma'}(i\nu'_n + i\omega_l) c_{\k'\sigma'}(i \nu'_n)\big\rangle - (\text{disc.})\Big] \ \ ,
\label{eq:chi_gen_lattice}
\end{equation}
where $N$ is the number of $\k$-points in the FBZ. The disconnected term (disc.) is the product of the averages of the two density-like pairs, $\langle \bar c_{\k\sigma} c_{\k+\q\,\sigma}\rangle\langle \bar c_{\k'+\q\,\sigma'} c_{\k'\sigma'}\rangle$, which is non-zero only for $\q = 0$, $\omega_l = 0$. 
The generalized susceptibility satisfies the Bethe--Salpeter equation (BSE):
\begin{equation}
\chi^{\sigma\sigma'}_{\nu_m\nu'_n}(\q, i\omega_l) = \chi^{0,\sigma\sigma'}_{\nu_m\nu'_n}(\q, i\omega_l)
+ \frac{1}{\beta^2}\sum_{\nu_1\nu_2}\sum_{\sigma_1\sigma_2}
\chi^{0,\sigma\sigma_1}_{\nu_m\nu_1}(\q, i\omega_l)\,
\Gamma^{\sigma_1\sigma_2}_{\nu_1\nu_2}(\q, i\omega_l)\,
\chi^{\sigma_2\sigma'}_{\nu_2\nu'_n}(\q, i\omega_l) \ \ ,
\label{eq:BSE}
\end{equation}
where $\Gamma$ is the irreducible vertex in the particle-hole channel, and $\chi^0$ is the vertex-free generalized susceptibility (bubble), obtained from the interacting Green's function as 
\begin{equation}
\chi^{0,\sigma\sigma'}_{\nu_m\nu'_n}(\q, i\omega_l) =
-\beta\,\delta_{\sigma\sigma'}\,\delta_{\nu_m\nu'_n}\,\left\langle
G^\sigma(\k, i\nu_m)\,G^\sigma(\k+\q, i\nu_m + i\omega_l)\right\rangle_{\rm BZ} \ \ .
\label{eq:chi0}
\end{equation}
The physical charge susceptibility is recovered from its generalized counterpart according to 
\begin{equation}
\chi(\q, i\omega_l) = -\frac{1}{\beta^2}\sum_{\nu_m\nu'_n}\sum_{\sigma\sigma'}\chi^{\sigma\sigma'}_{\nu_m\nu'_n}(\q, i\omega_l) \ \ .
\label{eq:chi_from_gen}
\end{equation}
Note the minus sign, that enforces our convention that $\chi(\q,\omega)$ is a response function. With this convention, a frequency-independent density-density interaction $V$ enters the BSE as $\Gamma = -V$: Eqs.~\eqref{eq:chi_from_gen} and~\eqref{eq:BSE} then yield the RPA form $\chi = \chi_0/(1 - V\chi_0)$ of the main text, with $\chi_0 = -\frac{1}{\beta^2}\sum\chi^0$. \paragraph{Matrix notation.} For fixed $\q$ and $i\omega_l$, the generalized quantities are matrices with respect to the combined fermionic Matsubara-frequency and spin index $(\nu_m,\sigma)$. We denote these matrices in bold, e.g.\ $\bm{\chi}(\q, i\omega_l)$ is the matrix with elements $[\bm{\chi}]_{\nu_m\sigma,\,\nu'_n\sigma'} = \chi^{\sigma\sigma'}_{\nu_m\nu'_n}(\q, i\omega_l)$, and similarly for $\bm{\chi}^0$ and $\bm{\Gamma}$. Products and inverses of bold quantities are ordinary matrix products and inverses in the $(\nu_m,\sigma)$ space, and $\bm{1}$ is the identity matrix. Non-bold $\chi$ without fermionic indices always denotes a regular susceptibility, Eq.~\eqref{eq:chi_from_gen}. In this notation, the BSE~\eqref{eq:BSE} reads $\bm{\chi} = \bm{\chi}^0 + \beta^{-2}\,\bm{\chi}^0\bm{\Gamma}\bm{\chi}$, and is solved for each $\q$ and $i\omega_l$ as
\begin{equation}
\bm{\chi}(\q, i\omega_l) = \left[\bm{1}-\frac{1}{\beta^2}\bm{\chi}^{0}(\q, i\omega_l)\bm{\Gamma}(\q, i\omega_l)\right]^{-1}\bm{\chi}^{0}(\q, i\omega_l) \ \ .
\label{eq:BSE_matrix}
\end{equation}

\paragraph{DMFT approximation for the vertex.} The DMFT approximation for the susceptibility consists in replacing the exact, momentum-dependent vertex $\bm{\Gamma}(\q, i\omega_l)$ by the irreducible vertex of the impurity problem, $\bm{\Gamma}_{\rm imp}(i\omega_l)$, in the same way as the lattice self-energy is replaced by the impurity self-energy~\cite{Georges1996}. The bubble~\eqref{eq:chi0} is evaluated with the DMFT lattice Green's function, Eq.~\textup{(18)} of the Methods. The impurity vertex is obtained from the impurity generalized susceptibility, which we measure directly with the impurity solver through the two-particle correlation function~\eqref{eq:g3w}. Removing its disconnected part yields
\begin{equation}
    \label{eq:matrixchi}
    \chi^{\sigma\sigma'}_{{\rm imp},\nu_m \nu'_n}(i\omega_l) = g^{(3)}_{\sigma\sigma\sigma'\sigma'}(i\omega_l, i\nu_m, i\nu'_n) - \beta\delta_{\omega_l,0}G_{\rm imp}^\sigma(i\nu_m)G_{\rm imp}^{\sigma'}(i\nu'_n) \ \ ,
\end{equation}
which is related to the regular impurity susceptibility of Eq.~\eqref{eq:SI_chi_imp} by 
\begin{equation}
\chi_{\rm imp}(i\omega_l) = -\frac{1}{\beta^2}\sum_{\nu_m\nu'_n}\sum_{\sigma\sigma'}\chi^{\sigma\sigma'}_{{\rm imp},\nu_m\nu'_n}(i\omega_l).
\end{equation}
The generalized impurity bubble is
\begin{equation}
    \label{eq:matrixchi0}
    \chi_{{\rm imp},\nu_m\nu'_n}^{0, \sigma\sigma'}(i\omega_l) = -\beta\delta_{\nu_m\nu'_n}\delta_{\sigma\sigma'}G_{\rm imp}^\sigma(i\nu_m)G_{\rm imp}^{\sigma}(i\nu_m+i\omega_l) \ \ ,
\end{equation}
and the impurity BSE, $\bm{\chi}_{\rm imp} = \bm{\chi}^0_{\rm imp} + \beta^{-2}\bm{\chi}^0_{\rm imp}\bm{\Gamma}_{\rm imp}\bm{\chi}_{\rm imp}$, is inverted to give
\begin{equation}
    \bm{\Gamma}_{\rm imp}(i\omega_l) = \beta^2\left\{\left[\bm{\chi}^{0}_{\rm imp}(i\omega_l)\right]^{-1} - \left[\bm{\chi}_{\rm imp}(i\omega_l)\right]^{-1}\right\} \ \ .
    \label{eq:Gamma_imp}
\end{equation}
Inserting $\bm{\Gamma}_{\rm imp}$ in place of $\bm{\Gamma}(\q, i\omega_l)$ in Eq.~\eqref{eq:BSE_matrix} and summing according to Eq.~\eqref{eq:chi_from_gen} gives the DMFT lattice susceptibility.

\subsubsection{Dual Bethe--Salpeter Equation}
\label{SI:dBSE}

While the conventional BSE is formulated in terms of the lattice bubble $\bm{\chi}^0$ and the impurity irreducible vertex $\bm{\Gamma}_{\rm imp}$, it is advantageous to reorganize it so that all local scattering processes are taken directly from the impurity model, and only the non-local propagation is resummed. This is the idea of the dual Bethe--Salpeter equation (dBSE)~\cite{rubtsov2012dual,vanloonDBSE2024}, which converges much faster with respect to the fermionic frequency cutoff. In this work, all the response function results are computed via the dBSE, using the implementation of Ref.~\cite{vanloonDBSE2024} in the TPRF library.

\paragraph{Splitting off the impurity susceptibility.} We split the generalized lattice susceptibility into the generalized impurity susceptibility, Eq.~\eqref{eq:matrixchi}, and a remainder:
\begin{equation}
    \bm{\chi}(\q, i\omega_l) = \bm{\chi}_{\rm imp}(i\omega_l) + \tilde{\bm{\chi}}(\q, i\omega_l) \ \ .
    \label{eq:dBSEn_split}
\end{equation}
The same splitting applies to the bubble. Let $\tilde{G}^\sigma(\bR,i\nu_m) = G^\sigma(\bR,i\nu_m) - \delta_{\bR,\mathbf{0}}\,G^\sigma(\bR, i\nu_m)$ be the local-removed lattice Green's function, and $\tilde G^\sigma(\k, i\nu_m)$ its lattice Fourier transform. Since the DMFT self-consistency imposes $G^\sigma(\bR = \mathbf{0}, i\nu_m) = G^\sigma_{\rm imp}(i\nu_m)$, the lattice bubble~\eqref{eq:chi0} splits as $\bm{\chi}^0(\q, i\omega_l) = \bm{\chi}^0_{\rm imp}(i\omega_l) + \tilde{\bm{\chi}}^0(\q, i\omega_l)$, with $\bm{\chi}^0_{\rm imp}$ given by Eq.~\eqref{eq:matrixchi0} and
\begin{equation}
    \tilde{\chi}^{0,\sigma\sigma'}_{\nu_m\nu'_n}(\q,i\omega_l) = -\beta\,\delta_{\sigma\sigma'}\,\delta_{\nu_m\nu'_n}\left\langle\tilde{G}^\sigma(\k,i\nu_m)\tilde{G}^{\sigma}(\k+\q,i\nu_m+i\omega_l)\right\rangle_{\rm BZ} \ \ ;
    \label{eq:dBSEn_chi0tilde}
\end{equation}
the cross terms vanish because $\langle \tilde G \rangle_{\rm BZ} = 0$.

\paragraph{Bethe--Salpeter equation for $\tilde{\bm{\chi}}$.} The lattice and impurity susceptibilities satisfy the BSEs $\bm{\chi} = \bm{\chi}^0 + \beta^{-2}\bm{\chi}^0\bm{\Gamma}\bm{\chi}$ and $\bm{\chi}_{\rm imp} = \bm{\chi}^0_{\rm imp} + \beta^{-2}\bm{\chi}^0_{\rm imp}\bm{\Gamma}_{\rm imp}\bm{\chi}_{\rm imp}$. Subtracting the two and using the splittings above yields an exact equation for $\tilde{\bm{\chi}}$:
\begin{equation}
    \tilde{\bm{\chi}} = \tilde{\bm{\chi}}^0 + \frac{1}{\beta^2}\left[\tilde{\bm{\chi}}^0\bm{\Gamma}\bm{\chi}_{\rm imp} + \bm{\chi}^0_{\rm imp}\bm{\Gamma}\tilde{\bm{\chi}} + \tilde{\bm{\chi}}^0\bm{\Gamma}\tilde{\bm{\chi}} + \bm{\chi}^0_{\rm imp}\left(\bm{\Gamma} - \bm{\Gamma}_{\rm imp}\right)\bm{\chi}_{\rm imp}\right] \ \ ,
    \label{eq:dBSEn_exact}
\end{equation}
where the arguments $(\q, i\omega_l)$ have been omitted for compactness.

\begin{figure}[htbp]
    \centering
    \begin{tikzpicture}[
    line width=1.2pt,
    every node/.style={font=\large},
    lens/.style={draw, line join=round},
    tri/.style={draw, fill=white, line join=round},
]
\definecolor{chicol}{RGB}{122,124,116}
\definecolor{impcol}{RGB}{150,176,176}
\definecolor{dualcol}{RGB}{245,226,226}

\def\w{1.3}    %
\def\h{0.62}   %
\def\tw{1.0}   %
\def\bw{2.6}   %

\begin{scope}[yshift=1.9cm]
  \fill[chicol] (-\w,0) to[out=48,in=132] (\w,0) to[out=-132,in=-48] (-\w,0);
  \draw[lens] (-\w,0) to[out=48,in=132] (\w,0) to[out=-132,in=-48] (-\w,0);
  \node at (0,0) {$\chi$};

  \node at (2.4,0) {$=$};

  \begin{scope}[xshift=4.8cm]
    \fill[impcol] (-\w,0) to[out=48,in=132] (\w,0) to[out=-132,in=-48] (-\w,0);
    \draw[lens] (-\w,0) to[out=48,in=132] (\w,0) to[out=-132,in=-48] (-\w,0);
    \node at (0,0) {$\chi_{\rm imp}$};
  \end{scope}

  \node at (7.2,0) {$-$};

  \begin{scope}[xshift=8.4cm]
    \fill[dualcol] (\tw,-\h) rectangle (\tw+\bw,\h);
    \draw (\tw,-\h) rectangle (\tw+\bw,\h);
    \node at (\tw+0.5*\bw,0) {$\bm{\chi}^{\rm d}$};
    \draw[tri] (0,0) -- (\tw,\h) -- (\tw,-\h) -- cycle;
    \node at (0.62*\tw,0) {$L$};
    \draw[tri] (2*\tw+\bw,0) -- (\tw+\bw,\h) -- (\tw+\bw,-\h) -- cycle;
    \node at (\tw+\bw+0.38*\tw,0) {$L$};
  \end{scope}
\end{scope}

\begin{scope}[yshift=-0.4cm]
  \fill[dualcol] (-\w,-\h) rectangle (\w,\h);
  \draw (-\w,\h) -- (\w,\h);
  \draw (-\w,-\h) -- (\w,-\h);
  \node at (0,0) {$\bm{\chi}^{\rm d}$};

  \node at (2.4,0) {$=$};

  \begin{scope}[xshift=4.8cm]
    \draw (-\w,\h) -- (\w,\h);
    \draw (-\w,-\h) -- (\w,-\h);
    \node at (0,0) {$\tilde{\bm{\chi}}^0$};
  \end{scope}

  \node at (7.2,0) {$+$};

  \begin{scope}[xshift=8.4cm]
    \def\sw{1.45}  %
    \draw (0,\h) -- (\sw,\h);
    \draw (0,-\h) -- (\sw,-\h);
    \node at (0.5*\sw,0) {$\tilde{\bm{\chi}}^0$};
    \draw (\sw,-\h) rectangle (2*\sw,\h);
    \node at (1.5*\sw,0) {$\bm{F}$};
    \fill[dualcol] (2*\sw,-\h) rectangle (3*\sw,\h);
    \draw (2*\sw,\h) -- (3*\sw,\h);
    \draw (2*\sw,-\h) -- (3*\sw,-\h);
    \draw (2*\sw,-\h) -- (2*\sw,\h);
    \node at (2.5*\sw,0) {$\bm{\chi}^{\rm d}$};
  \end{scope}
\end{scope}
\end{tikzpicture}
    \caption{Diagrammatic representation of the dual Bethe--Salpeter equation. Top: the lattice susceptibility $\chi$ is the impurity susceptibility $\chi_{\rm imp}$ minus the dual susceptibility $\bm{\chi}^{\rm d}$ contracted with the fermion-boson vertices $L$, Eq.~\eqref{eq:dBSEn_chi}. Bottom: ladder equation for $\bm{\chi}^{\rm d}$, built from the local-removed bubble $\tilde{\bm{\chi}}^0$ and the impurity reducible vertex $\bm{F}$, Eq.~\eqref{eq:dBSEn_dual}.}
    \label{fig:dbse}
\end{figure}
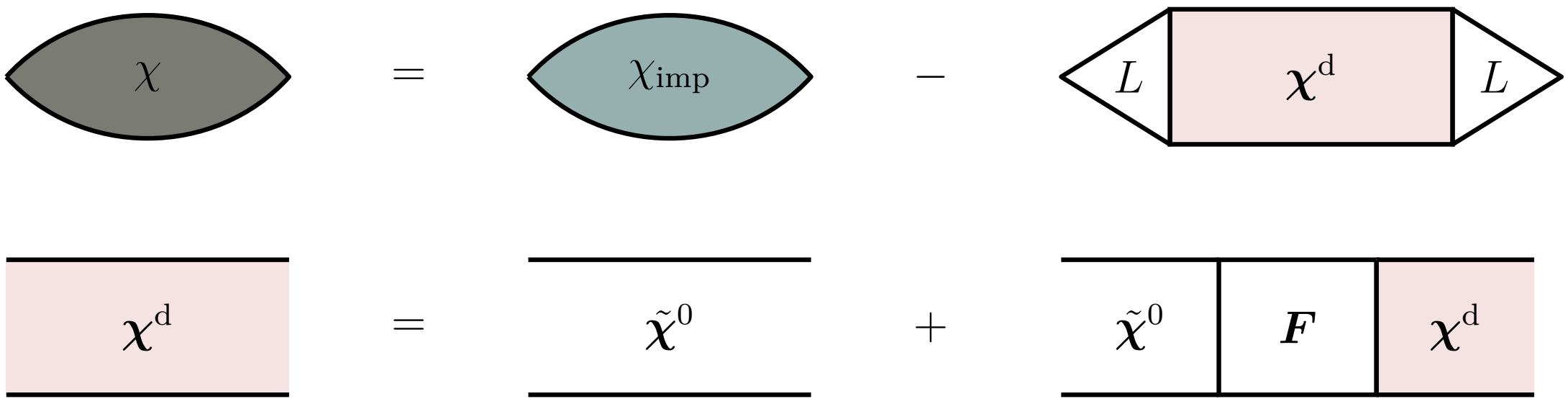

\paragraph{DMFT approximation for the vertex.} As in the conventional BSE, the DMFT approximation consists in replacing $\bm{\Gamma}(\q, i\omega_l)$ by $\bm{\Gamma}_{\rm imp}(i\omega_l)$, which cancels the last term of Eq.~\eqref{eq:dBSEn_exact}: 
\begin{equation}
    \tilde{\bm{\chi}} = \tilde{\bm{\chi}}^0 + \frac{1}{\beta^2}\left[\tilde{\bm{\chi}}^0\bm{\Gamma}_{\rm imp}\bm{\chi}_{\rm imp} + \bm{\chi}^0_{\rm imp}\bm{\Gamma}_{\rm imp}\tilde{\bm{\chi}} + \tilde{\bm{\chi}}^0\bm{\Gamma}_{\rm imp}\tilde{\bm{\chi}}\right].
    \label{eq:dBSEn_approx}
\end{equation} 
We now introduce the left and right fermion-boson vertices
\begin{equation}
    \bm{\Lambda}^{\rm L} = \left[\bm{1} - \frac{1}{\beta^2}\bm{\chi}^0_{\rm imp}\bm{\Gamma}_{\rm imp}\right]^{-1} = \bm{\chi}_{\rm imp}\left[\bm{\chi}^0_{\rm imp}\right]^{-1} \ \ , \qquad
    \bm{\Lambda}^{\rm R} = \left[\bm{1} - \frac{1}{\beta^2}\bm{\Gamma}_{\rm imp}\bm{\chi}^0_{\rm imp}\right]^{-1} = \left[\bm{\chi}^0_{\rm imp}\right]^{-1}\bm{\chi}_{\rm imp} \ \ ,
    \label{eq:dBSEn_Lambda}
\end{equation}
and the impurity reducible vertex, defined by $\bm{\chi}_{\rm imp} = \bm{\chi}^0_{\rm imp} + \beta^{-2}\bm{\chi}^0_{\rm imp}\bm{F}\bm{\chi}^0_{\rm imp}$, so that 
\begin{equation}
    \bm{F}  = \beta^2\left[\bm{\chi}^{0}_{\rm imp}\right]^{-1}
    \left[\bm{\chi}_{\rm imp} - \bm{\chi}^{0}_{\rm imp}\right]
    \left[\bm{\chi}^{0}_{\rm imp}\right]^{-1} = \bm{\Gamma}_{\rm imp}\bm{\Lambda}^{\rm L} \ \ ,
    \label{eq:dBSEn_F}
\end{equation}
Eq.~\eqref{eq:dBSEn_approx} is then solved by
\begin{equation}
    \tilde{\bm{\chi}} = \bm{\Lambda}^{\rm L}\,\bm{\chi}^{\rm d}\,\bm{\Lambda}^{\rm R} \ \ ,
    \label{eq:dBSEn_chitilde}
\end{equation}
where the dual susceptibility $\bm{\chi}^{\rm d}$ obeys a BSE in which the local-removed bubble $\tilde{\bm{\chi}}^0$ plays the role of the propagator, and the impurity reducible vertex $\bm{F}$ that of the vertex:
\begin{equation}
    \bm{\chi}^{\rm d}(\q, i\omega_l) = \tilde{\bm{\chi}}^0(\q, i\omega_l) + \frac{1}{\beta^2}\tilde{\bm{\chi}}^0(\q, i\omega_l)\bm{F}(i\omega_l)\bm{\chi}^{\rm d}(\q, i\omega_l) \ \ .
    \label{eq:dBSEn_dual}
\end{equation}
The physical susceptibility is then determined by the combination of Eqs.~\eqref{eq:dBSEn_split} and \eqref{eq:dBSEn_dual}, as depicted diagrammatically in Fig.~\ref{fig:dbse}. The procedure requires three two-particle quantities at the impurity level: $\bm{F}$ follows from the measured $g^{(3)}$ as above, and $\bm{\Lambda}^{\rm L,R}$ only enter through their sums over the external index, which are obtained from the measured $g^{(2)}$, as detailed below. Importantly, the irreducible vertex $\bm{\Gamma}_{\rm imp}$, which can display divergences~\cite{vanloonDBSE2024}, never needs to be computed.

\paragraph{Regular susceptibility.} Summing Eq.~\eqref{eq:dBSEn_split} over fermionic frequencies and spins according to Eq.~\eqref{eq:chi_from_gen}, the sums over the external indices of $\bm{\Lambda}^{\rm L,R}$ can be carried out, and the result is expressed in terms of the fermion-boson vertex $L$ of Ref.~\cite{vanloonDBSE2024} [their Eq.~(23)]:
\begin{equation}
    \chi(\q,i\omega_l) =\chi_{\rm imp}(i\omega_l)-\sum_{\nu_m\nu'_n}\sum_{\sigma\sigma'}L^{\sigma}(-i\omega_l, i\nu_m + i\omega_l)\,\chi^{{\rm d},\sigma \sigma'}_{\nu_m\nu'_n}(\q,i\omega_l)\,L^{\sigma'}(i\omega_l, i\nu'_n) \ \ ,
    \label{eq:dBSEn_chi}
\end{equation}
where $\chi_{\rm imp}$ is the regular impurity susceptibility of Eq.~\eqref{eq:SI_chi_imp}. The vertex $L$, summed over the spin of the external density, is obtained from the measured two-frequency correlation function~\eqref{eq:g2w} by amputating the two fermionic legs of its connected part~\cite{vanloonDBSE2024} [their Eqs.~(12)--(14)]:
\begin{equation}
    L^{\sigma}(i\omega_l, i\nu_m) = -\frac{\sum_{\sigma'}\left[g_{\sigma\sigma\sigma'\sigma'}^{(2)}(i\omega_l,i\nu_m) - \beta \delta_{\omega_l,0} G^{\sigma}_{\rm imp}(i\nu_m) G^{\sigma'}_{\rm imp}(\tau = 0^+)\right]}{\beta\, G^\sigma_{\rm imp}(i\nu_m)G^\sigma_{\rm imp}(i\nu_m + i\omega_l)} \ \ .
    \label{eq:dBSEn_L}
\end{equation}
With this normalization, which is the one used in TPRF, the factor $1/\beta^2$ of Eq.~\eqref{eq:chi_from_gen} is absorbed into the two vertices, so that $L$ has units of energy, and $L = 1/\beta$ for non-interacting electrons. For a real Hamiltonian, as considered here, $L^{\sigma}(-i\omega_l, i\nu_m + i\omega_l) = L^{\sigma}(i\omega_l, i\nu_m)$~\cite{vanloonDBSE2024} [their Eq.~(17)]. Note that Ref.~\cite{vanloonDBSE2024} labels correlation functions by their number of operator pairs rather than frequencies: our $g^{(3)}$ and $g^{(2)}$ correspond to their $g^{(4)}$ and $g^{(3)}$, our $\chi_{\rm imp}$ to their $X$ (up to the sign convention), and our $\bm{\chi}^{\rm d}$ to their $\tilde\chi$.

Compared with the conventional BSE, the dual formulation offers improved numerical efficiency and stability. Since $\tilde G$ decays faster than $G$ at large Matsubara frequencies, the dual bubble $\tilde{\bm{\chi}}^0$ decays as $\nu_m^{-4}$, and the frequency cutoff error of Eq.~\eqref{eq:dBSEn_chi} scales as $N_\nu^{-3}$, instead of $N_\nu^{-1}$ for the conventional BSE, where $N_\nu$ is the number of fermionic frequencies retained~\cite{vanloonDBSE2024}. In addition, since the dominant local correlations are already captured by the impurity susceptibility, the remaining dual correction is typically small, and the formulation ensures the correct atomic-limit behavior, where the lattice susceptibility reduces to the impurity result.

\subsubsection{The case of EDMFT}
\label{SI:susceptibility_EDMFT}
In EDMFT, the impurity vertex is evaluated using the self-consistent local interaction $\mathcal{D}(i\omega_l)$. This interaction provides a local effective representation of the non-local lattice interaction $\U(\q,i\omega_l)$. However, when reconstructing the momentum-dependent lattice response, the explicit non-local part of $\U(\q,i\omega_l)$ must be restored in the BSE.

Let us denote $\bm{\chi}_\Gamma$ the generalized lattice susceptibility obtained by solving the BSE with the impurity vertex,
\begin{equation}
    \bm{\chi}_{\Gamma} = \bm{\chi}^0 + \frac{1}{\beta^2}\bm{\chi}^0 \bm{\Gamma}_{\rm imp} \bm{\chi}_{\Gamma} \ \ ,
\end{equation}
where the arguments $(\q, i\omega_l)$ have been omitted for compactness, and $\chi_\Gamma$ the corresponding regular susceptibility, obtained from Eq.~\eqref{eq:chi_from_gen}. Since a bare density--density interaction $V$ enters the kernel as $-V$, the impurity vertex $\bm{\Gamma}_{\rm imp}$ already contains, in EDMFT, the local interaction contribution $-\mathcal{D}(i\omega_l)$. The lattice BSE kernel must therefore subtract this local contribution and replace it with the full lattice interaction $-\U(\q,i\omega_l)$. The generalized lattice susceptibility consequently satisfies, in components,
\begin{equation}
    \chi^{\sigma\sigma'}_{\nu_m\nu'_n} = \chi^{0,\sigma\sigma'}_{\nu_m\nu'_n} + \frac{1}{\beta^2}\sum_{\nu_1\nu_2}\sum_{\sigma_1\sigma_2}\chi^{0,\sigma\sigma_1}_{\nu_m\nu_1}\left[\Gamma^{\sigma_1\sigma_2}_{{\rm imp},\nu_1\nu_2} + \mathcal{D} - \U\right]\chi^{\sigma_2\sigma'}_{\nu_2\nu'_n} \ \ ,
\end{equation}
which reduces to the RPA result in the weak-coupling limit. Since the correction $\mathcal{D} - \U$ is independent of the fermionic frequencies and spins, the sums over these indices can be carried out explicitly. Converting to regular susceptibilities with Eq.~\eqref{eq:chi_from_gen}, the physical susceptibility is
\begin{equation}
    \chi(\q, i\omega_l) = \frac{1}{\chi_\Gamma(\q, i\omega_l)^{-1} + \mathcal{D}(i\omega_l) - \U(\q, i\omega_l)}. 
    \label{eq:chi_EDMFT}
\end{equation}
This EDMFT approximation of the charge susceptibility is thermodynamically consistent~\cite{vanloonThermodynamicConsistency2015} and satisfies charge conservation in the
long-wavelength limit~\cite{vanloonPlasmonsStronglyCorrelated2014}.

\subsection{Implementation notes}
\label{sec:impl_notes}
\subsubsection{Analytic Continuation}
\label{sec:analytic_continuation}
The correlation functions obtained throughout this work are defined on the imaginary-time or Matsubara-frequency axis, whereas experimentally accessible spectra are real-frequency quantities. For example, the electronic spectral function is given by
\begin{equation}
A(\omega)=-\frac{1}{\pi}\mathrm{Im}\,G(\omega).
\end{equation}
The imaginary- and real-frequency quantities are related by analytic continuation. However, recovering the real-frequency spectrum from imaginary-axis data is an ill-conditioned inverse problem, since the available numerical data are finite and inevitably contain statistical noise. Small uncertainties in the input data may therefore produce large variations in the reconstructed spectrum.

Throughout this work, analytic continuation is performed using the maximum entropy (MaxEnt) method implemented in \texttt{ana\_cont}~\cite{KAUFMANN2023}. MaxEnt regularizes the inverse problem by determining the most probable positive spectrum that is consistent with both the imaginary-axis data and a chosen default model~\cite{JARRELL1996}. The singular-value-decomposition solver provided by \texttt{ana\_cont} is employed together with the $\chi^2$-kink criterion for selecting the regularization parameter. After continuation, the reconstructed spectrum is transformed back to the imaginary axis to verify consistency with the original input data.

For fermionic quantities, such as the single-particle Green's function, the continuation is based on
\begin{equation}
G(i\nu_n)=\int_{-\infty}^{\infty}\d\omega\,
\frac{A(\omega)}{i\nu_n-\omega},
\end{equation}
corresponding to \texttt{kernel\_mode = 'freq\_fermionic'} in \texttt{ana\_cont}. The input data are local or momentum-resolved Green's functions obtained from the DMFT or EDMFT calculations.

For bosonic quantities, such as the charge susceptibility, the continuation uses
\begin{equation}
\chi(i\omega_l)=\frac{2}{\pi}\int_0^\infty\d\omega\,
\frac{\omega}{\omega^2+\omega_l^2}\,
\mathrm{Im}\,\chi(\omega),
\end{equation}
which corresponds to \texttt{kernel\_mode = 'freq\_bosonic'}. The real part of the susceptibility is then reconstructed from the Kramers--Kronig relation,
\begin{equation}
\mathrm{Re}\,\chi(\omega)=
\mathrm{Re}\!\left[
\frac{1}{\pi}
\int_{-\infty}^{\infty}
\d\omega'
\frac{\mathrm{Im}\,\chi(\omega')}
{\omega'-(\omega+i\eta)}
\right].
\end{equation}

\subsubsection{Electron Density Fixing in EDMFT}
\label{SI:density_fixing}

During the EDMFT self-consistency cycle, both the hybridization function $\Delta$ and the dynamical interaction $\mathcal{D}$ change from one iteration to the next, so the chemical potential $\mu$ has to be adjusted to keep the electron density at its prescribed value $n_{\mathrm{target}}$. We update $\mu$ once per iteration with a Newton step based on the impurity compressibility. Once the impurity problem has been solved at chemical potential $\mu$, with given $\Delta$ and $\mathcal{D}$, two quantities are available: the impurity density $n_{\mathrm{imp}} = \sum_\sigma \langle n_\sigma \rangle$, which CTSEG measures directly from the segment configurations, and the local charge susceptibility $\chi_{\mathrm{imp}}(i\omega_l)$ of Eq.~\eqref{eq:SI_chi_imp}, which is computed anyway to construct the polarization $\Pi_{\mathrm{imp}}$. Since the chemical potential couples to the total impurity density, the response of the density to $\mu$ at fixed $\Delta$ and $\mathcal{D}$ is exactly the static susceptibility,
\begin{equation}
    \left.\frac{\partial n_{\mathrm{imp}}}{\partial\mu}\right|_{\Delta,\mathcal{D}}
    = \int_0^\beta \mathrm{d}\tau\, \langle \delta n(\tau)\, \delta n(0) \rangle_{\Delta,\mathcal{D}}
    = -\chi_{\mathrm{imp}}(i\omega_0 = 0),
\end{equation}
where the minus sign follows from our convention $\chi_{\mathrm{imp}}(\omega \to 0) < 0$. The density mismatch is then corrected to first order by
\begin{equation}
    \delta\mu_n = \frac{n_{\mathrm{target}} - n_{\mathrm{imp}}}{-\chi_{\mathrm{imp}}(i\omega_0)}.
\end{equation}

The self-consistency condition~\eqref{eq:SI_sc2_explicit} also yields a new interaction $\mathcal{D}_{\mathrm{new}}$ for the next iteration, which by itself shifts the density. Because $n_\sigma^2 = n_\sigma$, a static density--density interaction contains a one-body part: $\tfrac{1}{2}\mathcal{D}_0 n^2 = \mathcal{D}_0\, n_\uparrow n_\downarrow + \tfrac{1}{2}\mathcal{D}_0\, n$, i.e.\ a Hubbard term plus a shift $\mathcal{D}_0/2$ of the local level. A change $\delta\mathcal{D}_0 = \mathcal{D}_{\mathrm{new}}(i\omega_0) - \mathcal{D}(i\omega_0)$ of the static interaction between iterations therefore shifts the level by $\delta\mathcal{D}_0/2$, which we compensate in the same step:
\begin{equation}
    \mu_{\mathrm{new}} = \mu + \delta\mu_n + \tfrac{1}{2}\left[\mathcal{D}_{\mathrm{new}}(i\omega_0) - \mathcal{D}(i\omega_0)\right].
\end{equation}
The new chemical potential enters the local level of the next impurity problem and all subsequent lattice Dyson equations. As a safeguard during the first iterations, $-\chi_{\mathrm{imp}}(i\omega_0)$ is bounded from below by $0.5~\mathrm{eV}^{-1}$ and $|\delta\mu_n|$ is capped at $20$~meV per iteration; neither bound is active close to convergence, where $\delta\mu_n$ vanishes. Since the update only involves the density and the density--density correlation function, it does not rely on the impurity Green's function, whose Monte Carlo estimator becomes noisy when the hybridization is weak. Once the target density was reached, the production runs were restarted from the converged solution with $\mu$ held fixed.

\subsubsection{Convergence Criteria}
\label{SI:convergence}

The convergence of the DMFT and EDMFT self-consistency loops is monitored by comparing the hybridization function $\Delta$ and, in EDMFT, the self-consistent interaction $\mathcal{D}$ between two consecutive iterations. The comparison is performed in Matsubara-frequency space after transforming the corresponding imaginary-time quantities. For the pure DMFT calculations, convergence is reached when the relative change of the hybridization function is below $1\%$. For the EDMFT calculations, both the hybridization function $\Delta$ and the interaction $\mathcal{D}$ are required to have relative changes below $2\%$ simultaneously.

\subsubsection{Fourier Transform with Discrete Lehmann Representation}
\label{SI:DLR}

Almost all Fourier transforms between imaginary-time and Matsubara-frequency representations, $G(i\nu) \leftrightarrow G(\tau)$ and $\mathcal{D}(i\omega) \leftrightarrow \mathcal{D}(\tau)$, are performed using the discrete Lehmann representation (DLR)~\cite{Kaye2022DLR}. The DLR provides a compact representation of finite-temperature correlation functions and enables accurate and efficient transformations between imaginary-time and Matsubara-frequency spaces, while reducing the sensitivity of the transformations to statistical noise in the Monte Carlo data. This is particularly useful for the repeated Fourier transforms required during the self-consistency cycle. An exception is made when transforming a noise-free Matsubara-frequency function to imaginary time. In this case, we use the direct Matsubara Fourier transform given in Eq.~\eqref{eq:MatsubaraFourier}. This applies when constructing the input dynamical interaction $\mathcal{D}(\tau)$ directly from the model, as well as when constructing the hybridization function $\Delta(\tau)$ from quantities that have already been reconstructed in the DLR basis.

\subsection{Summary}
\label{SI:summary}

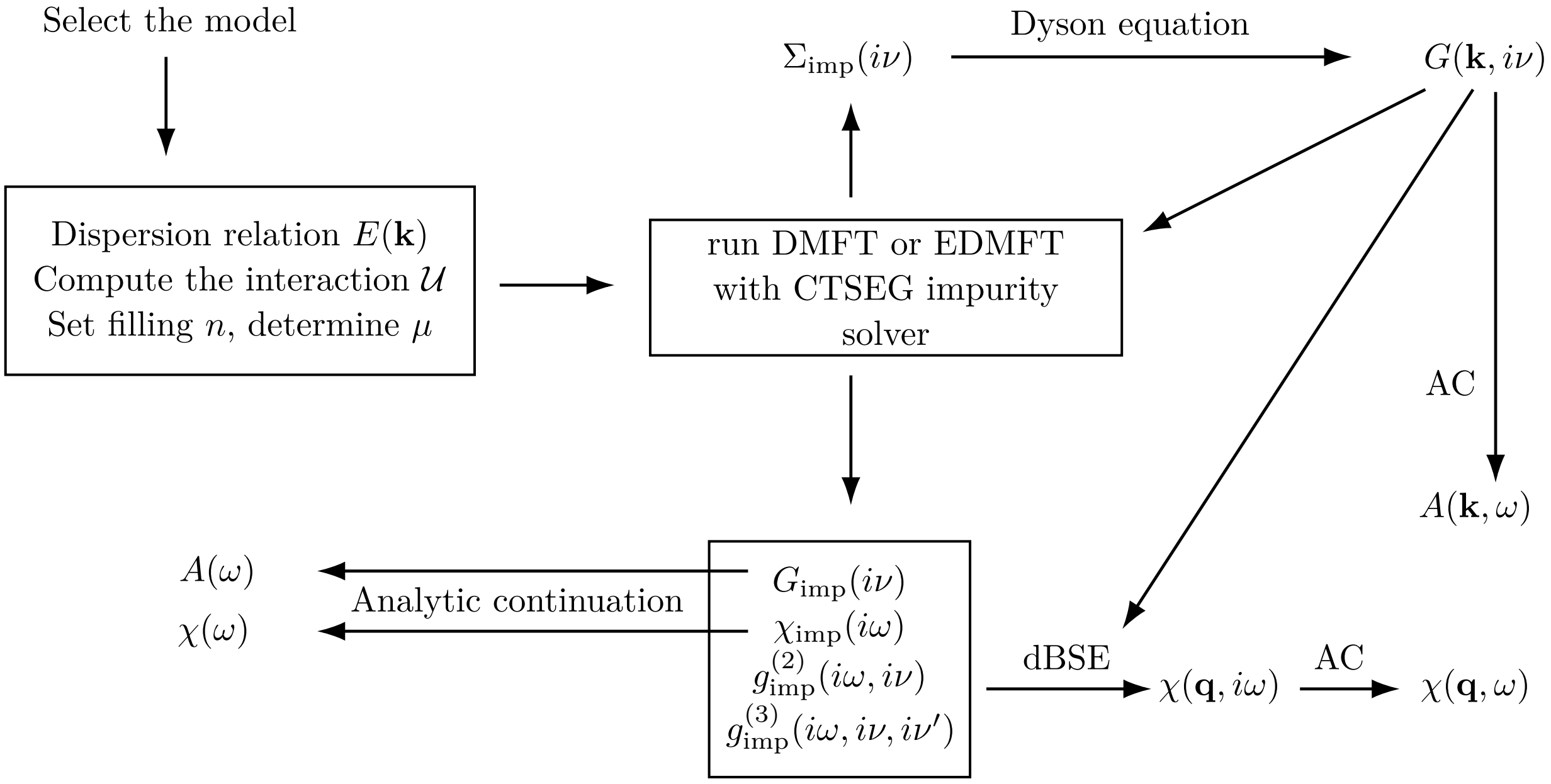
\begin{figure}[htbp]
    \centering
    \tikzset{every picture/.style={line width=0.75pt}}
\begin{tikzpicture}[x=0.75pt,y=0.75pt,yscale=-1,xscale=1,font=\fontsize{10.5pt}{13.5pt}\selectfont]

\draw[-{Latex[length=3mm,width=2mm]}, line width=0.9pt]    (88,70) -- (88,110) ;
\draw[-{Latex[length=3mm,width=2mm]}, line width=0.9pt]    (221,161) -- (267,161) ;
\draw[-{Latex[length=3mm,width=2mm]}, line width=0.9pt]    (590,83) -- (477,140) ; 
\draw[-{Latex[length=3mm,width=2mm]}, line width=0.9pt]    (361,126) -- (361,88) ;
\draw[-{Latex[length=3mm,width=2mm]}, line width=0.9pt]    (320,275) -- (148,275) ;
\draw [-{Latex[length=3mm,width=2mm]}, line width=0.9pt]   (361,197) -- (361,249) ;
\draw[-{Latex[length=3mm,width=2mm]}, line width=0.9pt]    (415,322) -- (481,322) ;
\draw[-{Latex[length=3mm,width=2mm]}, line width=0.9pt]    (609,83) -- (469.09,298.32) ;
\draw[-{Latex[length=3mm,width=2mm]}, line width=0.9pt]    (320,299) -- (148,299) ;
\draw[-{Latex[length=3mm,width=2mm]}, line width=0.9pt]    (540,322) -- (580,322) ;

\draw[-{Latex[length=3mm,width=2mm]}, line width=0.9pt]    (401,70) -- (561,70) ;

\draw[-{Latex[length=3mm,width=2mm]}, line width=0.9pt]    (618,84) -- (618,240) ;

\draw (89.5,55) node   [align=left] {\begin{minipage}[lt]{80.92pt}\setlength\topsep{0pt}\centering
Select the model
\end{minipage}};
\draw    (24,121.75) -- (211,121.75) -- (211,196.75) -- (24,196.75) -- cycle  ;
\draw (117.5,159.25) node   [align=left] {\begin{minipage}[lt]{124.44pt}\setlength\topsep{0pt}\centering
Dispersion relation $E(\k)$\\Compute the interaction $\mathcal{U}$\\Set filling $n$, determine $\mu$
\end{minipage}};
\draw    (281,135) -- (469,135) -- (469,189) -- (281,189) -- cycle  ;
\draw (375,162) node   [align=left] {\begin{minipage}[lt]{125.12pt}\setlength\topsep{0pt}\centering
run DMFT or EDMFT with CTSEG impurity solver
\end{minipage}};
\draw (360,71) node   [align=left] {\begin{minipage}[lt]{58.48pt}\setlength\topsep{0pt}\centering
 $\Sigma_\text{imp}(i\nu)$
\end{minipage}};
\draw (423,50) node [anchor=north west][inner sep=0.75pt]   [align=left] {Dyson equation};
\draw (614,71) node   [align=left] {\begin{minipage}[lt]{55.76pt}\setlength\topsep{0pt}\centering
$G(\k, i\nu)$
\end{minipage}};
\draw (610,250) node   [align=left] {\begin{minipage}[lt]{55.76pt}\setlength\topsep{0pt}\centering
$A(\k, \omega)$
\end{minipage}};
\draw (600,200) node   [align=left] {\begin{minipage}[lt]{55.76pt}\setlength\topsep{0pt}\centering
AC
\end{minipage}};
\draw    (304.49,263.17) -- (408.49,263.17) -- (408.49,357.17) -- (304.49,357.17) -- cycle  ;
\draw (356.49,310.17) node   [align=left] {\begin{minipage}[lt]{68pt}\setlength\topsep{0pt}\centering
$G_\text{imp}(i\nu)$\\$\chi_\text{imp}(i\omega)$\\$g^{(2)}_\text{imp}(i\omega, i\nu)$\\$g^{(3)}_\text{imp}(i\omega, i\nu, i\nu')$
\end{minipage}};
\draw (428,303) node [anchor=north west][inner sep=0.75pt]   [align=left] {dBSE};
\draw (508,321) node   [align=left] {\begin{minipage}[lt]{55.76pt}\setlength\topsep{0pt}\centering
$\chi(\q, i\omega)$\\
\end{minipage}};
\draw (160,280) node [anchor=north west][inner sep=0.75pt]   [align=left] {Analytic continuation};
\draw (107,299) node   [align=left] {\begin{minipage}[lt]{59.84pt}\setlength\topsep{0pt}\centering
$\chi(\omega)$
\end{minipage}};
\draw (544,303) node [anchor=north west][inner sep=0.75pt]   [align=left] {AC};
\draw (610,321) node   [align=left] {\begin{minipage}[lt]{55.76pt}\setlength\topsep{0pt}\centering
$\chi(\q, \omega)$\\
\end{minipage}};
\draw (108.5,275.5) node   [align=left] {\begin{minipage}[lt]{52.36pt}\setlength\topsep{0pt}\centering
$A(\omega)$
\end{minipage}};

\end{tikzpicture}
    \caption{Flowchart of water-on-2D-material DMFT setup.}
    \label{fig:workflow}
\end{figure}

The overall workflow of the calculation is summarized in Fig.~\ref{fig:workflow}. Starting from a chosen lattice model, the electronic structure is specified by the dispersion relation $E(\k)$, together with the interaction $\U$ and the chemical potential $\mu$. The interacting problem is then solved within the DMFT or EDMFT framework using the CTSEG impurity solver, yielding $\Sigma_{\mathrm{imp}}(i\nu)$ and local correlation functions. The lattice Green's function is obtained via the Dyson equation, and the momentum-resolved susceptibility $\chi(\q,i\omega)$ is computed using the dual Bethe--Salpeter equation. Finally, analytic continuation (AC) provides real-frequency observables such as $A(\omega)$, $\chi(\omega)$ and $\chi(\q,\omega)$.

\section{From the Hubbard-Holstein atom to solvated electron transport}
\label{SI:HH_atom}

\subsection{Partition function of the Hubbard-Holstein atom}
\label{SI:partition_function}

In the limit $t = 0$, each site of the local model with the single-mode surface response $\hat g_\ell(i\omega_l) = \omega_0^2/(\omega_0^2 + \omega_l^2)$ (Eq.~\textup{(3)} of the main text) is a Hubbard atom coupled to a local oscillator of frequency $\omega_0$: the Hubbard-Holstein atom, with Hamiltonian
\begin{align}
\hat{H}&=U\hat{n}_\up \hat{n}_\dn - \mu (\hat{n}-1) + g(\hat{b}^\dagger+\hat{b})(\hat{n}-1)+\omega_0 \hat{b}^\dagger \hat{b} \ \ ,
\label{eq:H_HH}
\end{align}
where $\hat n = \hat n_\up + \hat n_\dn$ is the total electron number. Integrating out the oscillator yields the retarded on-site interaction $\mathcal{D}(i\omega_l) = U - (2g^2/\omega_0)\,\omega_0^2/(\omega_0^2+\omega_l^2)$, so that $U = \U(\infty)$ and $2g^2/\omega_0 = \Delta\U$. We denote $E_{\rm p} \equiv g^2/\omega_0 = \Delta \U/2$ the polaron energy, and $\U(0) = U - \Delta\U$ the static on-site interaction. Coupling the oscillator to $\hat n - 1$ rather than $\hat n$ makes half filling particle-hole symmetric; the two choices differ only by a shift of the chemical potential by $\Delta\U$ and a constant. With the coupling to $\hat n$, a singly occupied site is stabilized by $E_{\rm p}$, as stated in the main text.

The Hamiltonian acts on the Hilbert space spanned by the Fock states $\ket{n_\up,n_\dn,n_b}$, with $n_\up\in \{0,1\}$, $n_\dn\in \{0,1\}$ and $n_b \in \mathbb{N}$, with creation operators $c^\dagger_\up$, $c^\dagger_\dn$ and $b^\dagger$, respectively. It is diagonal in the electronic occupation numbers $\hat{n}_\sigma=c^\dagger_\sigma c_\sigma$, but not in the bosonic occupation number. For the partition function, we have
\begin{align}
    Z &= \Tr_{\up,\dn,b}\, e^{-\beta \hat{H}} 
    = \sum_{n_\up, n_\dn=0,1} e^{-\beta U n_\up n_\dn + \beta \mu (n_\up+n_\dn-1)} \,\Tr_b\, e^{-\beta \hat{H}_b[n_\up,n_\dn]} \ \ , \notag \\
    \hat{H}_b &= g(\hat{b}^\dagger + \hat{b})(n_\up+n_\dn-1)+\omega_0 \hat{b}^\dagger \hat{b} \ \ . \notag
\end{align}
Here, $\hat{H}_b$ depends on the values $n_\up$, $n_\dn$, not on the operators, and acts on the bosonic Hilbert space only. This construction is similar to the Falicov-Kimball model, where there is one ``immobile'' fermion that can be integrated out, but here both fermions are immobile.

The notation is made more compact by introducing the total electron number $n = n_\up + n_\dn$ and measuring the chemical potential with respect to $U/2$, $\mu=\frac{U}{2}+\delta\mu$:
\begin{align}
    Z &= \sum_{n_\up, n_\dn=0,1} e^{-\beta \frac{U}{2} (n^2-2n)  + \beta \delta\mu (n-1)} \,\Tr_b\, e^{-\beta \hat{H}_b[n]} \ \ , \qquad 
    \hat{H}_b[n] = g(\hat{b}^\dagger + \hat{b})(n-1)+\omega_0 \hat{b}^\dagger \hat{b} \ \ . \notag
\end{align}
The bosonic part of the partition function $Z_b=\Tr_b\, e^{-\beta \hat{H}_b[n]}$ can be evaluated for each value of $n$ separately.

First, if $n=1$, then $\hat{H}_b = \omega_0 \hat{b}^\dagger \hat{b}$ is diagonal in the bosonic occupation,
\begin{equation}
    Z_b \overset{n=1}{=} \sum_{n_b=0}^\infty e^{-\beta \omega_0 n_b} = \frac{1}{1- e^{-\beta \omega_0}} \ \ , \notag
\end{equation}
as usual for a quantum harmonic oscillator.

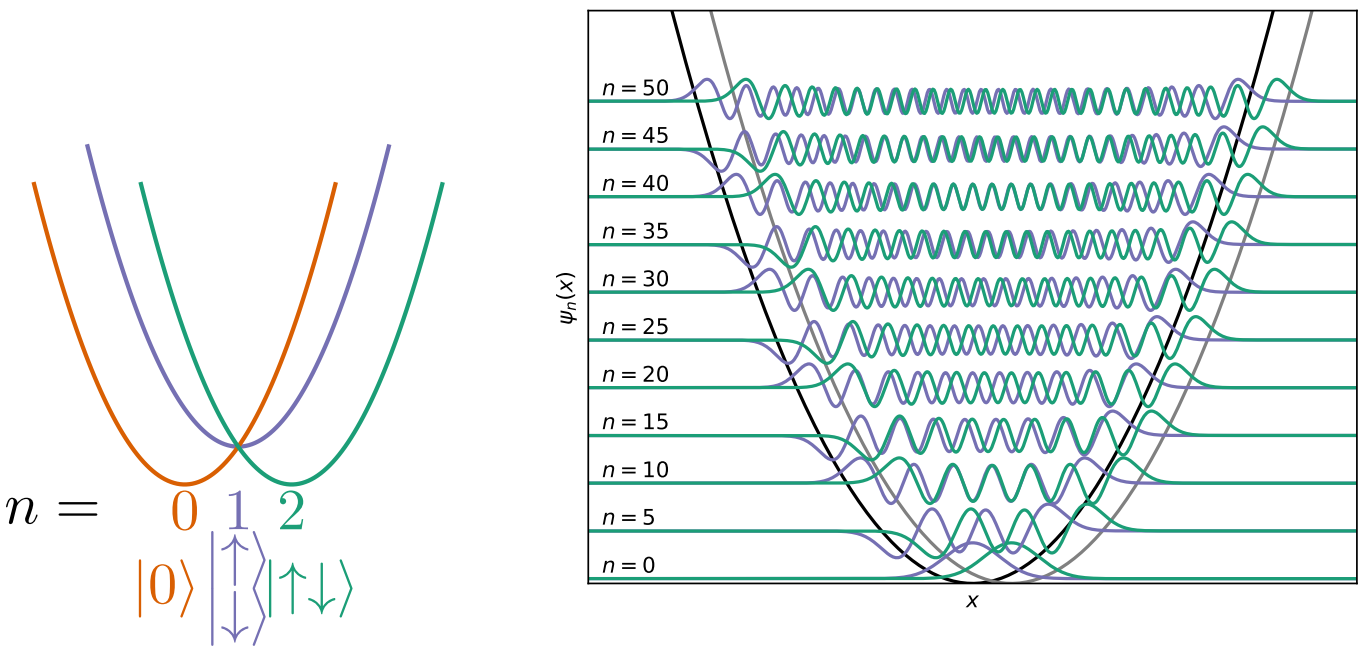
\begin{figure}
    \centering
    \begin{tikzpicture}[scale=0.25]
        \draw[thick,myblue,domain=-4:4,samples=100] plot (\x,0.5*\x*\x);

        \draw[thick,myred,domain=-4:4,samples=100] plot (\x-1.414,0.5*\x*\x-1);

        \draw[thick,mygreen,domain=-4:4,samples=100] plot (\x+1.414,0.5*\x*\x-1);

        \node[color=black] at (-1.414-3.5,-1-0.7) {$n=$};
        \node[color=myred] at (-1.414,-1-0.7) {$0$};
        \node[color=mygreen] at (+1.414,-1-0.7) {$2$};
        \node[color=myblue] at (0,-1-0.7) {$1$};
        
        \node[color=myred] at (-1.414-0.5,-1-2.75) {$\ket{0}$};
        \node[color=mygreen] at (+1.414+0.5,-1-2.75) {$\ket{\up\dn}$};
        \node[color=myblue] at (0,-1-2) {$\ket{\up}$};
        \node[color=myblue] at (0,-1-3.5) {$\ket{\dn}$};
        
    \end{tikzpicture}
\includegraphics[width=0.4\columnwidth]{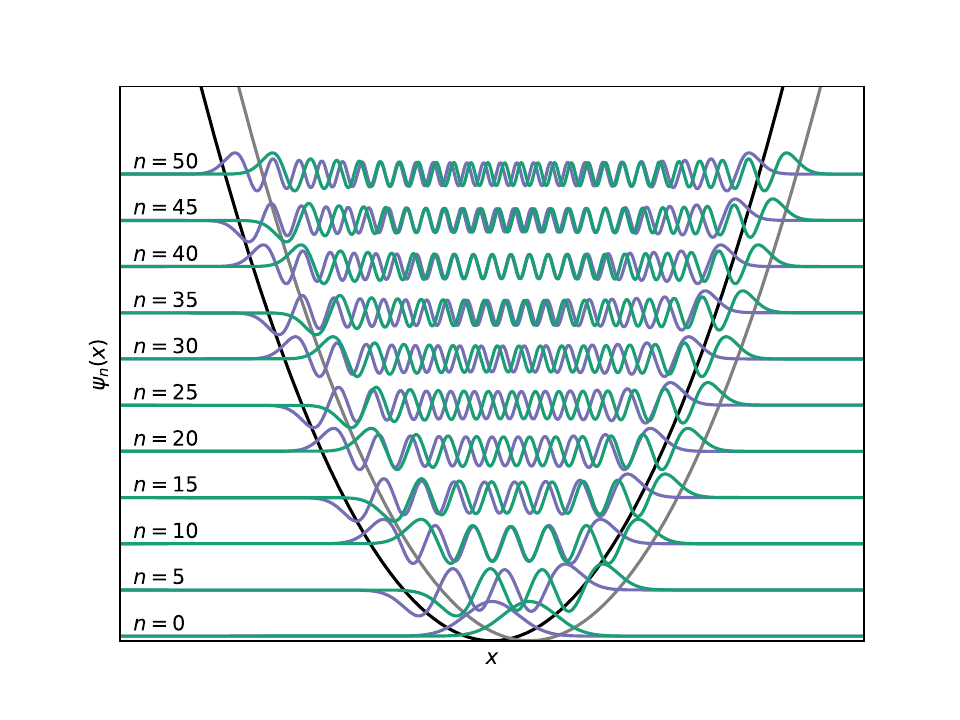}
    \caption{\textbf{a} Harmonic oscillator potentials corresponding to the different electronic configurations. Note that all three cross in the origin.
\textbf{b} Selected eigenfunctions of two harmonic oscillators whose center has been shifted by $\sqrt{2}g \omega_0^{-3/2}$, illustrated for $\omega_0=1$ and $g=1$. The black and gray parabolas are the potentials and the blue and green lines the wavefunctions.
}
    \label{fig:harmonic}
\end{figure}

Second, for $n=2$, $\hat{H}_b=\omega_0 \hat{b}^\dagger \hat{b} + g (\hat{b}^\dagger+\hat{b})$ is a shifted harmonic oscillator. Similarly, for $n=0$, $\hat{H}_b=\omega_0 \hat{b}^\dagger \hat{b} - g (\hat{b}^\dagger+\hat{b})$, which has the same shape but the opposite sign of the linear term. This shift can be eliminated by introducing a new operator $\hat{a}$ as $\hat{b}=\hat{a}+\alpha$, where $\alpha =-g/\omega_0$ for $n=2$ and $\alpha =+g/\omega_0$ for $n=0$:
\begin{equation}
    \hat{H}_b[n=2] = \hat{H}_b[n=0] = \omega_0 \hat{a}^\dagger \hat{a}- E_{\rm p} \ \ . \notag
\end{equation}
The constant term must be kept here, since it determines the statistical weight of the different electronic sectors. The corresponding partition functions at fixed electronic occupation are 
\begin{equation}
    Z_b \overset{n=0,2}{=} \frac{e^{\beta E_{\rm p}}}{1-e^{-\beta \omega_0}} \ \ . \notag
\end{equation}
Collecting the partition functions with their fermionic Boltzmann factors, and taking into account the multiplicity two of the $n=1$ sector,
\begin{equation}
        Z=  \frac{2+2\, e^{-\beta U/2}\, e^{\beta E_{\rm p}} \cosh(\beta \delta \mu) }{1-e^{-\beta \omega_0}} \ \ .
        \label{eq:Z_HH}  
\end{equation}

Importantly, all electronic configurations lead to a harmonic oscillator with the same frequency $\omega_0$; only the center of the oscillator is shifted in energy and position. Introducing the oscillator coordinate $x = (\hat b^\dagger + \hat b)/\sqrt{2\omega_0}$ (unit mass), its equilibrium position is $\langle x\rangle = \sqrt{2/\omega_0}\,\alpha=-\sqrt{2}\, g\,\omega_0^{-3/2}$ for $n=2$, so that $\frac{1}{2}\omega^2_0 \langle x \rangle^2= E_{\rm p}$ is the potential energy associated with the offset. The $n=0$ configuration has the same energy but $\langle x\rangle $ is shifted the other way. The potential energy landscapes are sketched in Fig.~\ref{fig:harmonic}a.

The probabilities of the electronic sectors follow from the corresponding terms of the partition function. Introducing $\zeta \equiv e^{-\beta (U/2- E_{\rm p})} = e^{-\beta\U(0)/2}$, the statistical weights of the $n = 0, 1, 2$ sectors are proportional to $\zeta e^{-\beta \delta\mu}$, $2$ and $\zeta e^{\beta \delta\mu}$, respectively; for instance, $p(n=2) = \zeta e^{\beta\delta\mu}/[2 + 2\zeta\cosh(\beta\delta\mu)]$. The mean occupation is
\begin{equation}
    \langle \hat n \rangle = 1 + \frac{\zeta \sinh (\beta \delta \mu)}{1 + \zeta \cosh (\beta \delta \mu)} \ \ ,
    \label{eq:N_HH}
\end{equation}
which fixes $\delta \mu$ for a given filling, and the variance of the total electron number is
\begin{equation}
    \Var(\hat n) = \langle \hat n^2 \rangle - \langle \hat n \rangle^2 = \frac{\zeta \left[\zeta + \cosh(\beta \delta \mu)\right]}{\left[1 + \zeta \cosh (\beta \delta \mu)\right]^2} \ \ .
    \label{eq:VarN_HH}
\end{equation}
At half-filling ($\delta \mu = 0$), this reduces to $\Var(\hat n) = \zeta/(1+\zeta)$. In the limit $\zeta \to 0$ (no double occupancy), Eq.~\eqref{eq:VarN_HH} reduces to $\Var(\hat n) = \langle \hat n \rangle (1 - \langle \hat n \rangle)$, in agreement with the classical hopping description of Sec.~\ref{SI:hopping}.

The partition function of the Hubbard-Holstein atom is easy to calculate because the fermionic occupation numbers are good quantum numbers. The coupling to the oscillator only shifts the energy of the $n\neq 1$ sectors relative to the $n=1$ sector, by $-E_{\rm p}$. In the pure Hubbard atom at half filling ($\mu=U/2$), $U$ is the energy difference between the $n\neq 1$ and $n=1$ sectors; this role is now taken by the static interaction $\U(0) = U-2E_{\rm p}$. Thus, for all statistics involving the fermionic occupation numbers, such as $\Var(\hat n)$, the Hubbard-Holstein atom is exactly equivalent to a Hubbard atom with interaction $\U(0) = \mathcal{D}(i\omega_l = 0)$, consistent with the interpretation of the oscillator as inducing a retarded interaction on the impurity~\cite{hafermannSelfenergyVertex2014}. Since there is no electronic kinetic energy, the electrons are immobile, and therefore infinitely slow compared to the oscillator.

\subsection{Green's function: inhomogeneous broadening}
\label{SI:green_function}

Calculating the Green's function is more involved than the partition function, since the operators $c^\dagger_\sigma$, $c_\sigma$ connect sectors with different electron numbers, and therefore with differently shifted oscillators. Applying $c_\sigma$ or $c^\dagger_\sigma$ suddenly changes the harmonic oscillator potential of Fig.~\ref{fig:harmonic}a. In the K\"{a}ll\'{e}n-Lehmann representation,
\begin{equation}
G_\sigma(z) = \frac{1}{Z}\sum_{a,b} \left(e^{-\beta E_a}+e^{-\beta E_b}\right) \frac{\left|\langle a| c^\dagger_\sigma |b\rangle\right|^2}{z-E_a+E_b} \ \ ,
\label{eq:gz}
\end{equation}
where $a$ and $b$ are eigenstates of the full Hamiltonian with $n+1$ and $n$ electrons, respectively, the matrix element reduces to the overlap between eigenstates of the two shifted oscillators, $\langle a| c^\dagger_\sigma |b\rangle = \braket{n_b^a; n+1}{n_b^b; n}$, illustrated in Fig.~\ref{fig:harmonic}b. These overlaps (Franck-Condon factors) give rise to a set of peaks separated by $\omega_0$, corresponding to the absorption or emission of oscillator quanta.

When $\omega_0 \lesssim T$, these peaks merge, and the Green's function is well described by treating the oscillator semiclassically. Since the electronic transition is fast compared to the oscillator, it occurs at a fixed oscillator coordinate $x$ (Franck-Condon principle). In the sector with $n$ electrons, the potential energy is $V_n(x) = \frac{1}{2}\omega_0^2 x^2 + g\sqrt{2\omega_0}\,(n-1)\,x + E_{\rm el}(n)$, with $E_{\rm el}(n)$ the electronic energy at fixed occupations, so that the energy of a transition $n \to n+1$ at coordinate $x$ is
\begin{equation}
    \epsilon(x) = V_{n+1}(x) - V_n(x) = E_{\rm el}(n+1) - E_{\rm el}(n) + g\sqrt{2\omega_0}\, x \ \ .
\end{equation}
It depends linearly on $x$, which is distributed according to the classical thermal distribution in the initial sector: a Gaussian centered on the equilibrium position $x_i$ of the initial sector, with variance $\langle \delta x^2 \rangle = T/\omega_0^2$. Each transition therefore contributes a Gaussian peak to the spectral function $A_\sigma(\omega) = -\frac{1}{\pi}\im G_\sigma(\omega + i0^+)$, centered on $\epsilon(x_i)$ and with width
\begin{equation}
    \sigma_\epsilon = g\sqrt{2\omega_0}\,\sqrt{\langle\delta x^2\rangle} = \sqrt{\Delta \U\, T} \ \ .
    \label{eq:broadening}
\end{equation}
This is an inhomogeneous broadening: each value of the oscillator coordinate yields a sharp transition, and the thermal spread of the coordinate translates into a spread of transition energies. Going beyond the classical limit, $T$ is replaced by $(\omega_0/2)\coth(\omega_0/2T)$ in Eq.~\eqref{eq:broadening}, and the Gaussian resolves into the discrete Franck-Condon peaks~\cite{ciuchiDynamicalMeanfield1997}.

The positions of the peaks follow from the equilibrium positions of the initial sectors. At half filling, with $\U(0) \gg T$ so that $n = 1$ for all thermally accessible states, the oscillator is centered at $x_1 = 0$, and the electron addition ($1 \to 2$) and removal ($1 \to 0$) peaks are located at $\omega = \pm U/2$. Thus, the single-particle gap is controlled by the bare interaction $U = \U(\infty)$, even though the thermodynamics is controlled by the static interaction $\U(0)$. Similarly, at low filling, with sites either empty or singly occupied, the addition peak of an empty site (oscillator at $x_0$) and the removal peak of a singly occupied site (oscillator at $x_1$) are separated by $g\sqrt{2\omega_0}\,(x_0 - x_1) = 2E_{\rm p} = \Delta\U$: the occupied-state peak is shifted down by $\Delta\U$ with respect to the bare level, which itself lies $E_{\rm p} = \Delta\U/2$ above the thermodynamic (polaron) level. 

This is the Franck-Condon principle: the Green's function describes photoemission, a ``fast'' process where the electronic configuration changes suddenly and the oscillator has no time to adapt, whereas the thermodynamics and statistical probabilities are ``slow''. The decoupling is perfect in the Hubbard-Holstein atom, since there is no dynamics in the electronic sector itself; in models with hybridization, the decoupling is imperfect since the kinetic energy of the electrons introduces its own dynamical time scales.

\subsection{Classical hopping description of the density correlations}
\label{SI:hopping}

\subsubsection{Master equation}
\label{SI:master_equation}

In the strong coupling regime, where electrons are well-localized on lattice sites $i$ so that quantum interference between neighboring sites can be neglected, the occupations $\{ n \}$ of each site behave as classical stochastic variables. We assume that the on-site repulsion is strong enough that double occupation is forbidden: $n_i = 0$ or 1. The state of the system is then described by the classical probability $P(\{n\},t)$ of finding the configuration $\{n\}$ at time $t$. Provided electron hops between sites are rare compared with the time the
liquid needs to relax after each hop, successive hops are uncorrelated and $P$ obeys
a master equation,
\begin{equation}
  \frac{d P(\{n\},t)}{dt}=\sum_{\{n'\}}\Big[\,
    W\!\left(\{n'\}\!\to\!\{n\}\right)P(\{n'\},t)
    -W\!\left(\{n\}\!\to\!\{n'\}\right)P(\{n\},t)\Big].
  \label{eq:master}
\end{equation}
The only allowed moves $\{ n \} \to \{ n' \}$ are hops of one electron between neighboring sites; such a hop happens with a rate $k$ if there is an electron on the starting site and no electron on the destination site:
\begin{equation}
  W\big(\{n\}\to\{n\}^{\,i\to j}\big)=k\,n_i(1-n_j),
  \label{eq:rates}
\end{equation}
where $\{n\}^{\,i\to j}$ denotes the configuration obtained from $\{n\}$ by moving one electron from $i$ to $j$. Eq.~\eqref{eq:master} defines a symmetric exclusion process, whose properties have been studied in detail. Here, to keep the discussion self-contained, we provide a compact derivation of its density correlation function. 

\subsubsection{Mean occupation}
\label{SI:mean_occupation}

We first derive the time evolution equation for the mean occupation, which will serve as an input the determine the density correlation function. The mean occupation of site $i$ is
\begin{equation}
  \langle n_i\rangle(t)=\sum_{\{n\}} n_i\,P(\{n\},t),
\end{equation}
where $n_i$ is read off from the configuration $\{n\}$. Multiplying
Eq.~\eqref{eq:master} by $n_i$ and summing over $\{n\}$ gives two double sums. In the
first (arrivals), $\{n\}$ and $\{n'\}$ are both summed over all configurations, so we
may simply exchange their names. After this relabelling both double sums carry the
same factor $W(\{n\}\to\{n'\})P(\{n\},t)$ and can be combined:
\begin{equation}
  \frac{d\langle n_i\rangle}{dt}
  =\sum_{\{n\}} P(\{n\},t)\sum_{\{n'\}}W\!\left(\{n\}\!\to\!\{n'\}\right)\Delta n_i,
  \qquad \Delta n_i = n_i(\{n'\})-n_i(\{n\}).
  \label{eq:moves}
\end{equation}
Only moves \emph{out of} the current configuration now appear, each weighted by how
much it changes $n_i$.
For a given $\{n\}$, only hops along the $z=6$ bonds touching site $i$ change $n_i$,
and there are two kinds:
\begin{itemize}
  \item an electron leaves $i$ for a neighbor $i+\delta$: this requires
        $n_i=1$ and $n_{i+\delta}=0$, occurs at rate
        $k\,n_i(1-n_{i+\delta})$, and gives $\Delta n_i=-1$;
  \item an electron arrives at $i$ from $i+\delta$: this requires
        $n_{i+\delta}=1$ and $n_i=0$, occurs at rate
        $k\,n_{i+\delta}(1-n_i)$, and gives $\Delta n_i=+1$.
\end{itemize}
Collecting the $2z$ terms,
\begin{equation}
  \sum_{\{n'\}}W\!\left(\{n\}\!\to\!\{n'\}\right)\Delta n_i
  =k\sum_{\delta}\Big[n_{i+\delta}(1-n_i)-n_i(1-n_{i+\delta})\Big]
  =k\sum_{\delta}\big(n_{i+\delta}-n_i\big),
  \label{eq:linear}
\end{equation}
where the products $n_i n_{i+\delta}$ cancel between the two terms. As a result
\begin{equation}
  \frac{d\langle n_i\rangle}{dt}
  =k\sum_{\delta}\Big(\langle n_{i+\delta}\rangle-\langle n_i\rangle\Big).
  \label{eq:firstmoment}
\end{equation}

\subsubsection{Density correlations}
\label{SI:density_correlations}

We now introduce the density structure factor,
\begin{equation}
  S_{ij}(t)=\big\langle \delta n_i(t)\,\delta n_j(0)\big\rangle,
  \qquad \delta n_i=n_i-n,\quad n=\langle n_i\rangle .
\end{equation}
This average has two parts: an average over the configuration $\{m\}$ occupied at
$t=0$, drawn from the equilibrium distribution $P_{\rm eq}$, and an average over the
subsequent stochastic evolution. Writing $P_{\{m\}}(\{n\},t)$ for the probability of
finding $\{n\}$ at time $t$ having started from $\{m\}$,
\begin{equation}
  S_{ij}(t)=\sum_{\{m\}}P_{\rm eq}(\{m\})\,\delta n_j(\{m\})\;
  \underbrace{\sum_{\{n\}}\delta n_i(\{n\})\,P_{\{m\}}(\{n\},t)}_{\textstyle \equiv\,\overline{\delta n_i}(t\,|\,\{m\})} .
  \label{eq:Sdef}
\end{equation}
The underbraced quantity is the mean occupation of site $i$ at time $t$
for the particular initial condition $\{m\}$. Since $P_{\{m\}}$ still obeys the master
equation~\eqref{eq:master}, the derivation leading to Eq.~\eqref{eq:firstmoment}
applies unchanged, and
\begin{equation}
  \frac{d}{dt}\,\overline{\delta n_i}(t\,|\,\{m\})
  =k\sum_{\delta}\Big[\overline{\delta n_{i+\delta}}(t\,|\,\{m\})
  -\overline{\delta n_i}(t\,|\,\{m\})\Big].
\end{equation}
The remaining factors in Eq.~\eqref{eq:Sdef}, $P_{\rm eq}(\{m\})\delta n_j(\{m\})$, do
not depend on $t$; multiplying by them and summing over $\{m\}$ therefore gives the
same equation for $S_{ij}$ itself,
\begin{equation}
\frac{d S_{ij}(t)}{dt}
  =k\sum_{\delta}\Big[S_{i+\delta,\,j}(t)-S_{ij}(t)\Big].
  \label{eq:Seom}
\end{equation}

The initial value $S_{ij}(0)$ vanishes if $i \neq j$: the sites are uncorrelated in the static limit. On the same site, $S_{ii}(0) = \mathrm{Var}(n_i) = \langle n_i^2 \rangle - n^2$, with $\langle n_i^2 \rangle = n$ so that
\begin{equation}
  S_{ij}(0)=n(1-n)\,\delta_{ij}.
\end{equation}
Thus, introducing the Fourier transform 
$S_{\mathbf q}=\sum_{\mathbf R}e^{-i\mathbf q\cdot\mathbf R}S_{\mathbf R}$, 
\begin{equation}
  S_{\mathbf q}(t)=n(1-n)\,e^{-\Gamma_{\mathbf q}t},
  \qquad
  \Gamma_{\mathbf q}=k\sum_{\boldsymbol\delta}\big(1-e^{i\mathbf q\cdot\boldsymbol\delta}\big), 
  \label{eq:Sq}
\end{equation}
where the $\boldsymbol \delta$ are the six bond vectors connected to a given site. The local structure factor is 
\begin{equation}
     S(t) = n(1-n) \left\langle e^{-\Gamma_{\q} t} \right\rangle_{\rm BZ}, 
\end{equation}
If the relaxation of the density correlations is probed at times $t \ll k^{-1}$ (our numerical procedure probes the relaxation at frequencies of order $T$, see below), then one can approximate $\langle e^{-\Gamma_{\q} t} \rangle_{\rm BZ}\approx e^{-\langle \Gamma_{\q} \rangle_{\rm BZ} t}$, and using that $\langle e^{i \q \boldsymbol \delta} \rangle_{\rm BZ} = 0 $ one obtains: 
\begin{equation}
     S(t) = n(1-n) e^{-z k t}, 
\end{equation}
At short times, the local density correlations on the lattice thus have an exponential decay, with a rate that is simply the single-bond hopping rate $k$ times the number of neighbors $z$. We note, however, that in general the decay is not purely exponential. 

\section{Water on real materials}
\label{SI:real_materials}

\subsection{Construction of the electron-electron interaction}
\label{SI:real_U}

In the model system of Sec.~\ref{sec:SI_toy_model}, the electrons interacted through
the bare Coulomb repulsion supplemented by the liquid-mediated attraction,
Eq.~\eqref{eq:SI_Uq_final}. In a real material, the band that is retained in the
low-energy model is embedded in a manifold of other bands. In the constrained random phase approximation (cRPA), it is assumed that the resulting interband excitations self-consistently screen the Coulomb interaction in the band of interest. 
We first recall the
cRPA construction for the dry material (Sec.~\ref{SI:cRPA}), then solve the coupled
water/interband screening problem exactly, and finally obtain a closed scalar expression by retaining a single Wannier channel in the cRPA polarization (Sec.~\ref{SI:rank_one_P}).

\subsubsection{Constrained random phase approximation (cRPA)}
\label{SI:cRPA}

The cRPA polarizability is constructed from the \emph{ab initio} band structure,
i.e.\ in the three-dimensional periodic geometry of the DFT
supercell. Throughout this subsubsection, $\mathbf{K}$ and $\mathbf{Q}$ denote
three-dimensional wavevectors, and $\mathbf{G}$ three-dimensional reciprocal lattice
vectors of the supercell. The constrained polarization is obtained by
excluding the particle-hole transitions that occur entirely within the target band:
\begin{equation}
\begin{aligned}
    P^\mathrm{cRPA}_{\mathbf{G}\mathbf{G}'}(\mathbf{Q}, \omega)
    = \sum_{(\nu,\nu')\notin(\text{target}, \text{target})}
      \int_\text{BZ} \frac{\d \mathbf{K}}{(2\pi)^3}\;
    & \frac{n_\mathrm{F}\left[E_{\nu'}(\mathbf{K})\right]
            - n_\mathrm{F}\left[E_\nu(\mathbf{K} + \mathbf{Q})\right]}
           {E_{\nu'}(\mathbf{K}) - E_{\nu}(\mathbf{K} + \mathbf{Q}) + (\omega + i\eta)}
    \\[2pt]
    \times \;
    & M^{\mathbf{G}}_{\nu\nu'}(\mathbf{K}, \mathbf{Q})\,
      \left[M^{\mathbf{G}'}_{\nu\nu'}(\mathbf{K}, \mathbf{Q})\right]^{*} \ \ ,
\end{aligned}
    \label{eq:SI_P_cRPA}
\end{equation}
with the transition matrix elements
\begin{equation}
    M^{\mathbf{G}}_{\nu\nu'}(\mathbf{K}, \mathbf{Q})
    = \langle \mathbf{K} + \mathbf{Q}, \nu |\,
      e^{i(\mathbf{Q} + \mathbf{G})\cdot\rr}\,
      | \mathbf{K}, \nu' \rangle \ \ .
\end{equation}
Here $\nu$ and $\nu'$ label the band indices, $n_\mathrm{F}$ is the Fermi--Dirac
distribution, and the summation excludes transitions in which both the initial and the
final state belong to the target band. The partially screened interaction then
follows from the Dyson equation
\begin{equation}
    \mathsf{U}
    = \mathsf{V}
    + \mathsf{V} \mathsf{P}\mathsf{U}
    \qquad \Longleftrightarrow \qquad
    \mathsf{U}
    = \left[\,\mathsf{1} - \mathsf{V}\mathsf{P}\right]^{-1}\mathsf{V}
    \label{eq:SI_U_cRPA_matrix}
\end{equation}
where the sans-serif symbols are
matrices in $(\mathbf{G},\mathbf{G}')$ for every $(\mathbf{Q},\omega)$ . $\mathsf{V}$ is the bare Coulomb kernel: 
\begin{equation}
    V(\rr, \rr') = \frac{1}{4\pi\epsilon_0}\frac{e^2}{|\rr - \rr'|}
    \qquad \Longleftrightarrow \qquad
    \mathsf{V}_{\mathbf{G}\mathbf{G}'}(\mathbf{Q})
    = \delta_{\mathbf{G}\mathbf{G}'}\,
      \frac{e^2}{\epsilon_0\,|\mathbf{Q} + \mathbf{G}|^{2}}
\end{equation}
Eqs.~\eqref{eq:SI_P_cRPA}
and \eqref{eq:SI_U_cRPA_matrix} are evaluated for the dry material: we neglect the
modification of the electronic structure by the water beyond the electrostatic coupling
retained explicitly below.

\subsubsection{Adding the water contribution}
\label{SI:water_cRPA}

We now place the material in contact with the liquid, in the geometry of
Sec.~\ref{SI:assumptions}: the 2D material is centered on the plane $z=0$ and the water
occupies the half-space $z > d$. 
Integrating out the liquid charge fluctuations, as done in
Sec.~\ref{SI:integrate}, replaces the bare Coulomb interaction by the water-screened
kernel $V_{\ell} = V + V\chi_{\ell}V$, which is precisely the kernel~\eqref{eq:SI_Uq} obtained
there. Written in the mixed representation
\begin{equation}
    V_{\ell}(\q, z, z', \omega)
    = v_{\q}\left[e^{-q|z-z'|}
      - \tilde g_{\ell}(\q,\omega)\, e^{q(z + z')}\right] \ \ ,
    \qquad v_{\q} = \frac{e^2}{2\epsilon_0 q} \ \ ,
    \label{eq:SI_Vw_kernel}
\end{equation}
where $\tilde g_{\ell}$ is the water surface response function \emph{defined relative to the $z = 0$ plane}. 

We will neglect in all that follows any local-field effects in the cRPA polarization: we assume that $\mathsf{P}$ is diagonal in the space of in-plane reciprocal lattice vectors, so that it similarly admits a mixed representation $P(\q, z, z', \omega)$, with $\q$ an unrestricted in-plane wavevector. The effective Coulomb kernel $\U$ for the traget band electrons is then obtained by replacing the bare interaction $V$ with the water-screened kernel $V_{\ell}$ in the cRPA Dyson equation~\eqref{eq:SI_U_cRPA_matrix}:
\begin{equation}
    \U = V_{\ell} + V_{\ell}\, P\, \U
    \qquad \Longleftrightarrow \qquad
    \U = \left(1 - V_{\ell}P\right)^{-1}V_{\ell} \ \ ,
    \label{eq:SI_Dyson_full}
\end{equation}
where all quantities are now operators in $(z, z')$ space at fixed $(\q,\omega)$. Expanding Eq.~\eqref{eq:SI_Dyson_full}
generates, besides the two separate screening series, all the mixed terms
$V\chi_{\ell}VPV$, $VPV\chi_{\ell}V$, \dots, i.e.\ the mutual screening of the water and
of the interband transitions. It is useful to introduce, alongside $\U$, the
dry cRPA interaction in the mixed representation: 
\begin{equation}
    U = V + V P U = \left(1 - VP\right)^{-1}V \ \ ,
    \label{eq:SI_Dyson_dry}
\end{equation}
with $V(\q,z,z') = v_{\q}e^{-q|z-z'|}$. 

The key simplification is that, because by assumption the electronic orbitals and the water charge do
not overlap, the water contribution
to the Coulomb kernel factorizes into a product of a function of $z$ and a function of
$z'$. Introducing 
\begin{equation}
    f_{\q}(z) = e^{qz} \ \ ,
    \label{eq:SI_fq}
\end{equation}
Eq.~\eqref{eq:SI_Vw_kernel} reads
\begin{equation}
    \Delta V \equiv V_{\ell} - V
    = - v_{\q}\, \tilde g_{\ell}(\q,\omega)\, |f_{\q}\rangle\langle f_{\q}| \ \ ,
    \label{eq:SI_DeltaV_rankone}
\end{equation}
that is, the water modifies the Coulomb kernel by a rank-one operator. Thanks to this property, the inverse $(1 - V_{\ell} P)^{-1}$ can be computed explicitly. We start by factoring out the
water-free screening. Using $V_{\ell} = V + \Delta V$ with
Eq.~\eqref{eq:SI_DeltaV_rankone},
\begin{align}
    1 - V_{\ell}P &= 1 - VP - \Delta V\, P \\
    &= \left(1 - VP\right)\left[1 - \left(1 - VP\right)^{-1}\Delta V\, P\right] \\
    & = \left(1 - VP\right)
      \left[1 + v_{\q}\tilde g_{\ell}\,|\Lambda_{\q}\rangle\langle f_{\q}|P\right],
    \label{eq:SI_factorization}
\end{align}
where 
\begin{equation}
    |\Lambda_{\q}\rangle \equiv \left(1 - VP\right)^{-1}|f_{\q}\rangle.
    \label{eq:SI_Lambda_def}
\end{equation}
The operator in brackets can be inverted with the Sherman--Morrison identity
$\left(1 + |a\rangle\langle b|\right)^{-1}
= 1 - |a\rangle\langle b|/\left(1 + \langle b|a\rangle\right)$:
\begin{equation}
    \left[1 + v_{\q}\tilde g_{\ell}|\Lambda_{\q}\rangle\langle f_{\q}|P\right]^{-1}
    = 1 - \frac{v_{\q}\tilde g_{\ell}\,|\Lambda_{\q}\rangle\langle f_{\q}|P}
               {1 + v_{\q}\tilde g_{\ell}\,\mathcal{P}_{f}} \ \ ,
    \qquad
    \mathcal{P}_{f} \equiv \langle f_{\q}|P|\Lambda_{\q}\rangle \ \ .
    \label{eq:SI_sherman_morrison}
\end{equation}
Thus, Eq.~\eqref{eq:SI_Dyson_full} becomes
\begin{equation}
 \U= \left[1 - \frac{v_{\q}\tilde g_{\ell}|\Lambda_{\q}\rangle\langle f_{\q}|P}
                      {1 + v_{\q}\tilde g_{\ell}\mathcal{P}_{f}} \right]
       \left(1 - VP\right)^{-1} V_{\ell}.
\end{equation}
Using Eq.~\eqref{eq:SI_Dyson_dry},
$(1 - VP)^{-1}V = U$ and the definition $(1 - VP)^{-1}|f_{\q}\rangle = |\Lambda_{\q}\rangle$, we obtain
\begin{align}
    \U
    &= \left[1 - \frac{v_{\q}\tilde g_{\ell}|\Lambda_{\q}\rangle\langle f_{\q}|P}
                      {1 + v_{\q}\tilde g_{\ell}\mathcal{P}_{f}}\right]
       \left(U - v_{\q}\tilde g_{\ell}|\Lambda_{\q}\rangle\langle f_{\q}|\right)
    \\[2pt]
    &= U
     - v_{\q}\tilde g_{\ell}|\Lambda_{\q}\rangle\langle f_{\q}|
     - \frac{v_{\q}\tilde g_{\ell}|\Lambda_{\q}\rangle\langle f_{\q}|PU}
            {1 + v_{\q}\tilde g_{\ell}\mathcal{P}_{f}}
     + \frac{\left(v_{\q}\tilde g_{\ell}\right)^{2}\mathcal{P}_{f}\,
             |\Lambda_{\q}\rangle\langle f_{\q}|}
            {1 + v_{\q}\tilde g_{\ell}\mathcal{P}_{f}} \\
    &= U - \frac{v_{\q}\tilde g_{\ell}|\Lambda_{\q}\rangle\langle f_{\q}|(1 + PU)}{1 + v_{\q}\tilde g_{\ell}\mathcal{P}_{f}}
\end{align}
We now use Eq.~\eqref{eq:SI_Dyson_dry} to establish the operator identity
\begin{equation}
    1 + UP
    = 1 + \left(1 - VP\right)^{-1}VP
    = \left(1 - VP\right)^{-1}
      \left[\left(1 - VP\right) + VP\right]
    = \left(1 - VP\right)^{-1},
    \label{eq:SI_resolvent_identity}
\end{equation}
which implies $|\Lambda_{\q}\rangle = \left(1 + UP\right)|f_{\q}\rangle$. The row vector on the right of the last equation defines a second, generally distinct object,
\begin{equation}
\langle\tilde\Lambda_{\q}| \equiv \langle f_{\q}|\left(1 + PU\right).
\label{eq:SI_Lambda_tilde_def}
\end{equation}
If the kernels $U$ and $P$ are symmetric in $(z, z')$ at fixed $\q$, then $(1 + UP)^{T} = 1 + PU$, and it follows from the operator identity~\eqref{eq:SI_resolvent_identity} that $\langle\tilde\Lambda_{\q}|$ is the transpose of $|\Lambda_{\q}\rangle$. We do not assume this symmetry here. We are thus left with
\begin{equation}
    \U = U
    - \frac{v_{\q}\,\tilde g_{\ell}\,
            |\Lambda_{\q}\rangle\langle\tilde\Lambda_{\q}|}
           {1 + v_{\q}\,\tilde g_{\ell}\,\mathcal{P}_{f}} ,
    \label{eq:SI_U_exact_rankone}
\end{equation}
or, in the mixed representation, 
\begin{equation}
    \U(\q, z, z', \omega) = U(\q, z, z', \omega)
    - \frac{v_{\q}\,\tilde g_{\ell}(\q,\omega)\,
            \Lambda_{\q}(z,\omega)\tilde\Lambda_{\q}(z',\omega)}
           {1 + v_{\q}\,\tilde g_{\ell}(\q,\omega)\,\mathcal{P}_{f}(\q, \omega)} ,
\end{equation}
with
\begin{equation}
\begin{aligned}
    \Lambda_{\q}(z, \omega) &= f_{\q}(z)
    + \int \d z_1 \d z_2 \; U(\q, z, z_1, \omega)\, P(\q, z_1, z_2, \omega)\, f_{\q}(z_2)
    \ \ , \\
    \tilde\Lambda_{\q}(z, \omega) &= f_{\q}(z)
    + \int \d z_1 \d z_2 \; f_{\q}(z_1)\, P(\q, z_1, z_2, \omega)\, U(\q, z_2, z, \omega)
    \ \ , \\
    \mathcal{P}_{f}(\q, \omega) &= \int \d z_1 \d z_2\; f_{\q}(z_1)\, P(\q, z_1, z_2, \omega)\,
      \Lambda_{\q}(z_2,\omega) \ \ .
\end{aligned}
    \label{eq:SI_Lambda_z}
\end{equation}

\subsubsection{Wannier projection and approximation of the cRPA polarization}
\label{SI:rank_one_P}

The input required for our low-energy model is the effective Coulomb interaction expressed in the Wannier basis of the target band: 
\begin{equation}
 \U(\q,\omega) = \frac{1}{\mathcal{A}_c}
      \sum_{\mathbf{G} \in \rm RL} \int \d z \, \d z' \; F(\q + \G, z)^*\, \U(\q + \G, z, z', \omega)\, F(\q + \G, z'),  
\end{equation}
where the $F(\q,z)$ are the Wannier form factors. We will first carry out the Wannier projection at arbitrary wavevector and then fold it onto the FBZ. For this purpose, we define for any mixed-representation kernel $A(\q, z, z', \omega)$, 
\begin{equation}
    \bar A(\q,\omega) \equiv
      \int \d z \, \d z' \; F(\q, z)^*\, A(\q, z, z', \omega)\, F(\q, z') = \langle F | A | F \rangle \ \ ,
    \label{eq:SI_bar_def}
\end{equation}
and
\begin{equation}
    A(\q,\omega) = \frac{1}{\mathcal{A}_c}
      \sum_{\mathbf{G} \in \rm RL} \bar A(\q + \mathbf{G}, \omega) \ \ .
    \label{eq:SI_umklapp_def}
\end{equation} 

\paragraph{Single-channel approximation.} A particularly simple result for the projected interaction can be obtained if we assume that the $z$ dependence of the cRPA polarization can be approximated by the $z$ dependence of the target band Wannier form factors:
\begin{equation}
    P(\q, z, z', \omega) \simeq \bar P(\q,\omega)\, F(\q, z)\, F(\q, z')^* \ \ .
    \label{eq:SI_P_rankone}
\end{equation}
Given Eq.~\eqref{eq:SI_P_rankone}, the projection of the Dyson equation~\eqref{eq:SI_Dyson_dry}
closes:
\begin{equation}
    \bar U = \bar V + \bar V \bar P \bar U
    \qquad \Longrightarrow \qquad
    \bar U = \frac{\bar V}{1 - \bar V\bar P}
    \equiv \frac{\bar V}{\bar\varepsilon} \ \ ,
    \qquad\text{i.e.}\qquad
    \bar P = \frac{1 - \bar\varepsilon}{\bar V} \ \ ,
    \label{eq:SI_Pbar_eps}
\end{equation}
which defines the projected cRPA dielectric function $\bar\varepsilon(\q,\omega)$. The full interaction can then be expressed in terms of only $\bar \varepsilon$, the water surface response function and Wannier form factors. Indeed, one has, by Eq.~\eqref{eq:SI_orbital_integrals},
\begin{equation}
    \langle F | f_{\q}\rangle = \int \d z \; F(\q, z)^*\, e^{qz}
    = \mathcal{F}(\q)^* \ \ , \qquad
    \langle f_{\q} | F\rangle = \mathcal{F}(\q) \ \ .
    \label{eq:SI_Ffq}
\end{equation}
Then, $\bar\Lambda = \langle F|\Lambda_{\q}\rangle$ gives
\begin{equation}
    \bar\Lambda = \mathcal{F}(\q)^*\left(1 + \bar P \bar U\right)
    = \frac{\mathcal{F}(\q)^*}{\bar\varepsilon} \ \ ,
    \label{eq:SI_Lambda_projected}
\end{equation}
where the second equality follows from Eq.~\eqref{eq:SI_Pbar_eps}; likewise, Eq.~\eqref{eq:SI_Lambda_tilde_def} gives $\langle\tilde\Lambda_{\q}|F\rangle = \mathcal{F}(\q)\left(1 + \bar P \bar U\right) = \mathcal{F}(\q)/\bar\varepsilon$. Similarly, the feedback term becomes
\begin{equation}
    \mathcal{P}_{f} \simeq \bar P \, \langle f_{\q}|F\rangle\, \bar\Lambda
    = \frac{|\mathcal{F}(\q)|^2}{\bar V}\,
      \frac{1 - \bar\varepsilon}{\bar\varepsilon} \ \ .
    \label{eq:SI_Pf_projected}
\end{equation}
Projecting Eq.~\eqref{eq:SI_U_exact_rankone} onto the Wannier basis, with $\langle F|\Lambda_{\q}\rangle\langle\tilde\Lambda_{\q}|F\rangle = |\mathcal{F}(\q)|^2/\bar\varepsilon^2$, we obtain
\begin{equation}
    \bar\U
    = \frac{\bar V}{\bar\varepsilon}
    - \frac{1}{\bar\varepsilon^{2}}\;
      \frac{v_{\q}\,|\mathcal{F}(\q)|^2\, \tilde g_{\ell}(\q,\omega)}
           {1 + \dfrac{v_{\q}\,|\mathcal{F}(\q)|^2\, \tilde g_{\ell}(\q,\omega)}{\bar V}\,
                \dfrac{1 - \bar\varepsilon}{\bar\varepsilon}} \ \ ,
    \label{eq:SI_Ubar_two_terms}
\end{equation}
Recalling that $\bar V = v_{\q}\mathcal{V}(\q)$, with 
\begin{equation}
\mathcal{V}(\q) = \int \d z \, \d z' \; F(\q, z)^*\, e^{-q|z - z'|}\, F(\q, z')
\end{equation}
as per Eq.~\eqref{eq:SI_orbital_integrals}, we observe that water enters the projected interaction through its surface response function ``as seen by the Wannier orbitals'':
\begin{equation}
    \bar g_{\ell}(\q,\omega)
    \equiv \frac{v_{\q}\,|\mathcal{F}(\q)|^2\, \tilde g_{\ell}(\q,\omega)}{\bar V(\q)}
    = \frac{|\mathcal{F}(\q)|^2}{\mathcal{V}(\q)}\, \tilde g_{\ell}(\q,\omega) \ \ ,
    \label{eq:SI_gw_bar}
\end{equation}
which reduces to $\tilde g_{\ell}$ in the point-orbital limit
$\mathcal{F},\mathcal{V}\to 1$. Combining the two terms of
Eq.~\eqref{eq:SI_Ubar_two_terms} over a common denominator then gives the compact result
\begin{equation}
    \boxed{\;
    \bar\U(\q,\omega)
    = \frac{\bar V(\q)\left[1 - \bar g_{\ell}(\q,\omega)\right]}
           {1 - \left[1 - \bar g_{\ell}(\q,\omega)\right]
                \left[1 - \bar\varepsilon(\q,\omega)\right]} \;}
    \ \ .
    \label{eq:SI_Ubar_final}
\end{equation}
The structure of Eq.~\eqref{eq:SI_Ubar_final} is transparent. The numerator is the
interaction that would be obtained in the absence of interband screening, i.e.\ the bare
repulsion reduced by the water-mediated attraction; the denominator is the interband screening,
in which the polarizability of the material is driven not by the bare Coulomb field but
by the field that survives the water screening. The
expected limits are recovered: for $\bar g_{\ell}\to 0$ one has
$\bar\U \to \bar V/\bar\varepsilon$, the dry cRPA interaction, and for
$\bar\varepsilon\to 1$ one has
$\bar\U \to \bar V(1 - \bar g_{\ell})
= v_{\q}[\mathcal{V}(\q) - |\mathcal{F}(\q)|^2\tilde g_{\ell}(\q,\omega)]$, which is exactly the integrand of Eq.~\eqref{eq:SI_Uq_final}.

\paragraph{Umklapp sum.}
The interaction entering the EDMFT calculation follows by folding
Eq.~\eqref{eq:SI_Ubar_final} into the FBZ, as per Eq.~\eqref{eq:SI_umklapp_def}:
\begin{equation}
    \U(\q,\omega)
    = \frac{1}{\mathcal{A}_c}\sum_{\mathbf{G} \in \rm RL}
      \frac{\bar V(\q + \mathbf{G})
            \left[1 - \bar g_{\ell}(\q + \mathbf{G},\omega)\right]}
           {1 - \left[1 - \bar g_{\ell}(\q + \mathbf{G},\omega)\right]
                \left[1 - \bar\varepsilon(\q + \mathbf{G},\omega)\right]} \ \ .
    \label{eq:SI_U_umklapp_general}
\end{equation}
This is the most general result for the target band effective interaction. In practice, for the materials under study, the Wannier form factors and the water surface response function decay fast enough over the first Brillouin zone that the sum can be approximated by its first term: $\bar V(\q)/ \mathcal{A}_c  \approx V(\q)$ and $\bar \epsilon(\q, \omega) \approx \epsilon_{\rm cRPA}(\q, \omega) = V(\q) / U(\q, \omega)$, the cRPA dielectric function. Then, we recover the expression quoted in the main text:  
\begin{equation}
    \boxed{\;
    \U(\q,\omega)
    = \frac{V(\q)\left[1 - \bar g_{\ell}(\q,\omega)\right]}
           {1 - \left[1 - \bar g_{\ell}(\q,\omega)\right]
                \left[1 - \epsilon_{\rm cRPA}(\q,\omega)\right]} \;}
    .
    \label{eq:SI_U_final_lattice}
\end{equation}
This is the interaction used in our real-material calculations.

\paragraph{Metallic gate.}
We now add a metallic gate at $z = -d_g$, the region $-d_g < z < -d_s$ being filled by a
dielectric of permittivity $\epsilon_g$; as for the water, we assume that the
Wannier orbitals do not overlap the dielectric. Like the water, the gated dielectric acts on
the electrons through a surface response function defined relative to the plane $z = 0$, obtained by imposing that the potential is zero at the gate:
\begin{equation}
g_s(\q,\omega) = e^{-2qd_s}\frac{\epsilon_g\coth(q(d_g - d_s)) - 1}{\epsilon_g\coth(q(d_g - d_s)) + 1}
\end{equation}
What we ultimately require to capture the effect of the environment on the electrons is the environment-screened Coulomb kernel projected into the Wannier basis. With water only, it is $\bar V ( 1 - \bar g_{\ell})$; with water and the gate, it is $\bar V (1 - \bar g)$, where the expression of $\bar g$ can be obtained by counting reflections.  
A charge in the plane $z = 0$ emits one
wave of unit amplitude towards each interface, and each reflection multiplies its amplitude
at $z = 0$ by $-\tilde g_{\ell}$ or $-g_s$. Summing over all alternating sequences of reflections
(single reflections $-\tilde g_{\ell} - g_s$, double reflections $+2\tilde g_{\ell} g_s$, and a factor $\tilde g_{\ell} g_s$
per additional round trip) gives
$-(\tilde g_{\ell} + g_s - 2\tilde g_{\ell} g_s)/(1 - \tilde g_{\ell} g_s)$. For $z$-symmetric orbitals, every reflected path
projects onto the same weight $|\mathcal{F}(\q)|^2$, while the direct term projects onto
$\mathcal{V}(\q)$. Eqs.~\eqref{eq:SI_U_umklapp_general} and \eqref{eq:SI_U_final_lattice}
therefore hold unchanged, with $\bar g_{\ell}$ replaced by
\begin{equation}
    \bar g(\q,\omega) = \frac{|\mathcal{F}(\q)|^2}{\mathcal{V}(\q)}\,
    \frac{\tilde g_{\ell}(\q,\omega) + g_s(\q,\omega) - 2\,\tilde g_{\ell}(\q,\omega)\,g_s(\q,\omega)}
         {1 - \tilde g_{\ell}(\q,\omega)\,g_s(\q,\omega)} \ \ ,
    \label{eq:SI_g_gate}
\end{equation}
which reduces to $\bar g_{\ell}$ in the absence of the gate ($g_s \to 0$).

\subsubsection{Water surface response function from molecular dynamics}
\label{SI:g_MD}

As discussed in the main text, what matters for the electronic properties of the 2D material in contact with water is the total spectral weight in the water surface response function at a given $\q$, with little sensitivity to how this weight is distributed among thermal frequencies. Thus, it is reasonable to factorize the surface response function as  
\begin{equation}
\tilde g_{\ell}(\q, \omega) = \tilde g_{\ell}(\q, 0) \frac{\varphi(\omega)}{\varphi(0)}, \qquad \varphi(\omega) = \frac{\epsilon_{\ell}(\omega) - 1}{\epsilon_{\ell}(\omega) + 1}.  
\label{eq:gw_decomp}
\end{equation} 
We determine the total spectral weight $\tilde g_{\ell}(\q,0)$ in a material-specific way from MD simulations, while assuming that its frequency distribution is governed by the bulk dielectric function $\epsilon_{\ell}(\omega)$. The full frequency-dependent $\tilde g_{\ell}(\q,\omega)$ was studied in Ref.~\cite{kavokineFluctuationinducedQuantum2022} for water on graphene in the framework of classical MD; there, no significant dispersion of the water modes was found, supporting the decomposition in Eq.~\eqref{eq:gw_decomp}.

The static surface response function $\tilde g_{\ell}(\q,0)$ is related to the spectrum $\im{\tilde g_{\ell}(\q, \omega)}$
via the Kramers-Kronig relation, which in turn is related to the charge density structure factor via the fluctuation-dissipation theorem: 
\begin{equation}
    \tilde g_{\ell}(\q, 0) = \frac{2}{\pi}\int_0^{\infty} \d \omega \frac{\im{\tilde g_{\ell}(\q,\omega)}}{\omega} 
\end{equation}
and
\begin{equation}
\im{\tilde g_{\ell}(\q,\omega)} = \frac{e^2}{4\epsilon_0 |\q|}\frac{\omega}{k_\text{B}T}S(\q, \omega),  
\end{equation}
so that altogether
\begin{equation}
\tilde g_{\ell}(\q,0) = \frac{e^2}{4 \pi \epsilon_0 |\q|\kB T} \int_{-\infty}^{+\infty} \d \omega \, S(\q, \omega)
\label{eq:gS}
\end{equation}
Here, the structure factor is defined as 
\begin{equation}
    \label{eq:sf}
    S(\q, \omega) = \frac{1}{\mathcal{A}}\int_{-\infty}^\infty \d t \langle\delta \bar n_{\ell}(\q, t)\delta \bar n_{\ell}(-\q, 0)\rangle e^{i\omega t},
\end{equation}
with 
\begin{equation}
\bar n_{\ell}(\q, t) = \int_0^{+\infty}\d z \, e^{-qz} n_{\ell}(\q, z, t)
\end{equation}
the surface-weighted charge density and $\delta \bar n_{\ell}(\q, t) = \bar n_{\ell}(\q, t) - \langle \bar n_{\ell} \rangle(\q)$. Given an MD trajectory $(\brho_i(t), z_i(t))$, 
\begin{equation}
   \bar n_{\ell}(\q, t) = \sum_i Z_i e^{i\q \boldsymbol\rho_i(t)} e^{-|\q|z_i(t)},
\end{equation}
where $Z_i$ denotes the partial charge on atom $i$. Then, using Eq.~\eqref{eq:gS} the static surface response function can be evaluated from the MD trajectory as 
\begin{equation}
\tilde g_{\ell}(\q,0) = \frac{1}{\mathcal{A}}\frac{e^2}{2\epsilon_0 |\q| k_\text{B}T}\langle\delta n_{\ell}(\q,t) \delta n_{\ell}(-\q,t)\rangle_{\rm trajectory}, 
\end{equation}
with $\mathcal{A}$ the area of the simulation box. For EDMFT calculations, we multiply $\tilde g_{\ell}(\q, 0)$ by the Wannier form factors to obtain $\bar g_{\ell}(q,0)$ (Eq.~\eqref{eq:SI_gw_bar}) and fit the result with the following ansatz: 
\begin{equation}
    \bar g_{\ell}(q, 0) = 
    \begin{cases}
        \varphi(0) e^{-2\delta_0 q},&\qquad q \leq q_c \\
        \bar g_{\ell}(q_c, 0) e^{-2\delta_1 (q-q_c)},&\qquad q > q_c
    \end{cases}
    .
    \label{eq:gwq0}
\end{equation}
The rationale for this ansatz is explained along with the details of MD simulations in Sec.~\ref{SI:MD_details}. The parameters obtained for the different materials are given in the Table below. 
\begin{center}
\label{tab:materialsresponse}
\begin{tabular}{|c|c|c|c|}
\hline
 Material & $\delta_0 \, (\angstrom)$ &$\delta_1 \, (\angstrom)$ & $q_c \, (\angstrom^{-1})$  \\
\hline
 $\rm NbSe_2$ & 2.32 & 2.66 & 0.52 \\
\hline
 $\rm Nb_3 Br_8$ & 1.51 & 1.74 & 0.52 \\
\hline 
\end{tabular}
\end{center}

\subsection{Details of the cRPA calculations}
\label{SI:cRPA_details}

\subsubsection{Structures and DFT ground state}
\label{SI:cRPA_DFT}

We study free-standing monolayers in a slab geometry with periodic boundary conditions. The structure of 1H-NbSe$_2$ is taken from the C2DB~\cite{Haastrup2018,Gjerding2021} (in-plane lattice constant $a = 3.4715~\angstrom$, one formula unit per cell) and placed in a cell of height $L_z = 40~\angstrom$. The structure of Nb$_3$Br$_8$ is taken from Ref.~\cite{PhysRevB.108.L121404} ($a = 7.0876~\angstrom$, one Nb$_3$ trimer per cell) and placed in a cell of height $L_z = 38.79~\angstrom$.

Density-functional theory (DFT) calculations use Quantum ESPRESSO 7.5~\cite{Giannozzi2009,Giannozzi2017} with the PBE functional~\cite{perdewGeneralizedGradient1996}, Grimme-D3 dispersion corrections~\cite{Grimme2010}, and norm-conserving ONCV pseudopotentials~\cite{Hamann2013}, namely PseudoDojo \texttt{nc-sr-04\_pbe\_standard} for NbSe$_2$~\cite{vanSetten2018} and SG15 \texttt{ONCV\_PBE-1.2} for Nb$_3$Br$_8$~\cite{Schlipf2015}. Both sets treat Nb with 13 valence electrons. The calculations are scalar-relativistic and non-spin-polarized, with plane-wave cutoffs of 100~Ry (wave functions) and 400~Ry (density), Gaussian smearing of 0.0037~Ry, and an SCF convergence threshold of $10^{-10}$~Ry. The Brillouin zone is sampled with $\Gamma$-centered Monkhorst--Pack grids~\cite{Monkhorst1976} of $24\times24\times1$ (NbSe$_2$) and $18\times18\times1$ (Nb$_3$Br$_8$). The self-consistent (SCF) and subsequent non-self-consistent (NSCF) calculations use the same grids. The NSCF calculations include 256 (NbSe$_2$) and 480 (Nb$_3$Br$_8$) bands, which reach about 42~eV and 25~eV above $E_F$ at $\Gamma$, respectively. These empty states enter the cRPA polarization (Sec.~\ref{SI:cRPA_calc}).

\subsubsection{Wannierization}
\label{SI:cRPA_wannier}

\begin{figure}[htbp]
    \centering
    \includegraphics[width=\linewidth]{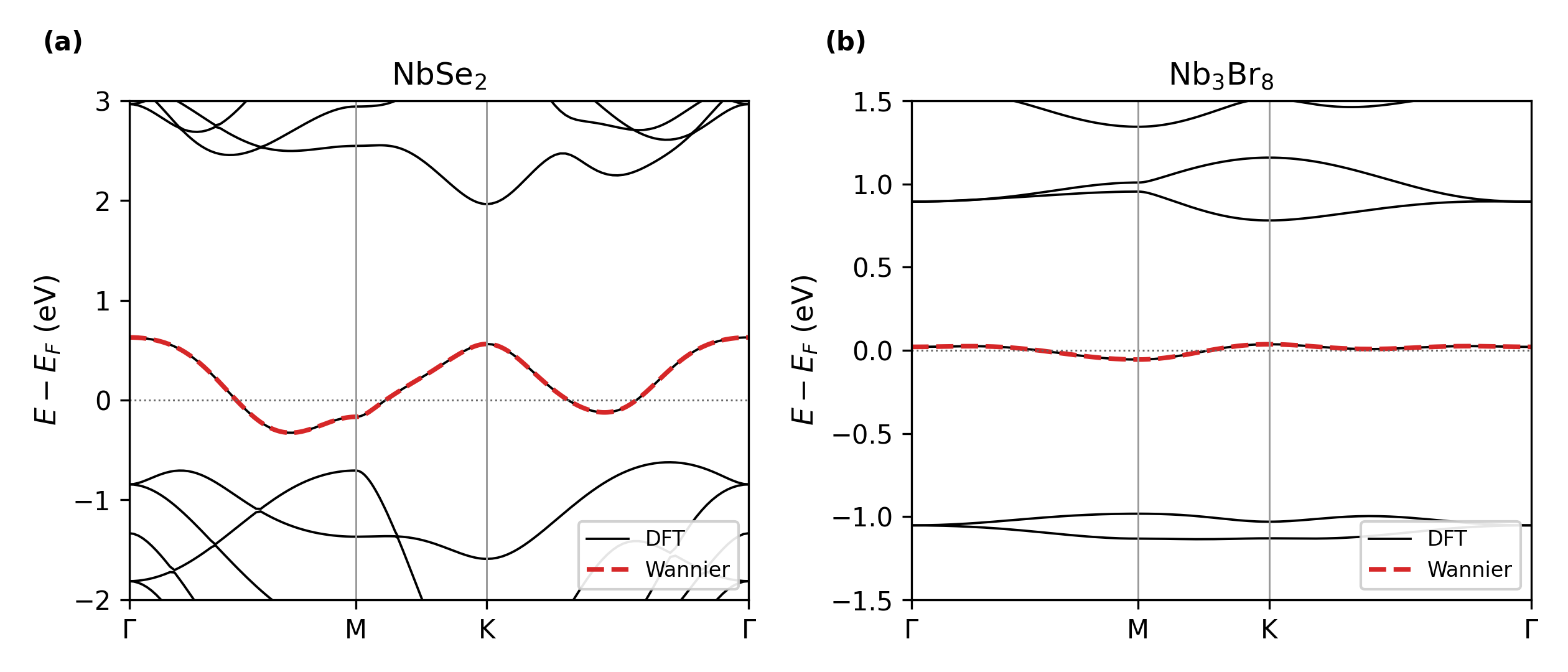}
    \caption{DFT band structures (black) and Wannier-interpolated target bands (red, dashed) of monolayer (a) NbSe$_2$ and (b) Nb$_3$Br$_8$ along $\Gamma$--M--K--$\Gamma$. Energies are relative to $E_F$.}
    \label{fig:crpa_bands}
\end{figure}

In both materials, a single, energetically isolated band crosses the Fermi level. It is half filled, consistent with the odd electron count per cell. This band is the target subspace, and we construct one maximally localized Wannier function (MLWF)~\cite{Marzari1997,Souza2001,Marzari2012} for it with Wannier90~\cite{Pizzi2020}. In NbSe$_2$ the target band is of Nb $d_{xy}/d_{x^2-y^2}$ and $d_{z^2}$ character, and we use as the initial projection an Nb $d_{z^2}$ orbital. In Nb$_3$Br$_8$ the target is the bonding molecular orbital of the Nb$_3$ trimer formed by the symmetric combination of the three Nb $d_{z^2}$-like orbitals, and the initial projection is a single $d_{z^2}$ orbital at the trimer centroid. All other bands are removed, so no disentanglement is needed. The isolation of the target band from its neighbors is quantified in Table~\ref{tab:target_band}. The resulting Wannier functions have total spreads of $19.29~\angstrom^2$ (NbSe$_2$) and $8.18~\angstrom^2$ (Nb$_3$Br$_8$). The Wannier-interpolated band reproduces the DFT band in both materials (Fig.~\ref{fig:crpa_bands}).

\begin{table}[htbp]
\centering
\caption{Energy window of the target band (relative to $E_F$), bandwidth, and gaps to the neighboring bands. The NbSe$_2$ values are taken along $\Gamma$--M--K--$\Gamma$, and the Nb$_3$Br$_8$ values on the full $18\times18$ grid.}
\label{tab:target_band}
\begin{tabular}{lcccc}
\toprule
 & Target band (eV) & Bandwidth (eV) & Gap below (eV) & Gap above (eV) \\
\midrule
NbSe$_2$ & $[-0.33, +0.63]$ & 0.96 & 0.30 & 1.34 \\
Nb$_3$Br$_8$ & $[-0.06, +0.04]$ & 0.09 & 0.93 & 0.74 \\
\bottomrule
\end{tabular}
\end{table}

\subsubsection{Constrained RPA}
\label{SI:cRPA_calc}

The Coulomb interaction within the target Wannier orbital is computed with the cRPA~\cite{Aryasetiawan2004} as implemented in CoQu\'i~\cite{Yeh2024}. CoQu\'i represents the bare Coulomb integrals with tensor hypercontraction (THC), whose interpolating vectors are obtained by interpolative separable density fitting (ISDF)~\cite{Yeh2024}. The THC settings are a 60~Ha plane-wave cutoff and a $10^{-5}$ threshold, which yield 2981 (NbSe$_2$) and 6315 (Nb$_3$Br$_8$) interpolating points. The $\q\to0$ divergence of the Coulomb kernel is treated with the Gygi--Baldereschi scheme~\cite{Gygi1986}.

The constrained polarization $P_{\rm r} = P - P_{\rm t}$ excludes the transitions within the target band (Eq.~\eqref{eq:SI_P_cRPA}). For NbSe$_2$, $P_{\rm t}$ is built from the Kohn--Sham band with Wannier character (CoQu\'i's \texttt{crpa\_ks}). For Nb$_3$Br$_8$, it is built with the projection scheme~\cite{Sasioglu2011} (CoQu\'i's \texttt{crpa}). Because the target band is a single isolated band, both schemes remove the same set of transitions.

The frequency dependence is represented on a discrete Lehmann representation (DLR) grid~\cite{Kaye2022DLR}, of which we use only the static limit $\omega = 0$. The calculations yield the $\q$-resolved bare and screened density--density matrix elements $V(\q)$ and $U(\q) \equiv U(\q, \omega = 0)$ for the single Wannier orbital, from which we define the cRPA dielectric function $\epsilon_{\rm cRPA}(\q) = V(\q)/U(\q)$. The on-site values are $V = 4.528$~eV and $U = 1.041$~eV for NbSe$_2$, and $V = 5.876$~eV and $U = 1.709$~eV for Nb$_3$Br$_8$.

\subsubsection{Fitting of the cRPA interaction}
\label{SI:cRPA_fit}

The cRPA data are computed for a periodic stack of layers separated by $L_z \approx 40~\angstrom$. Consequently, the long-wavelength limit of the dielectric function is not the value 1 of an isolated layer in vacuum, but $\epsilon_{\rm cRPA}(q\to0) = 1.97$ (NbSe$_2$) and $1.86$ (Nb$_3$Br$_8$). We remove this residual long-wavelength screening by fitting $V$ and $\epsilon_{\rm cRPA}$ to analytic models and then setting the environment dielectric constant to 1. Throughout, $q = |\q|$ is the in-plane wavevector, $\mathcal{A}_c$ is the unit cell area ($\mathcal{A}_c = 10.437~\angstrom^2$ for NbSe$_2$ and $43.504~\angstrom^2$ for Nb$_3$Br$_8$), and $e^2 = 14.3996$~eV\,\angstrom.

\paragraph{Bare interaction.} We fit the bare cRPA matrix element $V(q)$ of the Wannier orbital to
\begin{equation}
V_{\rm fit}(q) = \frac{2\pi e^2}{\mathcal{A}_c}\,\frac{e^{-q d_{\rm W}}}{q}.
\label{eq:SI_Vfit}
\end{equation}
The prefactor $2\pi e^2/(\mathcal{A}_c q)$ is the Coulomb interaction of point charges in a strictly two-dimensional layer. The factor $e^{-q d_{\rm W}}$ accounts for the finite extent of the Wannier orbital: it is the 2D Fourier transform of an Ohno-type smeared interaction $e^2/\sqrt{r^2+d_{\rm W}^2}$~\cite{Ohno1964}, so that $d_{\rm W}$ is an effective orbital size that suppresses $V$ at large $q$. The only free parameter is $d_{\rm W}$. It is fitted by least squares on $\ln V$, using all $0 < q \le q_{\rm M}$, where $q_{\rm M}$ is the M-point wavevector.

\paragraph{Screening.} We use the static macroscopic dielectric function of the layer material given by Eq.~(113) of Ref.~\cite{mittenzweyCoulombInteraction2026}, evaluated at zero out-of-plane wavevector:
\begin{equation}
\epsilon_{\rm ins}(q) = 1 + \left[\frac{1}{\epsilon_M-1} + A_{\rm tf}\,q^2 + \frac{q^4}{4m^2\omega^2}\right]^{-1}.
\label{eq:SI_eps_ins}
\end{equation}
Here $\epsilon_M$ is the macroscopic (long-wavelength) static dielectric constant of the bulk layer material, i.e.\ the screening from all bands except the target band. $A_{\rm tf}$ sets the Thomas--Fermi-like $q^2$ crossover from $\epsilon_M$ towards 1, and $m^2\omega^2$ (in units where $\hbar = 1$) combines a mass $m$ and a characteristic excitation frequency $\omega$ in the free-electron-like $q^4$ term. This function interpolates between $\epsilon_M$ at $q = 0$ and 1 at $q \to \infty$. For Nb$_3$Br$_8$ we use the $m^2\omega^2 \to \infty$ limit (free parameters $\epsilon_M$ and $A_{\rm tf}$ only). This limit is more adequate for the rather flat background bands of Nb$_3$Br$_8$, whose large effective mass suppresses the $q^4$ term.

\begin{figure}[htbp]
    \centering
    \includegraphics[width=\linewidth]{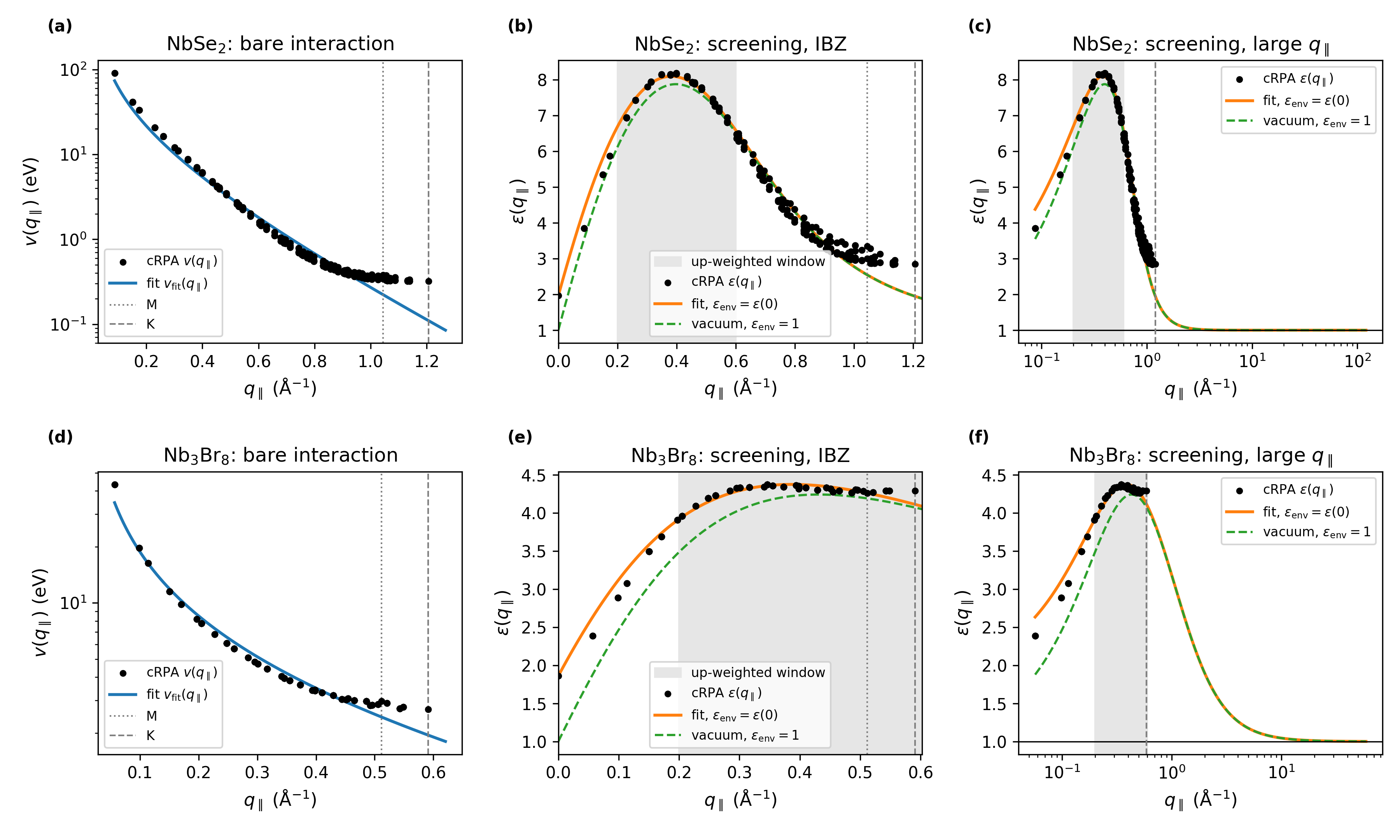}
    \caption{Fits of the cRPA interaction for monolayer NbSe$_2$ (a--c) and Nb$_3$Br$_8$ (d--f). (a, d) Bare cRPA interaction $V(q)$ (dots) and the fit $V_{\rm fit}$, Eq.~\eqref{eq:SI_Vfit} (line). (b, e) $\epsilon_{\rm cRPA}(q)$ in the first Brillouin zone (dots), the fitted $\epsilon_{\rm eff}$ with $\epsilon_{\rm env} = \epsilon_{\rm cRPA}(0)$ (solid), and the vacuum-extrapolated $\epsilon_{\rm eff}$ with $\epsilon_{\rm env} = 1$ (dashed); the shaded area is the up-weighted fit window. (c, f) The same on a logarithmic $q$ axis up to large wavevectors, showing $\epsilon \to 1$. Dotted and dashed vertical lines mark M and K.}
    \label{fig:crpa_fits}
\end{figure}

Following the Wannier-function continuum electrostatics (WFCE) approach~\cite{Roesner2015}, the 2D dielectric function of a layer of thickness $h$ embedded symmetrically in a medium of dielectric constant $\epsilon_{\rm env}$ is
\begin{equation}
\epsilon_{\rm eff}(q) = \epsilon_{\rm ins}(q)\,\frac{1 - t\,e^{-q h}}{1 + t\,e^{-q h}}, \qquad
t = \frac{\epsilon_{\rm ins}(q) - \epsilon_{\rm env}}{\epsilon_{\rm ins}(q) + \epsilon_{\rm env}}.
\label{eq:SI_eps_eff}
\end{equation}
The thickness $h$ is fixed to the bulk interlayer distance: $c/2$ of bulk 2H-NbSe$_2$ ($6.27~\angstrom$) and half the out-of-plane period of low-temperature bulk Nb$_3$Br$_8$ ($6.466~\angstrom$). $\epsilon_{\rm env}$ is fixed to the cRPA value $\epsilon_{\rm cRPA}(q\to0)$, which satisfies $\epsilon_{\rm eff}(0) = \epsilon_{\rm env}$. The remaining parameters ($\epsilon_M$, $A_{\rm tf}$, and $m^2\omega^2$ for NbSe$_2$) are fitted to the cRPA $\epsilon_{\rm cRPA}(q)$ at all $\q$ by least squares. Residuals are weighted by $w(q) = 1 + \frac{3}{2}\left[\tanh\frac{q - 0.2}{0.05} - \tanh\frac{q - 0.6}{0.05}\right]$ ($q$ in $\angstrom^{-1}$), which emphasizes the maximum of $\epsilon_{\rm cRPA}(q)$. The fitted parameters are listed in Table~\ref{tab:crpa_fit}, and the fits are compared with the cRPA data in Fig.~\ref{fig:crpa_fits}.

\begin{table}[htbp]
\centering
\caption{Parameters of the fits of the cRPA interaction, Eqs.~\eqref{eq:SI_Vfit}--\eqref{eq:SI_eps_eff}. $\epsilon_{\rm env}$ and $h$ are fixed.}
\label{tab:crpa_fit}
\begin{tabular}{lcccccc}
\toprule
 & $d_{\rm W}$ (\angstrom) & $\epsilon_M$ & $A_{\rm tf}$ (\angstrom$^2$) & $m^2\omega^2$ (\angstrom$^{-4}$) & $\epsilon_{\rm env}$ & $h$ (\angstrom) \\
\midrule
NbSe$_2$ & 3.464 & 9.931 & 0.0145 & 0.574 & 1.966 & 6.270 \\
Nb$_3$Br$_8$ & 0.999 & 5.205 & 0.219 & $\infty$ & 1.861 & 6.466 \\
\bottomrule
\end{tabular}
\end{table}

The cRPA dielectric function of the isolated monolayer, as used in Eq.~\eqref{eq:SI_Uq_final}, is obtained by setting $\epsilon_{\rm env}$ in the fitted expression for $\epsilon_{\rm eff}$.

\begin{table}[htbp]
\centering
\caption{Real-space interactions (eV) for the first six neighbor shells at distance $r$.}
\label{tab:crpa_realspace}
\begin{tabular}{lcccccc}
\toprule
Shell & 0 & 1 & 2 & 3 & 4 & 5 \\
\midrule
\multicolumn{7}{l}{NbSe$_2$} \\
$r$ (\angstrom) & 0.000 & 3.472 & 6.013 & 6.943 & 9.185 & 10.415 \\
$V$ (\emph{ab initio}) & 4.528 & 3.372 & 2.417 & 2.134 & 1.628 & 1.430 \\
$U$ (\emph{ab initio}, supercell) & 1.041 & 0.828 & 0.704 & 0.664 & 0.582 & 0.546 \\
$U_{\rm vac}$ ($\epsilon_{\rm env}=1$) & 1.396 & 1.174 & 1.049 & 1.004 & 0.916 & 0.879 \\
\midrule
\multicolumn{7}{l}{Nb$_3$Br$_8$} \\
$r$ (\angstrom) & 0.000 & 7.088 & 12.276 & 14.175 & 18.752 & 21.263 \\
$V$ (\emph{ab initio}) & 5.876 & 2.059 & 1.158 & 0.988 & 0.710 & 0.605 \\
$U$ (\emph{ab initio}, supercell) & 1.709 & 0.794 & 0.536 & 0.476 & 0.363 & 0.316 \\
$U_{\rm vac}$ ($\epsilon_{\rm env}=1$) & 2.039 & 1.070 & 0.765 & 0.690 & 0.552 & 0.494 \\
\bottomrule
\end{tabular}
\end{table}

\subsection{Details of molecular dynamics simulations}
\label{SI:MD_details}
\subsubsection{NbSe$_2$/water interface}
\begin{figure}[h]
    \centering
    \includegraphics[width=1\linewidth]{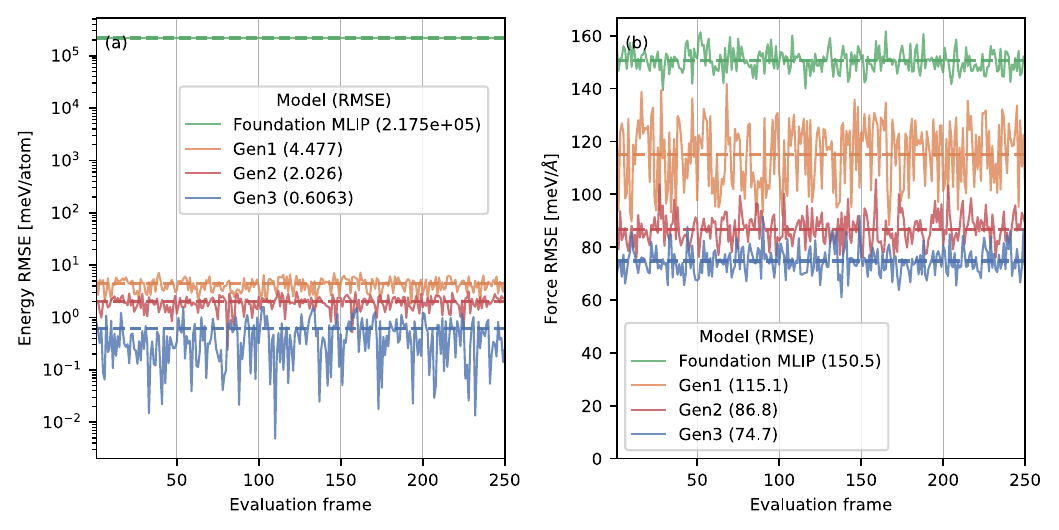}
    \caption{(a) Energy RMSE as a function of the evaluation frame for different models and (b) total force RMSE for the foundation MLIP and three model generations. Foundation MLIP refers to the \texttt{MACE-MP-0} model. Gen models are the different generations of the fine-tuned models.}
    \label{fig:rmses}
\end{figure}

The NbSe$_2$ unit cell is accessed through Materials Project~\cite{hortonAcceleratedDatadriven2025,jainCommentaryMaterials2013,materialsprojectMaterialsData2020} and the interface supercell is of size approximately 12$\times$14$\times$100 {\angstrom} with 387 atoms.
We perform an MD simulation with a relaxed structure in the $NVT$ ensemble, using a \texttt{small} variant of \texttt{MACE-MP-0}~\cite{batatiaFoundationModel2025}, a \texttt{MACE}~\cite{batatiaDesignSpace2022,batatiaMACEHigher2023} foundation MLIP. Additionally, we set \texttt{dispersion=True} and \texttt{default\_dtype=float32}. We use a Langevin thermostat with a timestep of 0.5 fs and a thermostat constant of 100 fs at 300 K.
We subsequently perform DFT calculations on the randomly chosen MD structures and use them to fine-tune a \texttt{MACE-MP-0} model. The DFT uses the PBE~\cite{perdewGeneralizedGradient1996} functional with D3(BJ) dispersion, ccGRB-T basis sets (H: ccGRB-T-q1; O and Se: ccGRB-T-q6; Nb: ccGRB-T-q13), and Fermi-Dirac smearing at an electronic temperature of 450 K. Brillouin-zone sampling is $\Gamma$-point only. DFT calculations are performed using \texttt{CP2K}~\cite{kuhneCP2KElectronic2020}. The structures with DFT energies and forces are used for another MD run. In total, we repeat this cycle three times, and as can be seen in Fig.~\ref{fig:rmses}, we reach an energy RMSE of 0.61 meV/atom and a force RMSE of 74.74 meV/{\angstrom} for the last iteration. We refer to each fine-tuned model at iteration $n$ as a generation $n$ model. Finally, we use the fine-tuned model to run an $NVT$ simulation, with the same thermostat settings and with a supercell of size approximately 165$\times$165$\times$100 {\angstrom} with 62694 atoms, and use 500 equilibrated structures for subsequent analysis.
The MD simulations are run using \texttt{i-PI}~\cite{litmanIPI2024} code with an \texttt{ASE}~\cite{hjorthlarsenAtomicSimulation2017} client.

\subsubsection{Nb$_3$X$_8$/water interface}
Subsequently, we consider Nb$_3$Cl$_8$, and Nb$_3$Br$_8$ water interface systems. The unit cells are accessed through the Cambridge Crystallographic Data Centre (CCDC)~\cite{groomCambridgeStructural2016} database with identifiers CCDC 1725610~\cite{strobeleStrukturElektrochemische2001} and CCDC 1733598~\cite{habermehlTriniobiumoctabromideNb3Br82010}, respectively, and the interface supercells are of sizes approximately 81$\times$82$\times$100 {\angstrom} (15063 atoms) and 85$\times$86$\times$100 {\angstrom} (16470 atoms) for Nb$_3$Cl$_8$ and Nb$_3$Br$_8$.
Next, we perform $NVT$ simulations for these two interface systems, using the \texttt{MACE-MH-1-OMAT} model, as it is characterized by an improved cross-domain performance compared to \texttt{MACE-MP-0}~\cite{batatiaCrossLearning2025}. In all cases, we set \texttt{dispersion=True} and \texttt{default\_dtype=float32}. The thermostat used and its settings are the same as for NbSe$_2$/water interface and are kept fixed here. We save structures every 1 ps, obtaining 500 equilibrated structures.
\texttt{TorchSim}~\cite{cohenTorchSimEfficient2025} is used to run MD and, additionally, to achieve a speedup of the production runs, we use the \texttt{cuequivariance} kernels and enable \texttt{torch.compile} set to \texttt{reduce-overhead} mode. All structures are relaxed before being taken as inputs for the MD runs.

\subsubsection{Fitting of the surface response function}
The surface response functions extracted from the MD trajectories as per the procedure in Sec.~\ref{SI:g_MD} have a close-to-exponential decay with wavevector $q$. A deviation appears at small $q$, up to a point where $\bar g_{\ell}(q)$ exceeds 1. Such behavior is unphysical (one must have $\bar g_{\ell}(q) \leq 1$ as it represents a reflection coefficient) and is likely due to the finite range of our MLIPs ($d_c = 12~\angstrom$)~\cite{parkerFalseMetallization2026a}. We thus disregard the extracted values of $\bar g_{\ell}(q)$ for $q < q_c = 2\pi/d_c = 0.52~\angstrom^{-1}$ and use an exponential function to interpolate between $\bar g_{\ell}(q_c,0)$ and the known value $\bar g_{\ell}(0,0) = \varphi(0)$ (see Eq.~\eqref{eq:gwq0}). 

\newpage
\section{Extended Data Figures}
\label{SI:ext_data_figs}
\setcounter{figure}{0}
\renewcommand{\theHfigure}{ED.\arabic{figure}}  %
\captionsetup[figure]{labelformat=extdata,labelfont=sc}

\begin{figure}[H]
    \centering
    \includegraphics[width=\linewidth]{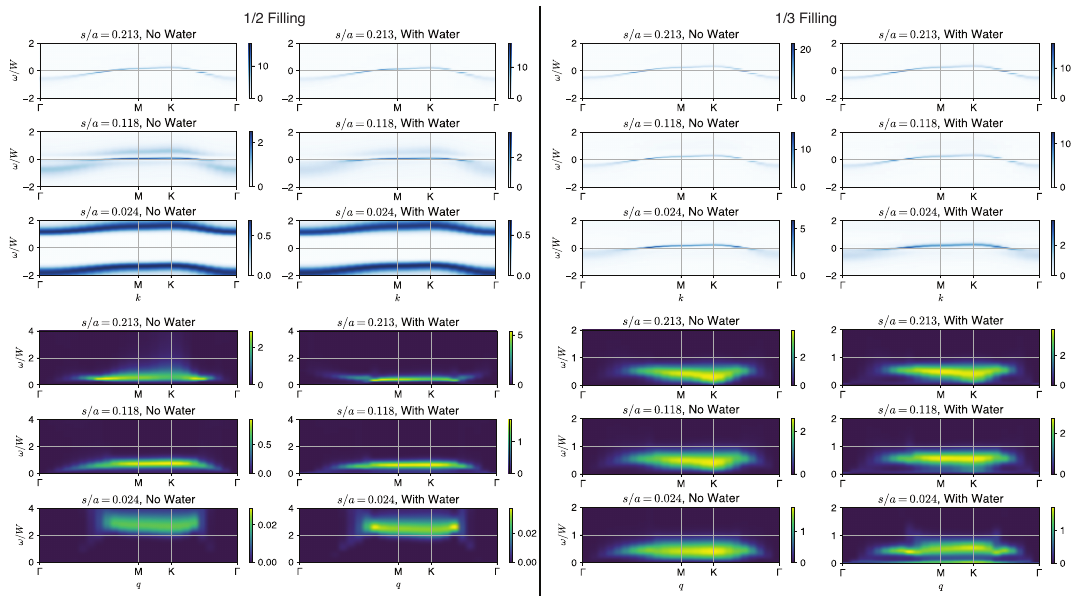}
    \caption{Momentum resolved single-particle spectral functions (top) and density response functions (bottom) in the triangular lattice microscopic model, for different values of the parameter $s$ controlling the Wannier orbital spread.}
    \label{fig:SI_spread}
\end{figure}

\begin{figure}[H]
    \centering
    \includegraphics[width=\linewidth]{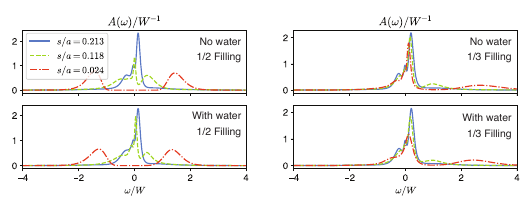}
    \caption{Single-particle density of states in the triangular lattice microscopic model, for different values of the parameter $s$.}
    \label{fig:SI_Aw}
\end{figure}

\begin{figure}[H]
    \centering
    \includegraphics[width=\linewidth]{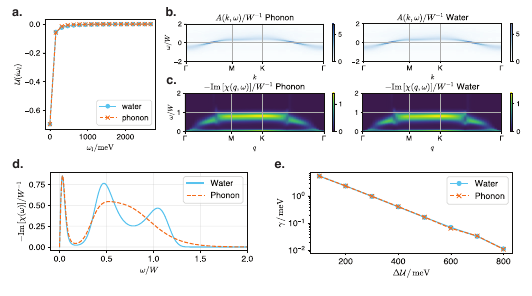}
    \caption{Comparison between electronic properties in the local interaction model at 1/3 filling, computed with the water spectrum $\hat g_{\ell}(\omega)$ and with a phonon spectrum $\hat g_{\rm ph}(\omega) = \omega_0^2/(\omega_0^2 - \omega^2)$, with $\omega_0 = 48~\rm meV$. \textbf{a}. Dynamical interaction in Matsubara frequency space. \textbf{b}. Single-particle spectral function at $(U(\infty) = 0.8~\mathrm{eV}, \Delta \U = 0.6~\mathrm{eV}, t = 100~\rm meV)$. \textbf{c}. Momentum-resolved charge susceptibility at $(U(\infty) = 0.8~\mathrm{eV}, \Delta \U = 0.6~\mathrm{eV}, t = 100~\rm meV)$. \textbf{d}. Local charge susceptibility at $(U(\infty) = 0.8~\mathrm{eV}, \Delta \U = 0.6~\mathrm{eV}, t = 100~\rm meV)$. \textbf{e}. Width $\gamma$ of the quasielastic peak as a function of $\Delta \U$, for $\U(\infty) = 0.8~\rm eV$ and $t = 10~\rm meV$.}
    \label{fig:SI_phonon}
\end{figure}

\begin{figure}[H]
    \centering
    \includegraphics[width=\linewidth]{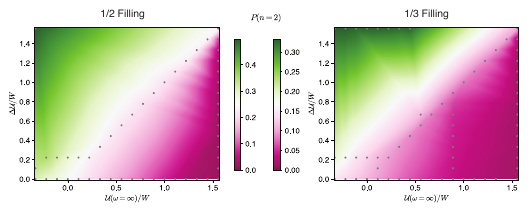}
    \caption{Double-occupation probability in the $(\U(\infty), \Delta \U)$ space for the local interaction model at $t = 100~\rm meV$.}
    \label{fig:SI_double_occ}
\end{figure}

\begin{figure}[H]
    \centering
    \includegraphics[width=\linewidth]{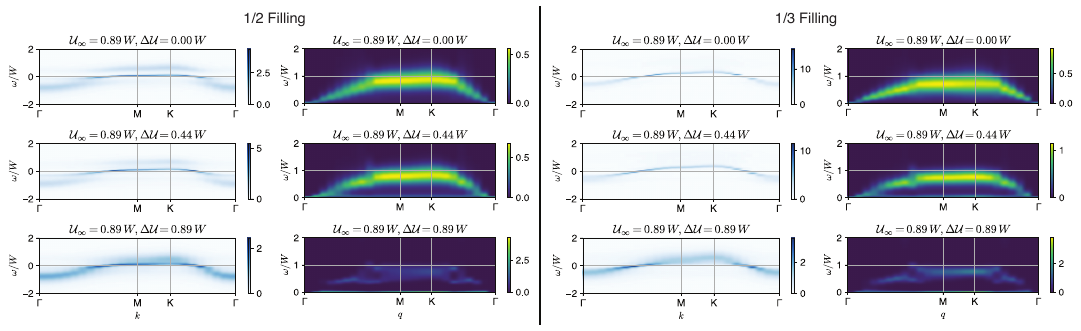}
    \caption{Momentum-resolved spectral functions and density response functions in the local interaction model at $t = 100~\rm meV$.}
    \label{fig:SI_local_model}
\end{figure}

\begin{figure}[H]
    \centering
    \includegraphics[width=0.55\linewidth]{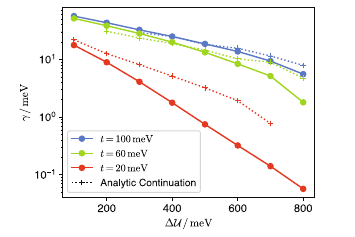}
    \caption{Comparison between $\gamma$ extracted directly from imaginary-time data and $\gamma$ fitted to analytically-continued frequency data $(U(\infty) = 0.8~\mathrm{eV})$.}
    \label{fig:SI_gamma_continuation}
\end{figure}

\begin{figure}[H]
    \centering
    \includegraphics[width=0.7\linewidth]{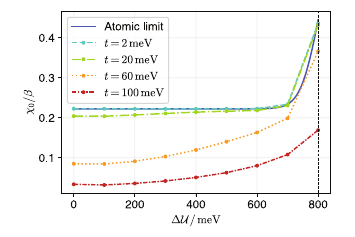}
    \caption{Amplitude $\chi_0$ of the quasielastic peak as a function of coupling $\Delta \U$, for different values of $t$. At small $t$, the data agrees with the atomic limit result (Eq.~\eqref{eq:VarN_HH}).}
    \label{fig:SI_chi0}
\end{figure}

\begin{figure}[H]
    \centering
    \includegraphics[width=\linewidth]{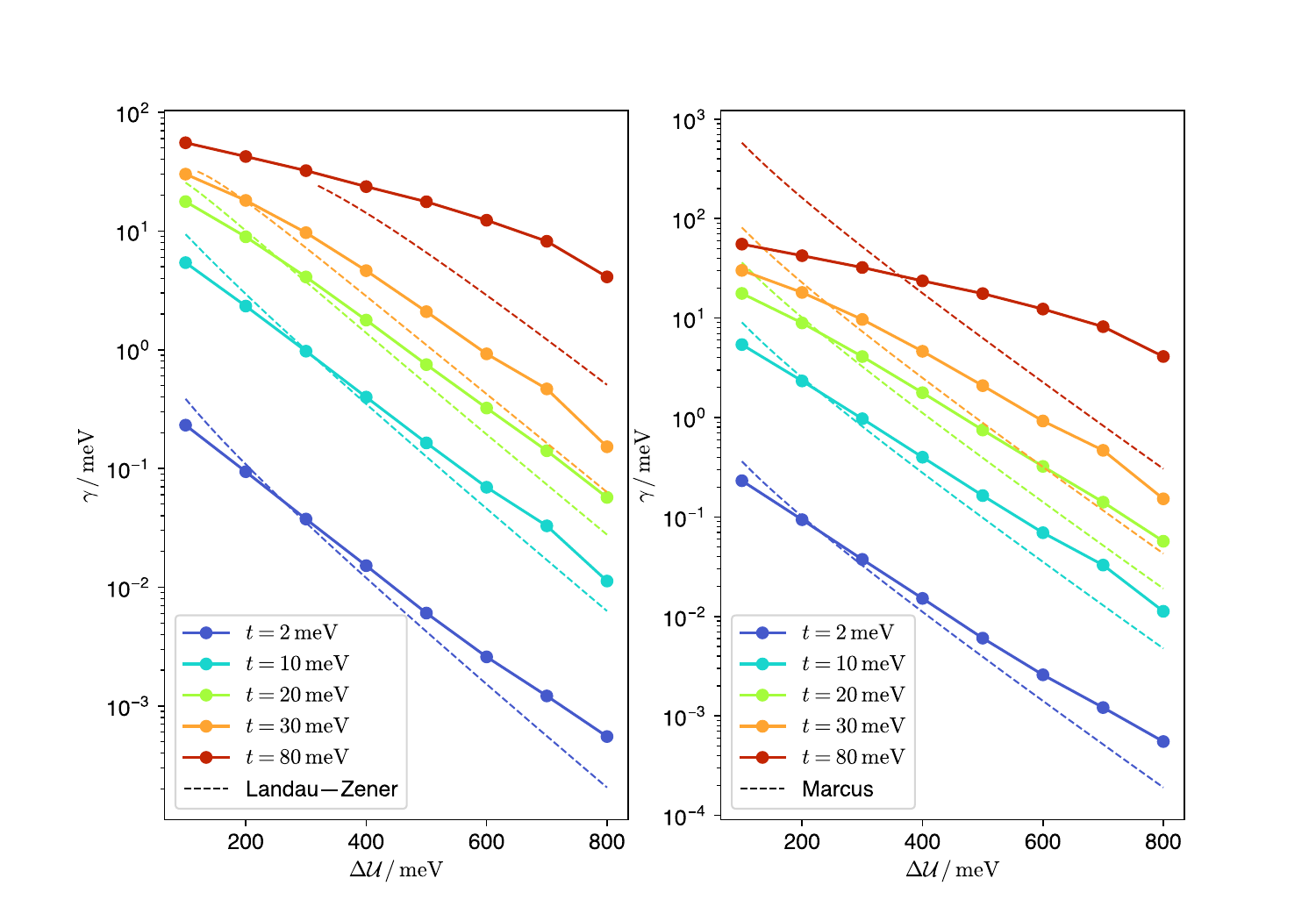}
    \caption{Comparison of the width $\gamma$ of the quasielastic peak extracted from our data with the Marcus (right) and Landau-Zener (left) models.}
    \label{fig:SI_marcus_LZ}
\end{figure}

\begin{figure}[H]
    \centering
    \includegraphics[width=\linewidth]{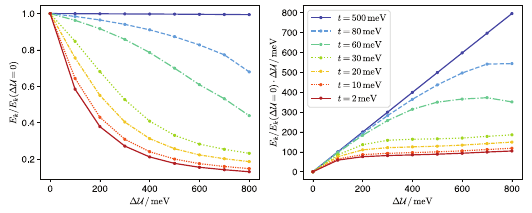}
    \caption{Average kinetic energy as a function of coupling in the local interaction model. The right panel shows the scaling $E_k \propto 1/\Delta \U$ at low $t$.}
    \label{fig:SI_kinetic}
\end{figure}

\begin{figure}[H]
    \centering
    \includegraphics[width=\linewidth]{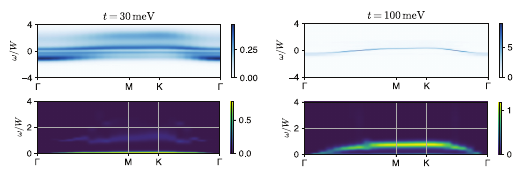}
    \caption{At small $t$ in the local model $(\U(\infty) = 0.8~\mathrm{eV}, \Delta \U = 0.4~\mathrm{eV})$, single-particle spectral function shows polaron bands, while they disappear as $t$ increases.}
    \label{fig:SI_polaron_bands}
\end{figure}

\begin{figure}[H]
    \centering
    \includegraphics[width=\linewidth]{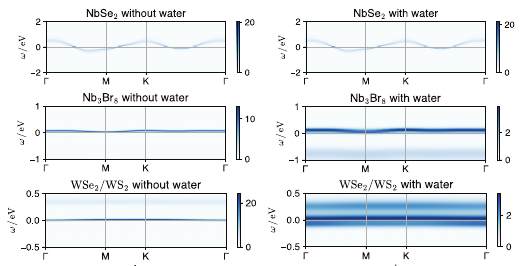}
    \caption{Momentum-resolved spectral functions of the real material models.}
    \label{fig:SI_real_spectra}
\end{figure}

\begin{figure}[H]
\centering
\includegraphics[width=0.8\textwidth]{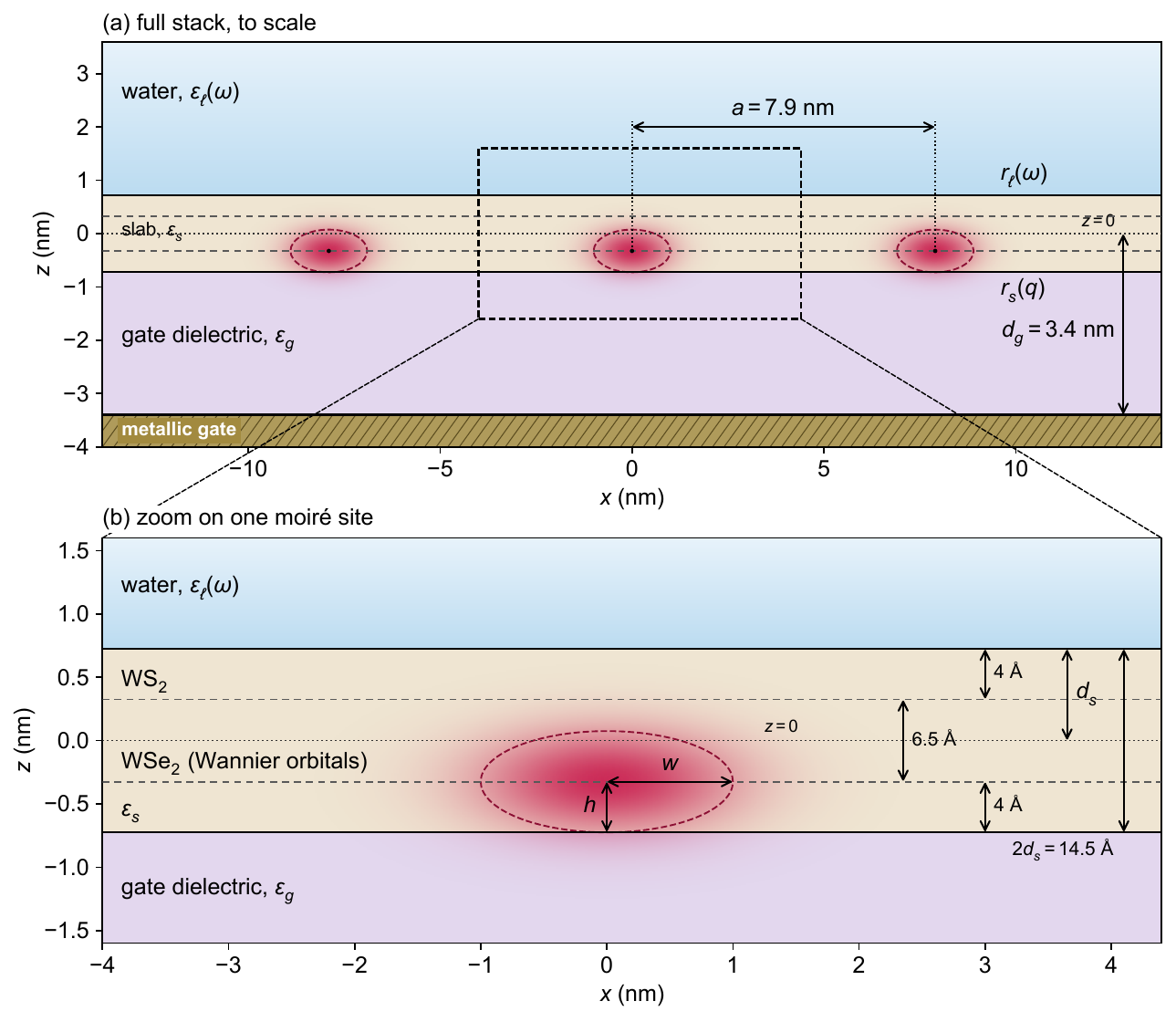}
\caption{Schematic of the dielectric model used for the $\rm WSe_2/WS_2$ heterobilayer (Methods). (a) Full stack, to scale: the slab of permittivity $\epsilon_s$ occupies $-d_s<z<d_s$; water, with dielectric function $\epsilon_{\ell}(\omega)$, lies above it, and a dielectric of permittivity $\epsilon_g$ below it, terminated by a metallic gate at $z=-d_g$. $r_{\ell}(\omega)$ and $r_s(q)$ are the reflection coefficients at the top and bottom boundaries of the slab. (b) Zoom on one moir\'e site: the Gaussian Wannier orbitals, of width $w$ and height $h$, are localized in the $\rm WSe_2$ layer, $3.25~\angstrom$ below the midplane $z=0$; $\rm WS_2$ faces the water.}
\label{fig:SI_geometry}
\end{figure}

\begin{figure}[H]
    \centering
    \includegraphics[width=1.0\linewidth]{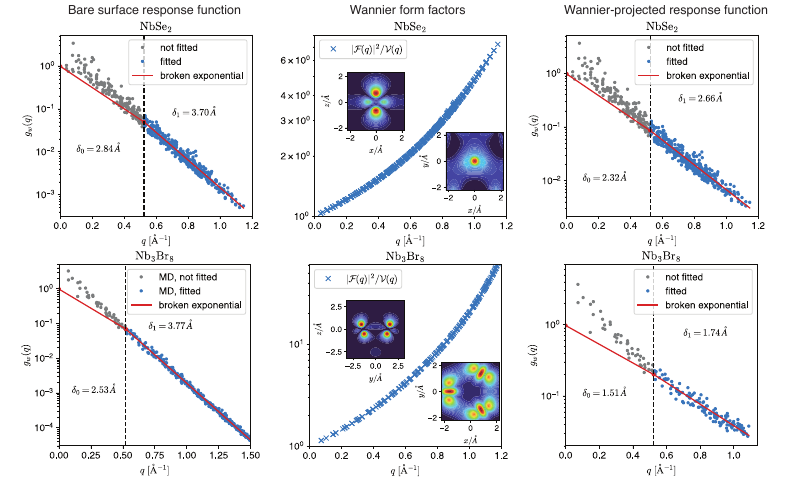}
    \caption{Left: water surface response functions $\tilde g_{\ell}$ (referenced to the 2D material midplane $z = 0$), as computed from MD trajectories. Middle: Wannier, with cross-sections of the Wannier orbital densities inset. Right: Wannier-projected surface response functions $\bar g_{\ell}$. The fits (red lines) are with Eq.~\eqref{eq:gwq0}.}
    \label{fig:SI_gw_MD}
\end{figure}

\newpage
\bibliography{references.bib}